\documentclass[11pt]{article}
\pdfoutput=1
\usepackage{jcapmod}

\usepackage{tikz}
\usetikzlibrary{calc}
\usepackage{booktabs}
\usepackage{longtable}
\usepackage{geometry}
\usepackage[english]{babel}
\usepackage{amsmath,amssymb,amsbsy,amstext, amsthm, simplewick}
\usepackage{hyperref}
\usepackage{graphicx}
\usepackage{amsfonts}
\usepackage{amssymb}
\usepackage[small]{caption}
\usepackage{upgreek}
\usepackage{fontawesome5}
\usepackage{hyperref}
\usepackage{comment}

\usepackage{bm}

\makeatletter
\newcommand{\github}[1]{%
   \href{#1}{\faGithub}%
}
\makeatother

\definecolor{Red}{RGB}{214, 39, 40}
\definecolor{Blue}{RGB} {31, 119, 180}
\definecolor{Orange}{RGB}{255, 153, 51}
\definecolor{Purple}{RGB}{178, 102, 255}
\definecolor{Green}{RGB}{44, 160, 44}
\definecolor{Brown}{RGB}{140, 86, 75}
\definecolor{regal}{RGB}{90,0,120}

\definecolor{Brown}{RGB}{140, 86, 75} 
\definecolor{Purple}{RGB}{31, 119, 180} 
\definecolor{Green}{RGB}{44, 160, 44} 
\definecolor{Blue}{RGB}{178, 102, 255} 

\newcommand{\MPPpreprint}[1]{%
    \begin{tikzpicture}[remember picture,overlay]
        \node[anchor=north east, font=\small]
        at ([xshift=-2cm,yshift=-1cm]current page.north east)
        {#1};
    \end{tikzpicture}%
}

\newcommand{\dif}{\mathrm{d}}

\usepackage{colortbl}

\makeatletter
\newlength{\apb@width}
\newcommand{\autoparbox}[2][c]{\settowidth{\apb@width}{#2}\parbox[#1]{\apb@width}{#2}}

\makeatother

\usepackage[framemethod=default]{mdframed}
\newmdenv[skipabove=7pt,
skipbelow=7pt,
rightline=true,
leftline=true,
topline=true,
bottomline=true,
backgroundcolor=gray!10,
linecolor=black,
innerleftmargin=5pt,
innerrightmargin=5pt,
innertopmargin=5pt,
innerbottommargin=5pt,
leftmargin=0cm,
rightmargin=0cm,
linewidth=1pt]{eBox}

\usetikzlibrary{shapes.misc}

\tikzset{cross/.style={cross out, draw=black, minimum size=2*(#1-\pgflinewidth), inner sep=0pt, outer sep=0pt},
cross/.default={1pt}}

\numberwithin{equation}{section}

\usepackage{slashed}

\def\beq{\begin{equation}}
\def\eeq{\end{equation}}
\def\bea{\begin{eqnarray}}
\def\eea{\end{eqnarray}}
\def\be{\begin{equation}}
\def\ee{\end{equation}}

\def\hs{\hskip 1pt}

\allowdisplaybreaks

\begin{document}

\newgeometry{top=2cm, bottom=2cm, left=2cm, right=2cm}

\begin{titlepage}
    \setcounter{page}{1}
    \baselineskip=15.5pt
    \thispagestyle{empty}

 \MPPpreprint{MPP-2026-202}
        \vspace{0.5cm}
    \begin{center}
        {\fontsize{21.}{18}\bf
        Yang--Mills and Gravity from Grassmannians}
    \end{center}

	\vskip 20pt
	\begin{center}
		\noindent
		{\fontsize{14}{18}\selectfont 
				Mattia Arundine\hs$^{1,2}$, Daniel Baumann\hs$^{2,3,4}$, Luigi de Gennaro\hs$^{5,6}$, Chia-Kai Kuo\hs$^{7}$,\\[8pt] Mang Hei Gordon Lee\hs$^{2,3}$, Guilherme L.~Pimentel\hs$^{6}$ and Facundo Rost\hs$^{6}$}
	\end{center}

	\begin{center}
     \vskip8pt
    	\textit{$^1$ Institute of Physics, University of Amsterdam, Amsterdam, 1098 XH, The Netherlands}

	\vskip8pt
		\textit{$^2$  Leung Center for Cosmology and Particle Astrophysics,
				Taipei 10617, Taiwan}

              \vskip8pt
		\textit{$^3$  Max Planck--IAS--NTU Center for Particle Physics, Cosmology and Geometry, Taipei 10617, Taiwan}
                
 \vskip8pt
		\textit{$^4$ DAMTP, University of Cambridge,
Cambridge, CB3 0WA, UK}
\vskip8pt
   \textit{$^5$ Institute of Physics, University of Graz, Universitätsplatz 5, 8010 Graz, Austria}
\vskip8pt
		\textit{$^6$ Scuola Normale Superiore and INFN, Piazza dei Cavalieri 7, 56126, Pisa, Italy}

\vskip8pt
		\textit{$^7$ Max-Planck-Institut f\"ur Physik, 85748 Garching,
Germany}
	\end{center}

\vspace{0.4cm}
\begin{center}{\bf Abstract}
\end{center}
\noindent	
Cosmological correlators of gluons and gravitons are notoriously
complicated, but simplify substantially in Grassmannian space, where the de
Sitter isometries are manifest. We extend this framework to five points,
where the analogs of Mandelstam invariants become quadratic in the
Grassmannian minors, and we identify the minors that control the
factorization channels and the energy singularities of tree-level
correlators. Using these ingredients, we find simple closed-form expressions
for gluon correlators up to five points. Like the Parke--Taylor formula for
amplitudes, each is a sum over orderings of the external legs, in which
every term is a simple ratio of Grassmannian minors. These expressions are
fixed by consistent factorization and the flat-space limit, and reproduce
discontinuities of the known wavefunction coefficients in momentum space.
We then show that graviton correlators are obtained as a double copy. At
three and four points, each gluon term is simply squared, except for the
poles associated with factorization. At five points, every term is instead a
product of two gluon terms with different orderings of the legs of the same
diagram, reminiscent of the KLT relations for amplitudes. Beyond five points,
the gluon formula still has the factorization channels of half-ladder
diagrams, but it misses other topologies, starting with the star diagrams
at six points. Finding an all-multiplicity formula for tree-level correlators
of Yang--Mills theory and gravity therefore remains an important challenge.

\end{titlepage}
\restoregeometry

\clearpage
\setcounter{page}{2}
\makeatletter
\def\ps@plain{
  \renewcommand\@oddfoot{\hfill\thepage\hfill}
  \renewcommand\@evenfoot{\hfill\thepage\hfill}
}
\pagestyle{plain}
\makeatother

\linespread{1.2}
\setcounter{tocdepth}{2}
\tableofcontents
\linespread{1.1}

\newpage    
\section{Introduction}

Cosmological correlators of massless particles in de Sitter space must be compatible with the spacetime isometries, while propagating only physical degrees of freedom. Recently, the ``cosmological Grassmannian'' was proposed as a kinematic
space in which all constraints from the de Sitter isometries are
trivialized~\cite{Arundine:2026fbr}. It grew out of the description of these correlators in twistor space~\cite{Baumann:2024ttn, Bala:2025gmz, Bala:2025qxr, Ansari:2025fvi, Bala:2025jbh,CarrilloGonzalez:2025qjk}.
 Although this space is simple to describe, as the space of null planes,
the general structure of cosmological correlators on it remains to be
understood.
In this paper, we
continue the exploration of this Grassmannian with two goals: first, to
provide more theoretical data on higher-point correlators, and second, to
better understand the constraints that physical correlators must satisfy within the Grassmannian. Our main focus is the space of five-point correlators, where we elucidate
the structure of the Mandelstam invariants and classify the possible
singularities of individual tree-level correlators. We apply these insights
to Yang--Mills theory and Einstein gravity, whose correlators must be fixed
by consistent factorization in several channels at once. Our findings begin
to paint a more unified picture of these theories within the Grassmannian.

\vskip 4pt
The cosmological Grassmannian~\cite{Arundine:2026fbr} is the de Sitter counterpart of the Grassmannian formulation of scattering
amplitudes~\cite{ArkaniHamed:2009dn}, in which the amplitudes of planar
${\cal N}=4$ super-Yang--Mills theory are written as integrals over a Grassmannian.
In the same spirit, the wavefunction coefficients of massless fields in de Sitter space can be written as integrals of the form\footnote{For external spinning fields with leading interactions, the integral~\eqref{equ:intro-master} produces only certain discontinuities of the wavefunction coefficient, not the coefficient itself~\cite{Arundine:2026fbr}. A Grassmannian representation of the full wavefunction coefficient for spinning fields is still an open problem.}
\be
     \psi_n(\Lambda)  = \int \dif C  \, \delta(C \cdot \Lambda) \, A_n(C) \,,
\label{equ:intro-master}
\ee
where $\psi_n$ is the $n$-point wavefunction coefficient and $\Lambda$ collects the spinor helicity variables, $\lambda_i$ and $\bar\lambda_i$, of the external particles. The integral is over $n\times 2n$ matrices $C$, which parametrize the points of an orthogonal Grassmannian, and the delta function links these auxiliary variables to the kinematics. Since every particle is described by two spinors, $\lambda_i$ and $\bar\lambda_i$, the matrix $C$ has two columns for each particle, which we label by $\bar\imath$ and $i$, respectively. Conformal symmetry is manifest because the integral satisfies the conformal Ward identities for any choice of the integrand.

\vskip 4pt
The first step in applying the Grassmannian to physics is to identify the functions $A_n(C)$ that encode local spacetime dynamics. Guided by lower-point examples and flat-space intuition, we expect these functions to depend on analogs of Mandelstam invariants, which we identify with specific minors of the matrix $C$. We denote by $(I_1\cdots I_n)$ the minor formed from the columns $I_1,\ldots,I_n$. The singularities of a correlator arise when the minors appearing in the denominator of $A_n(C)$ vanish. A new feature at five points is that the little-group invariant Mandelstam variables are necessarily quadratic in the minors. We identify these invariants and uncover how they encode the factorization structure of the correlators.

\vskip 4pt
Our main application of the Grassmannian framework is to Yang--Mills theory and Einstein gravity, whose correlators necessarily involve several factorization channels.
We know from scattering amplitudes that these theories possess some of the richest hidden structures, none
of which are visible in their Lagrangians. For example, gluon amplitudes
decompose into color-ordered building blocks of striking simplicity~\cite{Parke:1986gb}, and graviton amplitudes are ``squares'' of
gluon amplitudes~\cite{Kawai:1985xq, Bern:2019prr}. Finding similar
structures for gluon and graviton correlators in de Sitter space has proven
difficult, not least because the correlators themselves are notoriously
complicated~\cite{Albayrak:2018tam, Albayrak:2019asr, Bonifacio:2022vwa, Armstrong:2023phb}. In the Grassmannian, these correlators simplify considerably, which makes the
search for such relations much easier, and in this paper we report partial progress in this direction.

\vskip 4pt
We find simple closed-form expressions for gluon correlators up to five points.
For an ordering
$\sigma = (a_1,a_2,\cdots, a_n)$ of the external legs, we define two
{\it energy minors}, ${\cal K}_\sigma \equiv (a_1 a_2 \cdots a_{n-1} \bar a_1)$
and $\bar {\cal K}_\sigma \equiv (\bar a_1 \bar a_2 \cdots \bar a_{n-1} a_1)$,
as well as the {\it Mandelstam minors}
$P_{\sigma,r} \equiv (a_1 \cdots a_{n-r} \,\bar a_1 \cdots \bar a_r)$, for
$r = 2,\cdots, n-2$. The energy minors control the energy singularities of
the correlator, while the Mandelstam minors vanish on its factorization
channels. For the helicity configuration $1^-2^- 3^+ \cdots n^+$, we further
introduce the {\it helicity minor} ${\cal H}_n \equiv (12\bar 3 \bar 4 \cdots \bar n)$.
Up to $n=5$, the Yang--Mills correlators then are 
\begin{align}
A(1^-2^-3^+) &= \sum_{\sigma}\frac{{\color{Brown}(12\bar3)^2} \hs f^{a_1a_2a_3}}{{\color{Purple}(a_1a_2\bar a_1)(\bar a_1\bar a_2 a_1)}}\,, \label{equ:intro-YM3}\\[4pt]
A(1^- 2^- 3^+ 4^+) &= \sum_{\sigma} \frac{{\color{Brown}(12 \bar 3 \bar 4)^2} \hs f^{a_1 a_2 b} f^{b a_3 a_4}}{{\color{Purple}(a_1 a_2 a_3 \bar a_1) (\bar a_1 \bar a_2 \bar a_3 a_1)}\, {\color{Green}(a_1 a_2 \bar a_1 \bar a_2)}}\,, \label{equ:intro-YM4}\\[4pt]
A(1^- 2^- 3^+ 4^+ 5^+) &=  \sum_{\sigma} \frac{{\color{Brown}(12\bar 3 \bar 4 \bar 5)^2} \hs f^{a_1 a_2 b_1} f^{b_1 a_3 b_2} f^{b_2 a_4 a_5}}{{\color{Purple}(a_1a_2 a_3 a_4 \bar a_1) (\bar a_1 \bar a_2\bar a_3 \bar a_4 a_1)}\, {\color{Green}(a_1 a_2 a_3 \bar a_1 \bar a_2) (\bar a_1 \bar a_2 \bar a_3 a_1 a_2)}}\,, \label{equ:intro-YM5}
\end{align}
where the sums run over the orderings of the external legs. Each term has
the same structure: the square of the helicity minor
${\color{Brown}{\cal H}_n}$ times the half-ladder color factor
$c_\sigma \equiv f^{a_1 a_2 b_1} f^{b_1 a_3 b_2} \cdots f^{b_{n-3} a_{n-1} a_n}$,
divided by the product of the two energy minors
${\color{Purple}{\cal K}_\sigma \bar{\cal K}_\sigma}$ and by the product of the
Mandelstam minors ${\color{Green}\prod_r P_{\sigma,r}}$.

\vskip 4pt
The same building blocks also determine the correlators in gravity. At three and four points, the double copy is as simple as it could be: we drop the color factors and square the helicity and energy minors of every term, while the Mandelstam minors still appear to the first power, as required by factorization. This gives
\begin{align}
A(1^-2^-3^+) &= \sum_{\sigma}\frac{{\color{Brown}(12\bar3)^4}}{{\color{Purple}(a_1a_2\bar a_1)^2(\bar a_1\bar a_2 a_1)^2}}\,, \label{equ:intro-GR3}\\[4pt]
A(1^- 2^- 3^+ 4^+) &= \sum_{\sigma} \frac{{\color{Brown}(12 \bar 3 \bar 4)^4}}{{\color{Purple}(a_1 a_2 a_3 \bar a_1)^2 (\bar a_1 \bar a_2 \bar a_3 a_1)^2}\, {\color{Green}(a_1 a_2 \bar a_1 \bar a_2)}}\,. \label{equ:intro-GR4}
\end{align}
At five points, the squaring is more subtle: the square of every Yang--Mills term still factorizes correctly, but does not have the correct flat-space limit. Instead, every term of the gravity correlator is a product of two Yang--Mills terms with different orderings of the legs of the same diagram. This is discussed in detail in Section~\ref{ssec:GR}.

\vskip 4pt
None of these formulas is derived from Feynman diagrams. The three-point functions are fixed by symmetry, and gluing them on the factorization channels leads to the four-point functions, which we prove to be unique. At five points, we show that our formulas factorize correctly on all internal lines and have the expected flat-space limits. For Yang--Mills theory, we also perform the Grassmannian integral explicitly and reproduce discontinuities of the known  wavefunction coefficients in momentum space. 

\vskip 4pt
It is tempting to apply the same formulas at higher multiplicity. Starting at
six points, however, the sum over orderings is no longer complete, since no
term of this form has poles on all three internal lines of a star diagram.
Capturing these diagrams will require a new ingredient. Finding it, and with
it the complete tree-level correlators of Yang--Mills theory and gravity, is
an important goal for future work.

\vskip 6pt
{\it Note added:} While this paper was being finalized, reference~\cite{Bala:2026pgr} appeared, which also derives the five-point generalization of the Yang--Mills and gravity correlators in the Grassmannian. Where a comparison is possible, our results agree. Moreover, reference~\cite{Adamo:2026dkh} showed that a chiral gauge theory in AdS$_4$, with non-standard boundary conditions, has MHV boundary correlators of Parke--Taylor form at any multiplicity, from which all tree-level correlators of Yang--Mills theory with Dirichlet boundary conditions can be reconstructed.

\paragraph{Outline} The plan of the paper is as follows: In Section~\ref{sec:grassmannian}, we review the Grassmannian representation of massless correlators in de Sitter space~\cite{Arundine:2026fbr} and extend it to higher-point wavefunction coefficients. 
In Section~\ref{sec:examples}, we apply the formalism to higher-derivative interactions in gauge theory. In Section~\ref{sec:YM+GR}, we derive correlators in Yang--Mills theory and gravity up to five points, and expose a double-copy relation between these results. Finally, we state our conclusions in Section~\ref{sec:conclusions}.

\vskip 4pt
Three appendices contain technical details: In Appendix~\ref{app:momentum}, we explicitly perform the integrals over the Grassmannian coordinates to reproduce known momentum-space results. In Appendix~\ref{app:fivecutting}, we derive the five-point cutting rule by gluing lower-point functions. Finally, in Appendix~\ref{app:Permutations}, we relate factorization to linear dependencies among the columns of the Grassmannian, as a first step towards on-shell diagrams.

\paragraph{Notation} Throughout the paper, we use natural units, $\hbar = c \equiv 1$, and the mostly-plus metric signature.
Although our narrative focuses mostly on de Sitter (dS) space, everything we say also holds for spinning correlators in Anti-de Sitter (AdS) space and the associated Lorentzian boundary conformal field theories (CFTs). 
We work in four bulk dimensions with a three-dimensional boundary, which is Euclidean in dS and Lorentzian in AdS.

\vskip 4pt 
We study $n$-point wavefunction coefficients on the boundary, which can be expressed as correlation functions of the dual currents:
\beq
	\psi_n(\underline{k}^\mu) \equiv \langle J_1^\pm \cdots J_n^\pm \rangle\,, 
\eeq
where $\underline{k}^\mu \equiv \{ k_1^\mu, \cdots\hspace{-1pt}, k_n^\mu\}$ is the set of boundary momenta. We denote the energies by $k_i \equiv |\vec k_i|$ and use the shorthands
$k_{ij\cdots} \equiv k_i + k_j + \cdots$ and $E \equiv k_{12\cdots n}$ for
the total energy.
The momenta $k_i^\mu$ can be expressed in terms of the spinor helicity variables $\lambda_i^\alpha$ and $\bar \lambda_i^\beta$.  We raise and lower the spinor indices using the left multiplication convention, $\lambda_\alpha=\epsilon_{\alpha\beta}\lambda^\beta$ and $\lambda^\alpha=\epsilon^{\alpha\beta}\lambda_\beta$, with $\epsilon_{12}=\epsilon^{21} \equiv 1$.  The spinor brackets are
$\langle ij\rangle \equiv \epsilon_{\alpha\beta}\lambda_i^\alpha\lambda_j^\beta$,
$\langle\bar\imath\bar\jmath\rangle \equiv \epsilon_{\alpha\beta}\bar\lambda_i^\alpha\bar\lambda_j^\beta$
and $\langle\bar\imath j\rangle \equiv \epsilon_{\alpha\beta}\bar\lambda_i^\alpha\lambda_j^\beta$,
normalized such that $k_i = \tfrac12\langle\bar\imath i\rangle$. 

\vskip 4pt
The columns
of the Grassmannian matrix $C$ are labeled by $\bar 1,\ldots,\bar n,1,\ldots,n$,
where the column $\bar\imath$ multiplies $\lambda_i$ and the column $i$
multiplies $\bar\lambda_i$, and $(I_1\cdots I_n)$ denotes the minor of $C$
made from the columns $I_1,\ldots,I_n$. The orthogonal Grassmannian has two
disconnected components, which we call the {\it right branch} and the
{\it left branch}: the minor $(\bar1\cdots\bar n)$ is nonzero on the right
branch and vanishes on the left branch (see Section~\ref{sec:grassmannian}).
Orderings of the external legs are
denoted by $\sigma = (a_1,\ldots,a_n)$. By a slight abuse of language, we
refer to the integrand $A_n(C)$ as the correlator.

\vskip 4pt
For the helicities $1^-2^-3^+\cdots n^+$, the numerators of the Yang--Mills and gravity correlators are powers of the {\it helicity minor} ${\cal H}_n \equiv (12\bar3\cdots\bar n)$.
The {\it energy minors} of an ordering $\sigma=(a_1,\ldots,a_n)$ are
\be
\begin{aligned}
{\cal K}_\sigma &\equiv (a_1\cdots a_{n-1}\hs\bar a_1)\,,\\
\bar{\cal K}_\sigma &\equiv (\bar a_1\cdots\bar a_{n-1}\hs a_1)\,.
\end{aligned}
\ee
Their product depends only on the first and the last leg of the ordering,
and defines the {\it energy factor} ${\cal K}_{a_1a_n} \equiv {\cal K}_\sigma\bar{\cal K}_\sigma$.
The {\it Mandelstam minors} are $P_{\sigma,r} \equiv (a_1 \cdots a_{n-r} \,\bar a_1 \cdots \bar a_r)$, for $r = 2,\ldots, n-2$, and their product defines the {\it Mandelstam factor}
\be
{\cal S}_\sigma \equiv \prod_{r=2}^{n-2} P_{\sigma,r}\,,
\ee
which is invariant under the little group.

\begin{itemize}
\item At four points, we write
\be
\begin{aligned}
S &\equiv (\bar1\bar2\hs12)\,,\\
T &\equiv (\bar1\bar4\hs14)\,,\\
U &\equiv (\bar1\bar3\hs13)\,,
\end{aligned}
\ee
for the minors associated with the three channels.
Unlike the Mandelstam invariants in flat space, their sum does not vanish, but instead defines
the {\it total energy variable} ${\cal E} \equiv S+T+U$. Flipping the sign of one of the three minors gives the {\it folded energy variables}
\be
  {\cal E}_S \equiv T+U -S \,, \quad
  {\cal E}_T \equiv S+U -T \,, \quad
  {\cal E}_U \equiv S+T-U\,,
 \ee
which satisfy ${\cal E}-{\cal E}_X = 2X$, for $X\in\{S,T,U\}$. On the right branch, ${\cal E}$ vanishes at the total energy singularity of the correlator, while ${\cal E}_X$ vanishes at singularities in which the signs of some of the external energies are flipped.

\item
At five points, we
define
\be
\begin{aligned}
S_{ij,m} &\equiv (\bar\imath\bar\jmath\bar m\hs ij)\,,\\
\bar S_{ij,m} &\equiv (ijm\hs\bar\imath\bar\jmath)\,,
\end{aligned}
\ee
for any three legs $i,j,m$. Their product is the Mandelstam factor of the corresponding ordering, ${\cal S}_{ij,m} \equiv S_{ij,m}\hs \bar S_{ij,m} = {\cal S}_\sigma$ for $\sigma=(i,j,m,\ldots)$. 
The total energy variable now has one component for every leg, ${\cal E}_m \equiv S_{ij,m}+S_{ik,m}+S_{il,m}$, where $i<j<k<l$ are the four legs other than $m$. On the right branch, all five components vanish at the total energy singularity. The analogs of the folded energy variables are
\be
{\cal E}_{ij,m} \equiv {\cal E}_m - 2\hs S_{ij,m}\,,
\ee
with one variable for each of the three diagrams in which the leg $m$ is attached to the middle vertex.
\end{itemize}

\newpage
\section{Cosmological Grassmannian}
\label{sec:grassmannian}

In this section, we review the Grassmannian representation of de Sitter correlators introduced in~\cite{Arundine:2026fbr} and develop the tools used in the rest of the paper. We first recall the integral formula for wavefunction coefficients and the kinematic constraints it imposes on the integrand. We then show how the kinematics of three- and four-point functions is encoded in the minors of the Grassmannian, and how the singularities of the correlators, both factorization channels and energy singularities, correspond to the vanishing of specific minors. Finally, we extend this dictionary to five points, where the kinematics becomes considerably richer.

\subsection{Wavefunction Coefficients}

In~\cite{Arundine:2026fbr}, it was shown that $n$-point wavefunction coefficients $\psi_n$ of massless fields in four-dimensional de Sitter space can be written as integrals over the orthogonal Grassmannian:\footnote{As shown in~\cite{Arundine:2026fbr}, and reviewed in Appendix~\ref{app:momentum}, the integral~\eqref{eq:masterint} only produces certain discontinuities of the wavefunction coefficient. This problem remains unresolved (but see~\cite{Huang:2026tsh, Nabavi:2026zyk}).}  
\be
    \label{eq:masterint}
     \psi_n(\Lambda) 
     = \int \frac{\dif^{n \times 2n} C}{\mathrm{GL}(n)} \, \delta(C \cdot Q \cdot C^T) \, \delta(C \cdot \Lambda) \, A_n(C) \,.
\ee
Here, the kinematic data is contained in the $2n\times 2$ matrix
\be
\Lambda \equiv \big(\lambda_1^\alpha, \ldots, \lambda_n^\alpha, \bar\lambda_1^\alpha, \ldots, \bar\lambda_n^\alpha\big)^T ,
\label{equ:Lambda}
\ee
whose rows are the spinor helicity variables $\lambda_i^\alpha$ and $\bar\lambda_i^\alpha$ of the $n$ external particles, with $\alpha=1,2$. For each particle, the bi-spinor $\lambda_i^\alpha\bar\lambda_i^\beta$ encodes the null four-vector $(k_i,\vec k_i)$, made from the spatial momentum $\vec k_i$ and the energy $k_i\equiv|\vec k_i|$, normalized such that $k_i = \tfrac12 \langle \bar \imath i \rangle$, where $\langle \bar \imath i \rangle \equiv \epsilon_{\alpha\beta} \bar \lambda_i^\alpha \lambda_i^\beta$.

\vskip 4pt
The integral is over $n\times 2n$ matrices $C$, modulo the action of $\mathrm{GL}(n)$ on their rows, i.e.~over $n$-planes in a $2n$-dimensional space. We label the columns of $C$ by $I \in \{\bar 1,\ldots,\bar n,1,\ldots,n\}$, so that the column $\bar\imath$ then multiplies $\lambda_i$ and the column $i$ multiplies $\bar\lambda_i$ in the product $C\cdot\Lambda$. We denote by $(I_1 I_2\cdots I_n)$ the minor of $C$ made from the columns $I_1,\ldots,I_n$, which is antisymmetric in its labels. The first delta function in~\eqref{eq:masterint} restricts the integral to planes that are null with respect to the symmetric bilinear form
\be
Q \equiv \begin{pmatrix} 0 & 1_{n\times n} \\ 1_{n\times n} & 0 \end{pmatrix} ,
\label{equ:Q}
\ee
which pairs the columns $i$ and $\bar\imath$. This defines the orthogonal Grassmannian $\mathrm{OGr}(n,2n)$. It consists of two disconnected components, which we will refer to as the ``left" and ``right" branches~\cite{maazouz2025}. They are distinguished by the minors that contain exactly one column from each pair $\{i,\bar\imath\}$: on the right branch, such a minor vanishes if it contains an odd number of unbarred columns, while on the left branch it vanishes if this number is even. In particular, the minor $(\bar1\cdots\bar n)$ is nonzero only on the right branch. On this branch, we can use the $\mathrm{GL}(n)$ redundancy to write $C=(1_{n\times n},\,-c)$, in which case the constraint $C\cdot Q\cdot C^T=0$ simply states that the $n\times n$ matrix $c$ is antisymmetric, $c_{ij}=-c_{ji}$. We will refer to this as the {\it standard chart}. The left branch is described in the same way after exchanging the columns $i$ and $\bar\imath$ for an odd number of legs. 

\vskip 4pt
An important feature of the representation~\eqref{eq:masterint} is that it makes conformal symmetry manifest~\cite{Arundine:2026fbr}. In spinor helicity variables, special conformal transformations are generated by the second-order differential operator
\be
\label{equ:Ktilde}
\tilde K_{\alpha\beta} \equiv \sum_{i=1}^n \frac{\partial^2}{\partial\lambda_i^{(\alpha}\,\partial\bar\lambda_i^{\beta)}}\,,
\ee
so that conformal symmetry imposes a second-order differential constraint on $\psi_n(\Lambda)$, which is hard to solve directly. In the Grassmannian, this constraint is solved by the delta functions alone: acting with $\tilde K_{\alpha\beta}$ on $\delta(C\cdot\Lambda)$ produces a factor of $C\cdot Q\cdot C^T$, which vanishes on the orthogonal Grassmannian. The right-hand side of~\eqref{eq:masterint} is therefore annihilated by $\tilde K_{\alpha\beta}$ for any function~$A_n(C)$.

\vskip 4pt
The second delta function in~\eqref{eq:masterint} imposes the $2n$ conditions $C\cdot\Lambda=0$. On the support of both delta functions, we then have $\Lambda^T\cdot Q\cdot\Lambda=0$, or equivalently
\be
\sum_{i=1}^n \big(\lambda_i^\alpha\bar\lambda_i^\beta+\lambda_i^\beta\bar\lambda_i^\alpha\big) = 0\,,
\ee
which is the conservation of the spatial momentum, $\sum_i \vec k_i=0$. The total energy, in contrast, is not conserved. Three of the $2n$ conditions are therefore constraints on the kinematics, while the remaining $2n-3$ conditions localize part of the integral. This leaves $(n-2)(n-3)/2$ integrals to be performed: none at three points, one at four points and three at five points.

\vskip 4pt
All dynamical information is contained in the function $A_n(C)$, which depends on the theory and on the helicities of the external particles. For massless theories at tree level, it is a rational function of the minors of $C$ that is subject to two kinematic constraints. First, the integrand must be invariant under $\mathrm{GL}(n)$ transformations. Since the measure and the delta functions together carry weight $n-3$, this requires
\be
A_n(G\cdot C) = (\det G)^{-(n-3)}\, A_n(C)\,, \qquad G\in \mathrm{GL}(n)\,,
\label{equ:GLn}
\ee
so that $A_n$ has degree $-(n-3)$ in the minors. Second, a little group transformation of the $i$-th particle, $\lambda_i\to t_i\hs\lambda_i$ and $\bar\lambda_i\to t_i^{-1}\bar\lambda_i$, can be absorbed by the inverse rescaling of the columns $i$ and $\bar\imath$ of $C$, which leaves the orthogonality constraint invariant. The weight of $A_n$ under this rescaling is therefore fixed by the helicities of the particles. Beyond these two constraints, the form of the function $A_n$ is determined by its singularities, to which we now turn.

\subsection{Kinematics Up to Four Points}
\label{ssec:fourpoint}

The singularities of a correlator arise where the minors in the denominator of $A_n(C)$ vanish. To describe them, we need to understand how the kinematics is encoded in the minors. At three points, the minors are completely determined by the kinematics. At four points, the minors that control the singularities are of two types: one is associated with the factorization channels of the correlator, the other is inherited from the three-point functions. The extension to five points is the subject of Section~\ref{ssec:higherMandel}.

\subsubsection*{Three points}

For $n=3$, the constraint $C\cdot\Lambda=0$ has a unique solution, so that the Grassmannian integral is completely localized. On the right branch, this solution is~\cite{Arundine:2026fbr}
\be
c_{ij} = \frac{\langle ij\rangle}{E}\,,
\label{equ:c3}
\ee
where $\langle ij\rangle\equiv\epsilon_{\alpha\beta}\lambda_i^\alpha\lambda_j^\beta$ and $E\equiv k_1+k_2+k_3$ is the total energy. The twenty minors of $C$ are of two types. First, there are the eight minors that contain exactly one column from each pair $\{i,\bar\imath\}$. On the right branch, the nonvanishing ones are
\be
(\bar1\bar2\bar3)=1\,,\qquad (12\bar 3)=c_{12}^2\,,\qquad (1\bar 23)=c_{13}^2\,,\qquad (\bar 123)=c_{23}^2\,.
\label{equ:pure3}
\ee
These minors appear in the numerators of the three-point functions, where they account for the helicities of the external legs. The remaining twelve minors contain both columns of one of the pairs $\{i,\bar\imath\}$. For every ordering $\sigma=(a_1,a_2,a_3)$ of the external legs, there are two such minors,
\be
\begin{aligned}
(\bar a_1\bar a_2\hs a_1) &= {\rm sgn}(\sigma)\,c_{a_1a_3}\,,\\[2pt]
(a_1a_2\hs\bar a_1) &= {\rm sgn}(\sigma)\,c_{a_1a_2}\hs c_{a_2a_3}\,,
\end{aligned}
\label{equ:E3}
\ee
which we will call {\it energy minors}.\footnote{The name ``energy minors'' reflects the fact that, through~\eqref{equ:c3}, these are the minors that control the dependence of the correlator on the total energy.}
Up to a sign, their product is the same for all orderings:
\be
(a_1a_2\hs\bar a_1)(\bar a_1\bar a_2\hs a_1) = -\hs{\rm sgn}(\sigma)\,{\cal K}\,,\qquad {\cal K}\equiv c_{12}\hs c_{23}\hs c_{31}\,.
\label{equ:K}
\ee
Moreover, this is the only independent combination of the minors that is invariant under the little group. All three-point functions are therefore given by a product of minors that is fixed by the helicities, divided by a power of ${\cal K}$. For example, the Yang--Mills three-point function is~\cite{Arundine:2026fbr}
\be
A(1^-2^-3^+) \,\propto\, \frac{(12\bar3)^2}{{\cal K}} = \frac{c_{12}^3}{c_{23}\hs c_{31}} \to \frac{\langle12\rangle^3}{\langle 23\rangle\langle 31\rangle}\hs \frac{1}{E}\,.
\label{equ:YM3-chart}
\ee
On the left branch, the roles of the barred and unbarred columns are exchanged. The identity matrix of the standard chart is then in the unbarred columns, the solution of the kinematic constraint is $c_{ij}=-\langle\bar\imath\bar\jmath\rangle/E$, with $\langle\bar\imath\bar\jmath\rangle\equiv\epsilon_{\alpha\beta}\bar\lambda_i^\alpha\bar\lambda_j^\beta$, and it is the minor $(a_1a_2\hs\bar a_1)$ that is linear in~$c_{a_1 a_3}$~\cite{Arundine:2026fbr}. Which of the two branches supports a given three-point function is determined by its numerator, which depends on both the helicities and the interaction. An example that will be relevant in Section~\ref{sec:examples} is the all-plus three-point function of the ${\rm Tr}(F^3)$ interaction,
\be
A(1^+2^+3^+) = \frac{\big((\bar 1 \bar 2 3)(\bar 1 2 \bar 3)(1 \bar 2 \bar 3)\big)^2}{\mathcal{K}^3} \,,
\label{equ:F3}
\ee
whose numerator consists of minors  with a single unbarred column, so that it lives on the left branch.

\subsubsection*{Four points}

At four points, the constraint $C\cdot\Lambda=0$ leaves one parameter undetermined. On the right branch, the solutions are~\cite{Arundine:2026fbr}
\be
c_{ij}(\tau) = \frac{\langle ij\rangle}{E} + \frac{\tau}{2}\hs \epsilon_{ijkl}\hs\langle\bar k\bar l\rangle\,,
\label{equ:c4}
\ee
where $E$ is now the total energy of the four external legs. The correlator is the integral of $A_4(c(\tau))$ over the parameter $\tau$, and its singularities in momentum space come from the residues at the poles of the integrand. These poles are zeros of two types of minors, which we discuss in turn.

\paragraph{Mandelstam minors} The first type of minor is associated with the factorization of the correlator on its internal lines. In momentum space, cutting the internal line of an $s$-channel exchange diagram relates the four-point function to a product of three-point functions~\cite{Arundine:2026fbr, Goodhew:2021oqg},
\be
	\label{equ:Res-S-delta-function}
	\mathop{\mathrm{Disc}}_{k_s^2}[\psi_4]
	=-\frac{1}{2 k_s}\sum_h  \mathop{\mathrm{Disc}}_{k_s^2}[\psi_{3,L}^{\hs (+h)}]\, \mathop{\mathrm{Disc}}_{k_s^2}[\psi_{3,R}^{ \hs(-h)}] \,,
\ee
where $k_s\equiv|\vec k_1+\vec k_2|$ is the energy of the exchanged particle, $h$ is its helicity and $\mathop{\mathrm{Disc}}_{k_s^2}[f]\equiv f(k_s)-f(-k_s)$, with fixed polarization structures. Each factor on the right-hand side has its own Grassmannian representation, with planes $C_L$ and $C_R$ in $\mathrm{OGr}(3,6)$, whose columns are labeled by the legs $(1,2,s)$ and $(s,3,4)$, respectively. The constraints $C_L\cdot\Lambda_L=0$ and $C_R\cdot\Lambda_R=0$ include two conditions that determine the spinors $\lambda_s$ and $\bar\lambda_s$ of the internal leg. Eliminating these spinors, the remaining four conditions take the form $C\cdot\Lambda=0$, for a plane $C\in\mathrm{OGr}(4,8)$ that is fixed by $C_L$ and $C_R$. We will say that $C$ is obtained by {\it gluing} $C_L$ and $C_R$.\footnote{This procedure is described in detail in~\cite{Arundine:2026fbr}, and in Appendix~\ref{sec:glue} for five points. For the glued plane to lie on the right branch of $\mathrm{OGr}(4,8)$, the planes $C_L$ and $C_R$ must lie on opposite branches of $\mathrm{OGr}(3,6)$. Which of the two factors lies on which branch is determined by their numerators, and not by the helicity of the internal leg alone; cf.~the discussion above~\eqref{equ:F3}. }

\vskip 4pt
In the standard chart, the gluing takes a remarkably simple form. The entries $c_{12}$ and $c_{34}$ of the four-point matrix are inherited from the two three-point matrices, while the entries that connect the two sides of the diagram are products of three-point entries:
\be
c_{lr} = c_{ls}\hs c_{sr}\,,\qquad l\in\{1,2\}\,,\ \,r\in\{3,4\}\,.
\label{equ:glue4}
\ee
Here, $c_{ls}$ and $c_{sr}$ are the entries of the matrices of $C_L$ and $C_R$ that involve the internal leg.\footnote{For the factor on the left branch, these matrices are defined in the standard chart with the columns $s$ and $\bar s$ exchanged. Depending on which of the two factors is on the left branch, the right-hand side of~\eqref{equ:glue4} comes with a sign, which we have absorbed into $c_{sr}$.} Explicitly, the glued matrix is
\be
c = \begin{pmatrix} 0 & c_{12} & c_{1s}c_{s3} & c_{1s}c_{s4} \\[1pt]  & 0 & c_{2s}c_{s3} & c_{2s}c_{s4}\\[1pt] & & 0 & c_{34}\\[1pt] & & & 0 \end{pmatrix} ,
\label{equ:glued4matrix}
\ee
where the entries below the diagonal are fixed by antisymmetry. The gluing therefore produces precisely those planes for which the $2\times2$ block $(c_{lr})$, with $l\in\{1,2\}$ and $r\in\{3,4\}$,  has rank one. This is a single condition on the matrix, namely the vanishing of the determinant of this block. As a minor of $C$, this determinant is
\be
S\equiv (\bar1\bar2 12) = c_{13}c_{24}-c_{14}c_{23}\,.
\ee
The counting works as expected: the two three-point matrices have six entries, of which one is removed by the rescaling $c_{ls}\to t\hs c_{ls}$, $c_{sr}\to t^{-1}c_{sr}$, which is the little group of the internal leg. The glued planes therefore form a five-dimensional hypersurface in the Grassmannian $\mathrm{OGr}(4,8)$.

\vskip 4pt
We will refer to the minors that vanish on a factorization channel as {\it Mandelstam minors}. At four points, there is one such minor for each of the three channels:
\be
\begin{aligned}
	S&\equiv  (\bar 1\bar 212 ) = c_{13}c_{24}-c_{14}c_{23}\,,\\
	T &\equiv (\bar 1\bar 414 ) = c_{13}c_{24}-c_{12}c_{34}\,,\\
	U &\equiv (\bar 1\bar 313 ) = -c_{14}c_{23}-c_{12}c_{34}\,.
\end{aligned}
\label{equ:STU-chart}
\ee
By orthogonality, the same minors are obtained from the complementary pairs of legs, for example, $S=(\bar3\bar434)$ on the right branch. On the line~\eqref{equ:c4}, the Mandelstam minor $S(\tau)$ is a quadratic polynomial in $\tau$, whose two roots, $\tau_s$ and~$\bar\tau_s$, are exchanged by $k_s\to-k_s$~\cite{Arundine:2026fbr}. The cutting rule~\eqref{equ:Res-S-delta-function} then requires that the function $A_4$ has a simple pole at $S=0$, with residue
\be
\underset{S=0}{\rm Res}\,A_4 = \sum_h A_{3,L}^{(+h)}A_{3,R}^{(-h)}\,.
\label{equ:fact4}
\ee
To evaluate the left-hand side of~\eqref{equ:fact4}, we need to know how the minors of $C$ behave on the factorization channel. Since the glued plane is fixed by $C_L$ and $C_R$, each of its minors can be written in terms of three-point minors. The result is~\cite{Arundine:2026fbr}
\be\label{equ:minors-factorized}
\begin{aligned}
(L_1L_2R_1R_2)&\ \xrightarrow{\ S=0\ }\ (L_1L_2\hs s)(R_1R_2\hs \bar s)+(L_1L_2\hs \bar s)(R_1R_2\hs s) \,, \\
(L_1L_2L_3R_1)&\ \xrightarrow{\ S=0\ }\	-(L_1L_2L_3)(R_1\hs s\hs \bar s)\,,\\
(L_1R_1R_2R_3)&\ \xrightarrow{\ S=0\ }\	\phantom{-}(L_1\hs s\hs \bar s)(R_1R_2R_3)\,,
\end{aligned}
\ee
where $L_i\in\{1,2,\bar1,\bar2\}$ and $R_i\in\{3,4,\bar3,\bar4\}$ denote columns on the two sides of the diagram, and $s$,~$\bar s$ are the columns of the internal leg.\footnote{These are exact identities if all three planes are normalized as in the standard chart; otherwise, they hold up to a common factor.} In each case, the columns of the internal leg are used to complete the minors of $C_L$ and $C_R$. The only minors that are not covered by these rules are those with all four columns on the same side of the diagram, $(12\bar1\bar2)$ and $(34\bar3\bar4)$. This is the Mandelstam minor $S$.

\paragraph{Energy minors} The second type of minor is not tied to a particular channel, but is inherited from the three-point functions. By~\eqref{equ:fact4}, the residue of $A_4$ on a factorization channel is a product of two three-point functions, whose denominators are made from the energy minors~\eqref{equ:E3}. The function $A_4$ must therefore contain minors that turn into these energy minors on the factorization channel. The rules~\eqref{equ:minors-factorized} tell us what these minors are. For example, on $S=0$, we have
\be
\begin{aligned}
(\bar1\bar2\bar3\hs 1) &\ \to\ (\bar1\bar2\hs 1)\hs(\bar3\hs s\hs\bar s)\,,\\
(123\hs\bar1) &\ \to\ (12\hs\bar1)\hs(3\hs s\hs\bar s)\,,
\end{aligned}
\label{equ:E4-glue}
\ee
where each term on the right-hand side is the product of an energy minor of the left three-point function, with the ordering $(1,2,s)$, and an energy minor of the right three-point function, with the ordering $(s,3,4)$. The product of the two minors on the left-hand side therefore reduces to ${\cal K}_L\hs{\cal K}_R$, the product of the factors~\eqref{equ:K} of the two three-point functions, up to a sign.

\vskip 4pt
More generally, for every ordering $\sigma=(a_1,a_2,a_3,a_4)$ of the external legs, we define the four-point energy minors $(\bar a_1\bar a_2\bar a_3\hs a_1)$ and $(a_1a_2a_3\hs\bar a_1)$. They reduce to products of three-point energy minors on the channel in which the legs $a_1$ and $a_2$ meet at a vertex. In the standard chart, we have
\be
\begin{aligned}
(\bar a_1\bar a_2\bar a_3\hs a_1) &= {\rm sgn}(\sigma)\,c_{a_1a_4}\,,\\[2pt]
(a_1a_2a_3\hs\bar a_1) &= -\hs c_{a_2a_3}\,{\rm Pf}(c)\,,
\end{aligned}
\label{equ:E4}
\ee
where ${\rm Pf}(c) \equiv c_{12}c_{34}-c_{13}c_{24}+c_{14}c_{23}$ is the Pfaffian of the matrix $c$. Comparing this to~\eqref{equ:E3}, we see how the energy minors arise from gluing. The first minor is a single entry of the matrix both at three and at four points, and~\eqref{equ:glue4} states that $c_{14}=c_{1s}c_{s4}$ is the product of the corresponding three-point entries. For the second minor, we use that ${\rm Pf}(c) = c_{12}c_{34}$ on $S=0$, so that $c_{23}\hs{\rm Pf}(c)$ becomes $(c_{12}c_{2s})(c_{s3}c_{34})$, which is again the product of two three-point minors of the same type.

\vskip 4pt
The energy minors therefore contain one ingredient that has no analog at three points, namely the Pfaffian of~$c$. To understand its meaning, it is useful to introduce the following combinations of the Mandelstam minors:
\be
\begin{aligned}
 {\cal E} \equiv S+T+U = -2\,{\rm Pf}(c)\,,  \qquad
  {\cal E}_S &\equiv T+U -S = -2\hs c_{12}c_{34}\,, \\
  {\cal E}_T &\equiv S+U -T = -2\hs c_{14}c_{23}\,, \\
  {\cal E}_U &\equiv S+T-U= +2\hs c_{13}c_{24}\,.
 \end{aligned}
 \label{equ:folded-chart}
 \ee
In terms of these variables, the product of the two energy minors of the ordering $\sigma$ is
\be
(a_1 a_2 a_3\hs \bar a_1) (\bar a_1 \bar a_2 \bar a_3\hs a_1) = -\frac{1}{4}\, {\cal E}\, {\cal E}_X\,,
\label{equ:EEX-chart}
\ee
where $X \in \{S,T,U\}$ is the channel in which the legs $a_2$ and $a_3$ meet. On the line~\eqref{equ:c4}, the variable ${\cal E}$ is linear in the parameter, ${\cal E}(\tau)=-2\hs\tau E$, and vanishes at $\tau=0$. At this point, the matrix $c$ has rank two and is given by $c_{ij}=\langle ij\rangle/E$, as at three points. The residue of the integrand at $\tau=0$ is singular in the limit $E\to0$, and the coefficient of this total energy singularity is the flat-space amplitude~\cite{Arundine:2026fbr}. We will therefore refer to ${\cal E}$ as the ``total energy" variable. The variables ${\cal E}_{S,T,U}$, in contrast, vanish where a single entry of $c$ vanishes. The residues at these points lead to singularities at ``folded'' values of the total energy, in which the signs of some of the external energies are flipped (see Appendix~\ref{app:momentum}).

\vskip 4pt
Finally, we note that the total energy variable and the Mandelstam minors are not independent. Since ${\cal E}-{\cal E}_S=2S$, we have ${\cal E}={\cal E}_S$ on the factorization channel $S=0$, which is the statement that the Pfaffian reduces to the product $c_{12}c_{34}$ of two three-point entries. In the same way, ${\cal E}_T+{\cal E}_U=2S$ implies that ${\cal E}_T=-{\cal E}_U$ on this channel.

\paragraph{Examples} To see how the two types of minors work together, it is instructive to look at a few explicit four-point functions. We take the helicities to be $1^-2^-3^+4^+$, so that the numerators are powers of the minor $(12\bar3\bar4)$. The simplest function that glues two Yang--Mills three-point functions in the $s$-channel is 
\be
A_{[1234]} \equiv \frac{(12\bar3\bar4)^2}{(123\hs\bar1)(\bar1\bar2\bar3\hs1)\,(12\hs\bar1\bar2)} \,\propto\, \frac{(12\bar3\bar4)^2}{{\cal E}\,{\cal E}_T\,S}\,,
\label{equ:YM4-term}
\ee
whose denominator consists of the two energy minors of the ordering $(1,2,3,4)$ and the Mandelstam minor of the channel in which the legs $1$ and $2$ meet. The second expression, which follows from~\eqref{equ:EEX-chart}, displays the singularities of this function: a factorization pole at $S=0$, the total energy pole at ${\cal E}=0$ and a folded singularity at ${\cal E}_T=0$. The first expression makes the factorization manifest. On $S=0$, the minor in the numerator factorizes according to the first rule in~\eqref{equ:minors-factorized} and the energy minors factorize as in~\eqref{equ:E4-glue}, so that
\be
\underset{S=0}{\text{Res}}\,A_{[1234]}= \frac{(12s)^2(\bar3\bar4\bar s)^2+(12\bar s)^2(\bar3\bar4s)^2}{(12\bar1)(\bar1\bar2 1)\hs(3\hs s\bar s)(\bar 3\hs s\bar s)} =\sum_{h=\pm}A(1^-2^-s^h)\hs A(3^+4^+s^{-h})\,.
\label{equ:4pt-fact}
\ee
There are no cross terms in the numerator, since the products $(12s)(12\bar s)$ and $(\bar3\bar4 s)(\bar3\bar4\bar s)$ vanish on both branches. The denominator is the product ${\cal K}_L\hs{\cal K}_R$, so that each term in the sum is the product of two three-point functions of the form~\eqref{equ:YM3-chart}, as required by~\eqref{equ:fact4}. As we will see in Section~\ref{ssec:YM}, the four-point function of Yang--Mills theory is a sum of functions of this type, one for each ordering of the external legs, dressed with color factors.

\vskip 4pt
Two further examples arise from the higher-derivative interactions ${\rm Tr}(F^4)$ and ${\rm Tr}(F^3)$, and will be the input for the five-point functions of Section~\ref{sec:examples}. The first is the contact diagram of the ${\rm Tr}(F^4)$ interaction,
\be
     A_{4,F^4} = \frac{(1 2 \bar 3 \bar 4)^2}{{\cal E}^{\hs 3}} \,.
     \label{equ:F4}
\ee
Since a contact diagram has no internal lines, this function contains no Mandelstam minors and is regular on all factorization channels. Its only singularity is the total energy pole, whose order is fixed by the dimension of the interaction. The second example is the $s$-channel exchange diagram with two ${\rm Tr}(F^3)$ vertices,
\be
     A_{4,F^3} = \frac{(1 2 \bar 3 \bar 4)^2}{{\cal E}^{\hs 3}} \hs \frac{T-U}{S} \,.
     \label{equ:F3F3}
\ee
This function has the same total energy pole, but also a pole at $S=0$. Using ${\cal E}={\cal E}_S$ and the gluing rule~\eqref{equ:glue4}, we find that its residue on this channel is $-\tfrac14\hs(c_{12}c_{1s}c_{2s})\hs(c_{s3}c_{s4}/c_{34}^3)$. The second factor is the three-point function~\eqref{equ:F3} with the legs $(s,3,4)$, and the first is its all-minus counterpart with the legs $(1,2,s)$, which is obtained from~\eqref{equ:F3} by exchanging barred and unbarred columns. This is the case if $C_R$ lies on the left branch; otherwise the columns $s$ and $\bar s$ are exchanged in both factors. The residue is therefore again a product of two three-point functions.

\subsection{Extension to Five Points}
\label{ssec:higherMandel}

We now extend the dictionary between kinematics and minors to five points. In this case, the constraint $C\cdot\Lambda=0$ leaves three parameters undetermined. On the right branch, the solutions can be written as
\be
c_{ij} = \frac{\langle ij\rangle}{E} + \frac{1}{2}\hs \epsilon_{ijklm}\hs\tau_m\hs\langle\bar k\bar l\rangle\,,
\label{equ:c5}
\ee
where $E$ is the total energy of the five external legs and the sum over $k$, $l$ and $m$ is implied. This is the direct analog of~\eqref{equ:c4}, with one parameter $\tau_m$ for every leg. The five parameters $\tau_m$ are not independent, since the shift $\tau_m\to\tau_m+\epsilon_{\alpha\beta}\hs\eta^\alpha\bar\lambda_m^\beta$, for an arbitrary spinor $\eta$, leaves the matrix $c$ invariant. We fix this redundancy by imposing
\be
\sum_{m=1}^5\tau_m\hs\lambda_m = 0\,,
\label{equ:tau-gauge}
\ee
which leaves three independent parameters.
The contributions to the correlator in momentum space are then residues at isolated points, each of which is specified by three conditions on the minors. As we will now show, this leads to a number of new features, both for the Mandelstam minors and for the energy minors.

\paragraph{Mandelstam minors} We first consider the factorization channel that separates the legs $1,2$ from the legs $3,4,5$. The corresponding cutting rule is
	\be
	\label{equ: 5pt-cutting}\mathop{\mathrm{Disc}}_{k_s^2}[\psi_5]
	=- \frac{1}{2 k_s} \sum_h \mathop{\mathrm{Disc}}_{k_s^2}[\psi_{3,L}^{ \hs (+h)}] \, \mathop{\mathrm{Disc}}_{k_s^2}[\psi_{4,R}^{\hs(-h)}]  \,,
	\ee
so that we now have to glue a plane $C_L\in\mathrm{OGr}(3,6)$, with the legs $(1,2,s)$, and a plane $C_R\in\mathrm{OGr}(4,8)$, with the legs $(s,3,4,5)$. This is done explicitly in Appendix~\ref{sec:glue}. In the standard chart, the result is the same as at four points: the entries $c_{12}$ and $c_{34},c_{35},c_{45}$ are inherited from the two factors, and
\be
c_{lr} = c_{ls}\hs c_{sr}\,,\qquad l\in\{1,2\}\,,\ \,r\in\{3,4,5\}\,.
\label{equ:glue5}
\ee
The $2\times3$ block $(c_{lr})$, with $l\in\{1,2\}$ and $r\in\{3,4,5\}$, is therefore the product of the column vector $(c_{1s},c_{2s})$ and the row vector $(c_{s3},c_{s4},c_{s5})$. The glued planes are those for which this block has rank one, i.e.~for which its two rows are proportional. In contrast to the situation at four points, this imposes two conditions on the matrix: the three $2\times2$ minors of the block must vanish, but only two of these conditions are independent. This is as it should be: of the three free parameters of the five-point function, only the one of the four-point function on the right-hand side of~\eqref{equ: 5pt-cutting} survives on the factorization channel. We will denote the corresponding eight-dimensional locus in $\mathrm{OGr}(5,10)$ by $Z_{12}$. In the same way, we define the locus $Z_{45}$ for the channel that separates the legs $1,2,3$ from the legs $4,5$. On this locus, the $3\times2$ block $(c_{lr})$, with $l\in\{1,2,3\}$ and $r\in\{4,5\}$, has rank one.

\vskip 4pt
The minors of the glued plane are again determined by the minors of the two factors. On $Z_{12}$, the rules~\eqref{equ:minors-factorized} are replaced by
\be\label{equ:5pt-minors-factorized}
\begin{aligned}
(L_1L_2R_1R_2R_3)&\ \xrightarrow{\ Z_{12}\ }\ (L_1L_2\hs s)(R_1R_2R_3\hs\bar s)+(L_1L_2\hs\bar s)(R_1R_2R_3\hs s) \,, \\
(L_1L_2L_3R_1R_2)&\ \xrightarrow{\ Z_{12}\ }\	\phantom{-}(L_1L_2L_3)(R_1R_2\hs s\hs\bar s)\,,\\
(L_1R_1R_2R_3R_4)&\ \xrightarrow{\ Z_{12}\ }\	-(L_1\hs s\hs\bar s)(R_1R_2R_3R_4)\,,
\end{aligned}
\ee
where $L_i\in\{1,2,\bar1,\bar2\}$ and $R_i\in\{3,4,5,\bar3,\bar4,\bar5\}$. The minors that vanish on $Z_{12}$ are those that are not covered by these rules, i.e.~those that contain all four columns $1,2,\bar1,\bar2$ or five of the columns~$R_i$. There are six minors of the first type:
\be
(\bar1\bar2\bar r\hs 12)\quad {\rm and} \quad (12\hs r\hs\bar1\bar2)\,,\qquad r=3,4,5\,.
\label{equ:six-minors}
\ee
In the standard chart, the first three are the $2\times2$ minors of the off-diagonal block~\eqref{equ:glue5}, while the last three are linear combinations of these, $(12\hs r\hs\bar1\bar2) = \sum_{r'} c_{rr'}\hs(\bar1\bar2\bar r'12)$.

\vskip 4pt
Unlike at four points, every one of these minors contains an unpaired column, $r$ or $\bar r$, and hence carries little group weight. The minors must therefore appear in pairs. By analogy with the four-point minor $S=(\bar1\bar2\hs12)$, we define the {\it Mandelstam minors}
\be
\begin{aligned}
S_{12,3}&\equiv(\bar1\bar2\bar3\hs 12) = c_{14}c_{25}-c_{15}c_{24}\,, \\[2pt]
\bar S_{12,3}&\equiv(123\hs\bar1\bar2) = c_{13}\hs(c_{24}c_{35}-c_{25}c_{34}) - c_{23}\hs(c_{14}c_{35}-c_{15}c_{34})\,,
\end{aligned}
\label{equ:S123}
\ee
and similarly $S_{a_1a_2,a_3}$ and $\bar S_{a_1a_2,a_3}$ for any three legs. The first minor is $S$ with the column $\bar3$ of the third leg added. In the standard chart, it is therefore still a $2\times2$ minor of the matrix $c$. More generally, if we label the four-point Mandelstam minors by the corresponding pair of legs, $S_{ij}\equiv(\bar\imath\bar\jmath\hs ij)$, so that $S=S_{12}$, $T=S_{14}$ and $U=S_{13}$, then $S_{ij,m}=(\bar\imath\bar\jmath\bar m\hs ij)$ is obtained from $S_{ij}$ by adding the column $\bar m$ of a fifth leg. The bar on $\bar S_{ij,m}$ indicates that all barred and unbarred columns are exchanged. Both minors are symmetric under the exchange of $a_1$ and $a_2$, and their product is invariant under the little group. We will refer to this product as the {\it Mandelstam factor} and write it as
\be
{\cal S}_{a_1a_2,a_3} \equiv S_{a_1a_2,a_3}\hs\bar S_{a_1a_2,a_3}\,.
\label{equ:S5}
\ee
A novel feature of these minors is that a single pair encodes two different factorization channels. Indeed, by orthogonality, the same minors can be written in terms of the complementary pair of legs. On the right branch, we have
\be
\begin{aligned}
S_{12,3} &= (\bar1\bar2\bar3\hs 12)=(\bar3\bar4\bar5\hs 45)= S_{45,3}\,,\\ \bar S_{12,3} &= (123\hs\bar1\bar2)= -(345\hs\bar4\bar5)= -\bar S_{45,3}\,,
\end{aligned}
\label{equ:5pt-Mandelstams}
\ee
so that they must vanish on $Z_{45}$ as well as on $Z_{12}$, and the Mandelstam factor is antisymmetric under the exchange of the two pairs of legs, ${\cal S}_{12,3}=-{\cal S}_{45,3}$. The pair $\{S_{12,3},\bar S_{12,3}\}$ therefore encodes both the channel $(12)(345)$ and the channel $(123)(45)$. These are the two channels of the double-exchange diagram in which the legs $1,2$ and $4,5$ meet at the two outer vertices, while the leg $3$ is attached to the middle vertex. To see how this is possible, we set the first minor in~\eqref{equ:S123} to zero by writing $c_{lr}=u_l\hs w_r$, for $l\in\{1,2\}$ and $r\in\{4,5\}$. The second minor then factorizes:
\be
\bar S_{12,3}\,\big|_{S_{12,3}=0} = (u_2\hs c_{13}-u_1\hs c_{23})\hs(w_4\hs c_{35}-w_5\hs c_{34}) \equiv S_L \hs S_R \,.
\label{equ:Sfactor}
\ee
The locus on which both Mandelstam minors vanish therefore has two components. The factor $S_L$ vanishes if $c_{l3}\propto u_l$, which is the rank condition that defines $Z_{12}$. The factor $S_R$ vanishes if $c_{3r}\propto w_r$, which is the rank condition that defines $Z_{45}$.\footnote{After imposing $C\cdot\Lambda=0$, this locus consists of four lines in the three-dimensional space of the remaining parameters. This is the analog of the two roots $\tau_s$ and $\bar\tau_s$ at four points. On the left branch, the roles of $S_{12,3}$ and $\bar S_{12,3}$ are exchanged; see Appendix~\ref{app:fivecutting}.}

\vskip 4pt
The factorization~\eqref{equ:Sfactor} has a simple interpretation. On $Z_{12}$, we have $u_l=c_{ls}$ and $w_r=c_{sr}$ by~\eqref{equ:glue5}, so that the factor $S_R$ becomes
\be
S_R = c_{s4}c_{35}-c_{s5}c_{34}\,,
\label{equ:SR}
\ee
which is the Mandelstam minor of the four-point function with the legs $(s,3,4,5)$, in the channel in which this function factorizes further. Similarly, on $Z_{45}$, the factor $S_L = c_{13} c_{2s'}-c_{1s'}c_{23}$ is the Mandelstam minor of the four-point function with the legs $(1,2,3,s')$. The five-point Mandelstam minor $\bar S_{12,3}$ is thus the product of the four-point Mandelstam minors of the two sub-diagrams. As a consequence, if $A_5$ has simple poles in $S_{12,3}$ and $\bar S_{12,3}$, then its residue on $Z_{12}$ still has a pole at $S_R=0$, where both internal lines of the diagram are cut. As we argue in Appendix~\ref{app:fivecutting}, the cutting rule~\eqref{equ: 5pt-cutting} requires that 
\be
S_{12,3}\hs \bar S_{12,3} \hs A_5\ \xrightarrow{\ Z_{12}\ }\ S_R\hs \sum_h A_{3,L}^{(+h)}A_{4,R}^{(-h)}\,,
\label{equ:fact5}
\ee
where the factor of $S_R$ on the right-hand side arises from the factorized form of $\bar S_{12,3}$ in~\eqref{equ:Sfactor}. An analogous expression holds on $Z_{45}$. For a function with several Mandelstam factors, the above factorization holds for each pair of the Mandelstam minors separately.

\vskip 4pt
Since there is one pair of Mandelstam minors for every cubic diagram, there are 15 Mandelstam factors. These are not independent. For example, the orthogonality of the Grassmannian implies that\footnote{The form of this identity resembles the Jacobi identity for the color factors of the corresponding diagrams. However, the Mandelstam factors are even under the exchange of the legs $4$ and $5$, while the color factors are odd.}
\be
{\cal S}_{12,3}+{\cal S}_{12,4}+{\cal S}_{12,5}=0\,,
\label{equ:Mandel-rel}
\ee
and similarly for every other pair of legs. Nine of these ten relations are independent, so that only six of the 15 Mandelstam factors are independent.

\paragraph{Energy minors} As at four points, the energy minors are those that reduce to energy minors of the lower-point functions on each factorization channel.
For the ordering $(1,2,3,4,5)$, the rules~\eqref{equ:5pt-minors-factorized} give
\be
\begin{aligned}
(\bar1\bar2\bar3\bar4\hs 1) &\ \xrightarrow{\ Z_{12}\ }\ (\bar1\bar2\hs 1)\hs(\bar3\bar4\hs s\hs\bar s) \,,\\
(1234\hs\bar1) &\ \xrightarrow{\ Z_{12}\ }\ (12\hs\bar1)\hs(34\hs s\hs\bar s) \,,
\end{aligned}
\label{equ:E5-glue}
\ee
where the right-hand sides are products of an energy minor of the three-point function with the ordering $(1,2,s)$ and an energy minor of the four-point function with the ordering $(s,3,4,5)$. The same two minors also have the correct behavior on the second factorization channel of the diagram,
\be
\begin{aligned}
(\bar1\bar2\bar3\bar4\hs 1) &\ \xrightarrow{\ Z_{45}\ }\ (\bar1\bar2\bar3\hs 1)\hs(\bar4\hs s'\hs\bar s') \,,\\
(1234\hs\bar1) &\ \xrightarrow{\ Z_{45}\ }\ (123\hs\bar1)\hs(4\hs s'\hs\bar s')\,,
\end{aligned}
\label{equ:E5-glue2}
\ee
where they reduce to energy minors of the four-point function with the ordering $(1,2,3,s')$ and of the three-point function with the ordering $(s',4,5)$.

\vskip 4pt
For a general ordering $\sigma=(a_1,\ldots,a_5)$ of the external legs, the five-point energy minors are $(\bar a_1\bar a_2\bar a_3\bar a_4\hs a_1)$ and $(a_1a_2a_3a_4\hs\bar a_1)$. 
To write them in the standard chart, we first define
\be
{\cal E}_m \,\equiv\, S_{ij,m}+S_{ik,m}+S_{il,m} \,=\, 2\hs(-1)^m\,{\rm Pf}(c_{\hat m})\,,
\label{equ:epsbar}
\ee
where $i<j<k<l$ are the four legs other than $m$, and $c_{\hat m}$ is the $4\times4$ matrix that is obtained from $c$ by removing its $m$-th row and column.\footnote{\label{fn:left}On the left branch, the roles of the barred and unbarred columns, and hence of the minors $S_{ij,m}$ and $\bar S_{ij,m}$, are exchanged. The variables ${\cal E}_m$ are then replaced by $\bar{\cal E}_m\equiv\bar S_{ij,m}+\bar S_{ik,m}+\bar S_{il,m}$.} In words, ${\cal E}_m$ is the sum of the Mandelstam minors $S_{ij,m}$ of the three diagrams in which the leg $m$ is attached to the middle vertex, in the same way that ${\cal E}$ is the sum of the three Mandelstam minors at four points. In the standard chart, it is the Pfaffian of the matrix of the other four legs; for example, ${\cal E}_5=-2\hs(c_{12}c_{34}-c_{13}c_{24}+c_{14}c_{23})$. In terms of these variables, the energy minors are
\be
\begin{aligned}
(\bar a_1\bar a_2\bar a_3\bar a_4\hs a_1) &= {\rm sgn}(\sigma)\,c_{a_1a_5}\,,\\[2pt]
(a_1a_2a_3a_4\hs\bar a_1) &= \frac{1}{4}\,{\rm sgn}(\sigma)\,{\cal E}_{a_1}{\cal E}_{a_5}\,,
\end{aligned}
\label{equ:E5-chart}
\ee
so that their product, which we will call the {\it energy factor}, depends only on the first and the last label of the ordering:
\be
\label{equ:E15}
{\cal K}_{a_1a_5} \equiv (a_1a_2a_3a_4\hs\bar a_1)(\bar a_1\bar a_2\bar a_3\bar a_4\hs a_1)=\frac{1}{4}\,c_{a_1a_5}\,{\cal E}_{a_1}{\cal E}_{a_5}\,.
\ee
The notation is chosen by analogy with the three-point product~\eqref{equ:K}; at four points, the corresponding product is~\eqref{equ:EEX-chart}.

\vskip 4pt
The behavior of the variables ${\cal E}_m$ on the factorization channels follows from~\eqref{equ:glue5}. To describe it, it is useful to introduce the five-point analogs of the variables ${\cal E}_{S,T,U}$ in~\eqref{equ:folded-chart},
\be
{\cal E}_{ij,m}\,\equiv\,{\cal E}_m-2\hs S_{ij,m}\,,
\label{equ:folded5}
\ee
which, like ${\cal E}_{S,T,U}$, are products of two entries of the matrix $c$. On $Z_{12}$, the minors $S_{12,m}$ vanish, so that ${\cal E}_m$ reduces to ${\cal E}_{12,m}$ for $m=3,4,5$. Including the remaining two variables, we find
\be
\begin{aligned}
{\cal E}_1&\to c_{2s}\,{\cal E}_R\,,&\qquad {\cal E}_3&\to {\cal E}_{12,3}=-2\hs c_{12}c_{45}\,,\\
{\cal E}_2&\to -c_{1s}\,{\cal E}_R\,,&\qquad {\cal E}_4&\to {\cal E}_{12,4}=+2\hs c_{12}c_{35}\,,\\
& &\qquad {\cal E}_5&\to {\cal E}_{12,5}=-2\hs c_{12}c_{34}\,,
\end{aligned}
\label{equ:eps-Z12}
\ee
where ${\cal E}_R$ is the total energy variable of the four-point function with the legs $(s,3,4,5)$. We see that ${\cal E}_1$ and ${\cal E}_2$ carry the total energy singularity of the four-point function on the right, while ${\cal E}_{3}$, ${\cal E}_{4}$ and ${\cal E}_{5}$ are products of the entry $c_{12}$ of the three-point function on the left and an entry of the four-point matrix. The statement about $\mathcal{E}_{3}, \: \mathcal{E}_4$ and $\mathcal{E}_5$ is the analog of the four-point statement that ${\cal E}={\cal E}_S$ on $S=0$. The analogous statement holds on $Z_{45}$, where ${\cal E}_4\to-c_{s'5}\,{\cal E}_L$ and ${\cal E}_5\to c_{s'4}\,{\cal E}_L$ carry the total energy singularity of the four-point function with the legs $(1,2,3,s')$, while ${\cal E}_{1}$, ${\cal E}_{2}$ and ${\cal E}_{3}$ are proportional to $c_{45}$.

\vskip 4pt
We can now identify the total energy singularity of the five-point function. It arises at the point at which the matrix $c$ has rank two, where it is again given by $c_{ij}=\langle ij\rangle/E$. This is the point at which all five variables ${\cal E}_m$ vanish, as can be shown using the Schouten identities for spinor brackets. In fact, on the solutions~\eqref{equ:c5}, with the condition~\eqref{equ:tau-gauge}, we find
\be
{\cal E}_m=-2\hs E\hs\tau_m\,,
\label{equ:E-tau}
\ee
which is the direct analog of ${\cal E}(\tau)=-2\hs E\hs\tau$ at four points. The variables ${\cal E}_m$ are therefore the five components of a single total energy variable: the label $m$ does not refer to a different energy, but to a direction in the space of parameters. In contrast to the situation at four points, the total energy point is thus not specified by a single condition, but by three: by~\eqref{equ:tau-gauge}, the variables satisfy $\sum_m{\cal E}_m\hs\lambda_m=0$, so that the vanishing of any three of the ${\cal E}_m$ generically implies the vanishing of the remaining two. The Mandelstam minors provide an alternative. While the minors $S_{a_1a_2,a_3}$ are generically nonzero at the total energy point, the minors $\bar S_{a_1a_2,a_3}$ are linear in the variables ${\cal E}_m$,
\be
\bar S_{a_1a_2,a_3} = \frac{1}{2}\big(c_{a_1a_3}\hs{\cal E}_{a_1}+c_{a_2a_3}\hs{\cal E}_{a_2}\big)\,,
\label{equ:S-eps}
\ee
and therefore all vanish there. The total energy point can thus also be specified by the vanishing of one of the minors $\bar S_{a_1a_2,a_3}$ and two of the variables ${\cal E}_m$, one from each of the two outer vertices of the corresponding diagram. We will see examples of both possibilities in Section~\ref{sec:examples}.

\paragraph{Example} To see how the Mandelstam and energy minors work together at five points, we consider the analog of the four-point function~\eqref{equ:YM4-term}. For the helicities $1^-2^-3^+4^+5^+$, the numerator is the square of the minor $(12\bar3\bar4\bar5)$, and we take
\be
A_{[12345]} \equiv \frac{(12\bar3\bar4\bar5)^2}{(1234\hs\bar1)(\bar1\bar2\bar3\bar4\hs1)\,(123\hs\bar1\bar2)(\bar1\bar2\bar3\hs12)} = \frac{(12\bar3\bar4\bar5)^2}{{\cal K}_{15}\,{\cal S}_{12,3}}\,,
\label{equ:YM5-term}
\ee
whose denominator consists of the energy factor of the ordering $(1,2,3,4,5)$ and the Mandelstam factor of the diagram in which the legs $1,2$ and $4,5$ meet at the two outer vertices. The Mandelstam factor vanishes on $Z_{12}$ and on $Z_{45}$, while three of the factors in the denominator, ${\cal E}_1$, ${\cal E}_5$ and $\bar S_{12,3}$, vanish at the total energy point; see~\eqref{equ:E15} and~\eqref{equ:S-eps}. On $Z_{12}$, the minor in the numerator factorizes according to the first rule in~\eqref{equ:5pt-minors-factorized},
\be
(12\bar3\bar4\bar5)\ \xrightarrow{\ Z_{12}\ }\ (12s) (\bar3\bar4\bar5\hs \bar s) + (12\bar s)(\bar3\bar4\bar5\hs s) \,,
\label{equ:H5-fact}
\ee
and the energy minors factorize as in~\eqref{equ:E5-glue}, so that
\be
\begin{aligned}
S_{12,3}\hs\bar S_{12,3}\,A_{[12345]}\ &\xrightarrow{\ Z_{12}\ }\ \frac{(12s)^2(\bar3 \bar4\bar5\hs\bar s)^2+(12\bar s)^2(\bar3\bar4\bar5\hs s)^2}{(12\bar1)(\bar1\bar2 1)\, (34\hs s\bar s)(\bar3\bar4\hs s\bar s)}\\[4pt]
&\ \;=\ S_R\sum_{h=\pm} A(1^-2^-s^{h})\, A(3^+4^+5^+s^{-h})\,.
\end{aligned}
\label{equ: 5ptLeftFactorize}
\ee
As at four points, there are no cross terms in the numerator. The first factor in each term is the three-point function~\eqref{equ:YM3-chart}, and the second is the four-point function~\eqref{equ:YM4-term} for the ordering $(s,3,4,5)$, whose Mandelstam minor is $S_R$. The result therefore has the form required by~\eqref{equ:fact5}. In the same way, the rules~\eqref{equ:E5-glue2} imply that $A_{[12345]}$ factorizes on $Z_{45}$ into a four-point function with the legs $(1,2,3,s')$ and a three-point function with the legs $(s',4,5)$, with the important caveat that the four-point factor appearing here is only part of the Yang--Mills four-point function.

\newpage
\section{Higher-Derivative Examples}
\label{sec:examples}

In the previous section, we described how the kinematics of the correlators is encoded in the minors of the orthogonal Grassmannian. We now show how this information can be used to bootstrap the function $A_n(C)$ in a few examples. We will do so at five points, for external spin-1 currents, where all of the new features described in Section~\ref{ssec:higherMandel} come into play. To isolate individual diagrams, we consider gauge fields with the higher-derivative interactions $\mathrm{Tr}(F^k)$ in the bulk of dS$_4$, for $k=3,4,5$. These interactions generate every topology that appears at five points: a contact diagram from $\mathrm{Tr}(F^5)$, a single-exchange diagram from $\mathrm{Tr}(F^3)$ and $\mathrm{Tr}(F^4)$, and a double-exchange diagram from $\mathrm{Tr}(F^3)$ alone.
The correlators of Yang--Mills theory itself are the subject of Section~\ref{ssec:YM}.

\vskip 4pt
Throughout this section, we work on the right branch and in the standard chart, where the correlator is a function $A_5(c_{ij})$ that must scale as $\prod_i t_i^{-2h_i-2}$ under the little group~\cite{Arundine:2026fbr}. For the exchange diagrams, the right-branch support for the helicity assignments of our choice is enforced by consistent factorization. It is convenient to work directly with the entries $c_{ij}$ since, unlike the minors, they are independent variables. The building blocks of Section~\ref{ssec:higherMandel} scale as
\be
\begin{aligned}
c_{ij}&\to t_i\hs t_j\hs c_{ij}\,,&\qquad \bar S_{12,3}&\to t_1t_2\hs t_3^2\hs t_4t_5\hs \bar S_{12,3}\,,\\
{\cal E}_m&\to\Big(\prod_{i\neq m}t_i\Big)\hs{\cal E}_m\,,&\qquad S_{12,3}&\to t_1t_2\hs t_4t_5\hs S_{12,3}\,.
\end{aligned}
\label{equ:LG-weights}
\ee
We do not keep track of overall numerical factors.

\subsection{Contact Interaction}
\label{ssec:contact}

\begin{figure}
    \centering
    \includegraphics[width=0.33\linewidth]{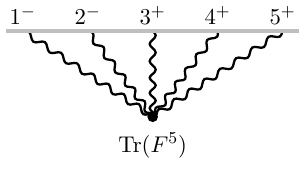}
    \caption{Five-gluon contact interaction.}
    \label{fig:contact-f5}
\end{figure}

We begin with the contact diagram of the $\mathrm{Tr}(F^5)$ interaction, for the helicities $(--+++)$; see Figure~\ref{fig:contact-f5}. Since this diagram has no internal lines, its denominator cannot contain any Mandelstam minors, but only the energy variables ${\cal E}_m$.\footnote{There is also a representative of the same diagram supported on the left branch, whose denominator is given by the less symmetric combination $\bar{\cal E}_1 \bar{\cal E}_2 \bar{\cal E}_m^3$, for any $m = 3,4,5$, where $\bar{\cal E}_m$ are the left-branch counterparts of the variables ${\cal E}_m$ introduced in Section~\ref{ssec:higherMandel}. Factorization forbids this ambiguity for exchange diagrams.} A contact diagram is only singular at vanishing total energy, $E = \sum_i |\vec k_i| = 0$. In the Grassmannian, this singularity arises from the total energy point, at which all ${\cal E}_m$ vanish. As explained in Section~\ref{ssec:higherMandel}, this point is specified by the vanishing of any three of the ${\cal E}_m$, which then make up the denominator of the correlator. For the given helicities, it is natural to choose the three variables that are associated with the legs of positive helicity. This leads to the ansatz
\be
    A_5^{--+++} = \frac{N(c_{ij})}{({\cal E}_3 \hs {\cal E}_4 \hs {\cal E}_5)^p} \,,
    \label{equ:contact-ansatz}
\ee
where $N(c_{ij})$ is an unknown polynomial and $p$ is an unknown exponent.

\vskip 4pt
Two conditions fix the numerator and the exponent. First, the degree of $N$ is determined by the dimension of the operator in the bulk Lagrangian. As we show in Appendix~\ref{app:momentum}, the order of the pole at $E=0$ that is generated in momentum space is $\deg(N)+1$. For the $\mathrm{Tr}(F^5)$ interaction, the order of this pole is $\dim(\mathrm{Tr}(F^5)) -3 = 7$, so that $\deg(N) = 6$. Second, the correlator must have the correct scaling under the little group. To impose this, we write $d_i$ for the number of times that the label $i$ appears in a monomial of $N$. Using~\eqref{equ:LG-weights}, we then need
\be
    d_{1,2} - 3p = 0 \,,\quad
    d_{3,4,5} - 2p = -4 \,,\quad
    \sum_i d_i  = 2 \hs \mathrm{deg}(N) = 12 \,.
\label{equ:contact-LG}
\ee
Adding the first two conditions gives $\sum_i d_i = 12p - 12$, so that $p = 2$ and $d_{3,4,5} = 0$. The labels $3,4,5$ therefore do not appear in the numerator, which must be a power of $c_{12}$:
\be
    \boxed{A^{--+++}_5 = \frac{c_{12}^6}{({\cal E}_3 \hs {\cal E}_4 \hs {\cal E}_5)^2}} \:.
    \label{equ:contact}
\ee
The result~\eqref{equ:contact} can be integrated to momentum space, where it reproduces the correlator of the contact diagram. Indeed, as we show in Appendix~\ref{app:fivepointsws}, one gets
\be
    \int \dif \mu(\tau) \: A_5^{--+++}(\tau) \propto \frac{\langle12\rangle^2\langle\bar3\bar4\rangle\langle\bar4\bar5\rangle\langle\bar5\bar3\rangle}{E^7} \,,
\ee
where the explicit measure $\dif \mu(\tau)$ is discussed in Appendix~\ref{app:momentum}.
As expected, the coefficient of the leading singularity at $E=0$ is the associated scattering amplitude.

\subsection{Single Exchange}
\label{ssec:singleexchange}

\begin{figure}[t!]
    \centering
    \includegraphics[width=0.33\linewidth]{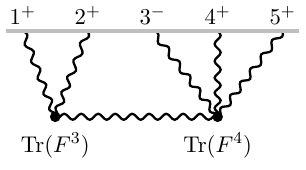}
    \caption{Single gluon exchange between the cubic and the quartic vertices.}
    \label{fig:exchange-f3-f4}
\end{figure}

Next, we consider the single-exchange diagram with a $\mathrm{Tr}(F^3)$ vertex, to which the legs $1,2$ are attached, and a $\mathrm{Tr}(F^4)$ vertex, to which the legs $3,4,5$ are attached; see Figure~\ref{fig:exchange-f3-f4}. We take the helicities to be $(++-++)$. This diagram arises from gluing the three-point function $A_3^{++(h)}$ and the four-point function $A_4^{(-h)-++}$ with $h = +$, rather than their discontinuities as in~\eqref{equ: 5pt-cutting}. This is because the $\mathrm{Tr}(F^3)$ interaction only produces three-point functions in which all helicities are equal, such as~\eqref{equ:F3}, and likewise the $\mathrm{Tr}(F^4)$ interaction vanishes with an odd number of negative helicities.\footnote{More precisely, in the term with $h = +$, the terms with negative energy $-k_s$ vanish on both factors, since e.g.~$\psi_3^{+++}(-k_s)$ in~\eqref{equ: 5pt-cutting} can also be read as $\psi_3^{++-} \big|_{\lambda_s \leftrightarrow \bar \lambda_s} = 0$, and similarly $\psi_4^{--++}(-k_s)=0$. On the other hand, in the term with $h=-$, only the terms with negative energy $-k_s$ survive for precisely the same reason. It follows that the contribution from $h = -$ amounts purely to the term in the first line of~\eqref{equ:5pt-minors-factorized} where the columns $(s)$ and $(\bar s)$ are swapped, which effectively glues to the same function in $\mathrm{OGr}(5,10)$. For this reason, it is safe to only consider the term with $h = +$ with the lower-point Grassmannian representatives of the \emph{full} correlators~\eqref{equ:F3} and~\eqref{equ:F4}, as we do in the rest of this section.} The two factors then live on the left and the right branch, respectively, which implies that the five-point correlator lives on the right branch.

\vskip 4pt
The presence of an internal line enriches the structure of the denominator. It must now contain a pair of Mandelstam minors that vanishes on the factorization locus $Z_{12}$, which we take to be $S_{12,3}$ and $\bar S_{12,3}$. Since the total energy point lies on the surface $\bar S_{12,3} = 0$ (see Appendix~\ref{app:fivepointsws}), only two of the variables ${\cal E}_m$ are then needed to specify it. Their behavior on the factorization locus, given in~\eqref{equ:eps-Z12}, tells us which ones to choose: ${\cal E}_1$ and ${\cal E}_2$ carry the total energy singularity of the four-point function on the right, while ${\cal E}_3$, ${\cal E}_4$ and ${\cal E}_5$ carry the singularity of the three-point function on the left. Taking one variable of each type, we are led to the ansatz
\be
    A_5^{++-++} = \frac{N(c_{ij})}{S_{12,3} \hs \bar S_{12,3} \hs {\cal E}_2^{\hs p} \hs {\cal E}_4^{\hs q}} \,.
    \label{equ:single-ansatz}
\ee
It is easy to check that any alternative choice of denominator, such as ${\cal E}_1^{\hs a} \hs {\cal E}_2^{\hs p-a} \hs {\cal E}_4^{\hs q-b} \hs {\cal E}_5^{\hs b}$, would lead to the same correlator in momentum space, given that all the necessary residues lie on $\bar S_{12,3} = 0$.

\vskip 4pt
The numerator and the exponents in~\eqref{equ:single-ansatz} are fixed by factorization. As explained in Section~\ref{ssec:higherMandel}, the locus on which both Mandelstam minors vanish has two components, $Z_{12}$ and $Z_{45}$. On the first, the correlator must factorize as in~\eqref{equ:fact5},
\be
S_{12,3}\hs\bar S_{12,3}\,A_5^{++-++}\ \xrightarrow{\ Z_{12}\ }\ S_R\, A_3^{+++}(1,2,s)\, A_4^{--++}(s,3,4,5)\,,
\label{equ:single-Z12}
\ee
while on the second it must be regular, since the diagram has no internal line in this channel:
\be
S_{12,3}\hs\bar S_{12,3}\,A_5^{++-++}\ \xrightarrow{\ Z_{45}\ }\ 0\,.
\label{equ:single-Z45}
\ee
The input data for~\eqref{equ:single-Z12} is the three-point function~\eqref{equ:F3} and the four-point function~\eqref{equ:F4}, i.e.~the contact diagram of the $\mathrm{Tr}(F^4)$ interaction. With the gluing rule~\eqref{equ:glue5}, these become $A_3^{+++}(1,2,s)=c_{1s}c_{2s}/c_{12}^3$ and $A_4^{--++}(s,3,4,5)=c_{s3}^4/{\cal E}_R^{\hs3}$, where ${\cal E}_R$ is the total energy variable of the four-point function. Since ${\cal E}_2\to-c_{1s}\hs{\cal E}_R$ and ${\cal E}_4\to2\hs c_{12}c_{35}$ on $Z_{12}$, the poles of order three in ${\cal E}_R$ and $c_{12}$ require $p = q = 3$.

\vskip 4pt
With the exponents in the denominator of  \eqref{equ:single-ansatz} fixed, little-group scaling determines how often each label appears in the numerator: using~\eqref{equ:LG-weights}, we find $(d_1,d_2,d_3,d_4,d_5) = (4,1,8,1,4)$. The numerator is therefore of degree nine, as $\sum_i d_i = 2\mathrm{deg}(N)$. Since the label $3$ appears eight times, eight of the nine factors of each monomial must be of the form $c_{3i}$, while the remaining factor is one of the six entries $c_{ij}$ that do not involve the label $3$. Each of these six choices fixes the monomial completely, so that the most general numerator is
\be
    \label{eq:ppmppnum}
    \frac{N(c_{ij})}{(c_{13} c_{35})^3} = c_{35}(\alpha_1 c_{12} c_{34} + \alpha_2 c_{14} c_{23} + \alpha_3 c_{13} c_{24}) + c_{34} (\alpha_4 c_{15} c_{23} + \alpha_5 c_{13} c_{25}) + \alpha_6 c_{13} c_{23} c_{45} \,,
\ee
where $\alpha_i$ are free parameters.
To fix these parameters, we impose the two factorization conditions. On $Z_{45}$, the condition~\eqref{equ:single-Z45} requires that the numerator vanish. This sets $\alpha_1=\alpha_6=0$, $\alpha_4=-\alpha_2$ and $\alpha_5 = -\alpha_3$, so that
\be
    \frac{N(c_{ij})}{(c_{13} c_{35})^3} = \alpha_2\hs c_{23} (c_{14} c_{35} - c_{15} c_{34}) + \alpha_3\hs c_{13} (c_{24} c_{35} - c_{25} c_{34}) \,.
    \label{equ:single-N}
\ee
On $Z_{12}$, the condition~\eqref{equ:single-Z12} becomes
\be
    \frac{N(c_{ij})}{({\cal E}_2\hs {\cal E}_4)^3}\ \xrightarrow{\ Z_{12}\ }\ S_R\,\bigg( \frac{c_{1s} c_{2s}}{c_{12}^3} \bigg) \bigg( \frac{c_{s3}^4}{{\cal E}_R^{\hs 3}} \bigg) \,,
    \label{equ:single-Z12b}
\ee
where $S_R=c_{s4}c_{35}-c_{s5}c_{34}$. Substituting~\eqref{equ:glue5} and~\eqref{equ:eps-Z12} into the left-hand side, we find that this imposes $\alpha_2 + \alpha_3 = -8$, with no further conditions. The remaining freedom is inconsequential. Comparing~\eqref{equ:single-N} with~\eqref{equ:S123}, we see that changing $\alpha_2$ at fixed $\alpha_2+\alpha_3$ adds a multiple of $\bar S_{12,3}$ to the numerator, which cancels the pole at $\bar S_{12,3}=0$. We have therefore found that
\be
    \label{eq:singlexch}
    \boxed{A_5^{++-++} = -\frac{8\hs (c_{13}c_{35})^3\hs c_{13}\hs(c_{24}c_{35}-c_{25}c_{34})}{S_{12,3} \hs \bar S_{12,3} \hs ({\cal E}_2 \hs {\cal E}_4)^3} + \beta \hs \frac{(c_{13}c_{35})^3}{S_{12,3} \hs ({\cal E}_2 \hs {\cal E}_4)^3}} \;,
\ee
where $\beta=-\alpha_2$ is a free parameter. Since the second term does not have a pole at $\bar S_{12,3}=0$, it does not contribute to any of the residues that make up the correlator. In this sense, the function $A_5$ should be thought of as an equivalence class of integrands.

\vskip 4pt
The factorization conditions are blind to possible contact terms. These are fixed by the behavior of the residue at the total energy point in the limit $E \to 0$, which must reproduce the flat-space amplitude. As we show in Appendix~\ref{app:fivepointsws}, this behavior can be read off from the integrand: writing $N = c_{13}^p c_{35}^q \hat N$, we have, up to a numerical factor,
\be
    \label{eq:flatlimit5pt}
    \int \dif\mu(\tau) \: \frac{N(c_{ij}(\tau))}{S_{12,3}(\tau) \hs \bar S_{12,3}(\tau) \hs {\cal E}_2^{\hs p}(\tau) \hs {\cal E}_4^{\hs q}(\tau)} \ \xrightarrow{\ E\to 0\ }\ \frac{\hat N(\langle i j \rangle)}{E^{d-2}} \hs \frac{\langle \bar 1 \bar 2 \rangle^{q-1} \langle \bar 4 \bar 5\rangle^{p-1}}{\langle 1 2 \rangle \langle 4 5 \rangle} \,,
\ee
where $d$ is the degree of the polynomial $N$. The term proportional to $\beta$ does not affect this limit, since $\bar S_{12,3}$ vanishes for $c_{ij} \propto \langle i j \rangle$, like all Mandelstam minors of this type; see~\eqref{equ:S-eps}. Comparing~\eqref{eq:flatlimit5pt} with the corresponding scattering amplitude, we find that no contact terms have to be added to~\eqref{eq:singlexch}, which is therefore the desired result.

\subsection{Double Exchange}

\begin{figure}[t!]
    \centering
    \includegraphics[width=0.33\linewidth]{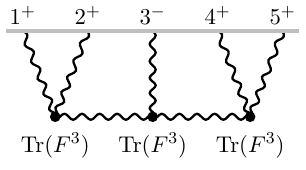}
    \caption{Double gluon exchange between three cubic vertices.}
    \label{fig:exchange-f3-f3-f3}
\end{figure}

As a final example, we consider the double-exchange diagram of the $\mathrm{Tr}(F^3)$ interaction, again for the helicities $(++-++)$; see Figure~\ref{fig:exchange-f3-f3-f3}. This diagram arises from gluing three copies of the three-point function, $A_3^{++(h)}A_3^{(-h)-(-h')}A_3^{(h')++}$, where only the term with $h=h'=+$ contributes for the same reason as before. As in the previous example, this implies that the correlator lives on the right branch. The double-exchange topology is arguably the simplest case of all, since it can be constructed entirely from three-point data and is strongly constrained by factorization.

\vskip 4pt
The considerations of the previous subsection lead to the same ansatz as before,
\be
    A_5^{++-++} = \frac{N(c_{ij})}{S_{12,3} \hs \bar S_{12,3} \hs {\cal E}_2^{\hs 3} \hs {\cal E}_4^{\hs 3}} \,,
    \label{equ:double-ansatz}
\ee
where both exponents in the denominator are fixed by the poles of order three in the total energy variables of the four-point functions on $Z_{12}$ and $Z_{45}$. Since the helicities are the same as in the previous example, the little-group scaling again leads to the numerator~\eqref{eq:ppmppnum}. The only difference is that the correlator must now factorize on both components of the locus on which the Mandelstam minors vanish. The relevant four-point function is the exchange diagram~\eqref{equ:F3F3} of the $\mathrm{Tr}(F^3)$ interaction.

\vskip 4pt
On $Z_{12}$, the factorization condition~\eqref{equ:fact5} reads
\be
    \frac{N(c_{ij})}{({\cal E}_2\hs {\cal E}_4)^3}\ \xrightarrow{\ Z_{12}\ }\ \bigg( \frac{c_{1s} c_{2s}}{c_{12}^3} \bigg) \bigg( \frac{c_{s3}^4\hs(c_{s4} c_{35} + c_{s5} c_{34})}{{\cal E}_R^{\hs3}} \bigg) \,,
    \label{equ:double-Z12}
\ee
which fixes $\alpha_1 = \alpha_6 = 0$ and $\alpha_2+\alpha_3 = \alpha_4+\alpha_5 = -8$ in~\eqref{eq:ppmppnum}. On $Z_{45}$, the roles of the two sides of the diagram are exchanged: the four-point function now has the legs $(1,2,3,s')$ and the three-point function has the legs $(s',4,5)$. The analogous condition is
\be
    \frac{N(c_{ij})}{({\cal E}_2\hs {\cal E}_4)^3}\ \xrightarrow{\ Z_{45}\ }\ \bigg( \frac{c_{3s'}^4\hs(c_{13} c_{2s'} + c_{1s'} c_{23})}{{\cal E}_L^{\hs3}} \bigg)\bigg( \frac{c_{s'4} c_{s'5}}{c_{45}^3} \bigg)  \,,
    \label{equ:double-Z45}
\ee
where $\mathcal{E}_L$ is the total energy variable for the four-point function with the legs $(1,2,3,s')$. This condition imposes $\alpha_2 + \alpha_4 = \alpha_3+\alpha_5=-8$. As in the previous example, the solution is unique up to the addition of a multiple of $\bar S_{12,3}$ to the numerator. Dropping this term, we obtain
\be
    \boxed{A_5^{++-++} = -\frac{8\hs (c_{13}c_{35})^3\hs(c_{13}c_{24}c_{35}+c_{15}c_{23}c_{34})}{S_{12,3} \hs \bar S_{12,3} \hs ({\cal E}_2 \hs {\cal E}_4)^3}} \;.
    \label{equ:doublexch}
\ee
Possible contact terms are again fixed by the behavior of the residue at the total energy point in the limit $E \to 0$. Using~\eqref{eq:flatlimit5pt} and comparing with the corresponding amplitude, we find that no such terms are needed in this case either.

\section{Permutations and Double Copy}
\label{sec:YM+GR}

In this section, we turn to Yang--Mills theory and gravity. These theories differ from the examples of the previous section in an essential way: their cubic interactions are the minimal couplings of gluons and gravitons, and gauge invariance ties them to the interactions at higher points. Individual diagrams are then no longer meaningful on their own, and the complete correlators are determined by the three-point functions alone. We will see that, in the Grassmannian, this rigidity translates into remarkably simple formulas for the correlators.

\vskip 4pt
The organizing principle is a sum over permutations of the external legs. Rather than assembling the correlators from Feynman diagrams, we write them as sums over orderings of the legs, in which every term has the same simple form and all of the complexity arises from the sum. In Section~\ref{ssec:YM}, we present the color-dressed Yang--Mills correlators at three, four and five points in this way. Each term is the inverse of a single monomial in the minors, multiplied by a color factor, and we show that the sum over orderings factorizes correctly and has the expected flat-space limit. In Section~\ref{ssec:GR}, we show that the same building blocks also determine the correlators in gravity. These are obtained from a ``double copy'' of the Yang--Mills results: every term in a gravity correlator is a product of two terms of the corresponding Yang--Mills correlator, in a way that is reminiscent of the KLT relations for scattering amplitudes in flat space.

\subsection{Yang--Mills Correlators}
\label{ssec:YM}
We begin with Yang--Mills theory.  The three-point function is fixed by symmetry~\cite{Arundine:2026fbr} and is our only input. At four points, gluing two three-point functions on every factorization channel leads to a natural ansatz, which we prove to be unique in Appendix~\ref{app:momentum}. At five points, the same reasoning suggests a formula that we show factorizes correctly on its internal lines and has the correct flat-space limit. Finally, we decompose the correlators into color-ordered and reduced correlators, and comment on the pattern at higher multiplicity. Throughout, we focus on the helicity configuration $1^-2^-3^+\cdots n^+$ and do not keep track of overall numerical factors.

\subsubsection*{Three-point function}

The Yang--Mills three-point function was given in~\eqref{equ:YM3-chart}. Including its color factor, we have
\beq
\boxed{A(1^-2^-3^+)= \sum_{\sigma \in S_3}\frac{{\color{Brown}(12\bar3)^2} \hs f^{a_1a_2a_3}}{{\color{Purple}(a_1a_2\bar a_1)(\bar a_1\bar a_2 a_1)}}}\ ,
\label{equ:YM-3}
\eeq
where the sum is over the permutations $\sigma = (a_1,a_2,a_3)$ of $\{1,2,3\}$ and $f^{a_1a_2a_3}$ is the structure constant. By~\eqref{equ:K}, the product of {\color{Purple}energy minors} in the denominator is totally antisymmetric under permutations of the external legs, so that all six terms in~\eqref{equ:YM-3} are equal. We nevertheless write the three-point function as a sum over permutations, because this is the form that generalizes to higher points. The denominator of~\eqref{equ:YM-3} is universal, and different helicity configurations are obtained by changing the {\color{Brown}helicity minor} $(1 2\bar3)$ in the prefactor. As explained in Section~\ref{ssec:fourpoint}, the zero of this denominator is the total energy singularity of the three-point function, whose residue is the flat-space amplitude.

\subsubsection*{Four-point function}

A natural ansatz for the Yang--Mills four-point correlator is
\beq
\boxed{A(1^- 2^- 3^+ 4^+) = \sum_{\sigma} \frac{{\color{Brown}(12 \bar 3 \bar 4)^2} \hs f^{a_1 a_2 b} f^{b a_3 a_4}}{{\color{Purple}(a_1 a_2 a_3 \bar a_1) (\bar a_1 \bar a_2 \bar a_3 a_1)} {\color{Green}(a_1 a_2 \bar a_1 \bar a_2)}}}\ ,
\label{equ:YM-4}
\eeq
where the sum runs over the six orderings $\sigma=(a_1,a_2,a_3,a_4)$ of the external legs with $a_1 = 1$.\footnote{Each term in \eqref{equ:YM-4} is invariant under the reversal $(a_1,a_2,a_3,a_4) \to (a_4,a_3,a_2,a_1)$ and under the simultaneous exchange $a_1 \leftrightarrow a_2$, $a_3 \leftrightarrow a_4$. Summing over all $24$ permutations would therefore simply count each of the six terms four times.} 

\noindent The prefactor is the square of the {\color{Brown}helicity minor}. The green factor is the {\color{Green}Mandelstam minor} of the channel in which the legs $a_1$ and $a_2$ meet at a vertex, i.e.~one of the minors $S$, $T$ and $U$ in~\eqref{equ:STU-chart}. The blue factors are the two {\color{Purple}energy minors} of the ordering $\sigma$, which reduce, on this factorization channel, to products of the energy minors of the two three-point functions that are being glued; see~\eqref{equ:E4-glue}.

\vskip 4pt
Factorization can easily be checked. The term with the ordering $[1234]$ is the function~\eqref{equ:YM4-term}, multiplied by the color factor $f^{12b}f^{b34}$. In~\eqref{equ:4pt-fact}, we showed that its residue at $S=0$ is the sum over helicities of the product of two three-point functions. The ordering $[1243]$ gives the same contribution to the color-dressed residue, while the remaining four orderings are regular at $S=0$.

\vskip 4pt
The singularity structure of~\eqref{equ:YM-4} becomes manifest in terms of the variables ${\cal E}$ and ${\cal E}_{S,T,U}$ defined in~\eqref{equ:folded-chart}. By~\eqref{equ:EEX-chart}, the blue factor of the ordering $\sigma$ is proportional to ${\cal E}\hs{\cal E}_X$, where $X$ is the channel in which the legs $a_2$ and $a_3$ meet. Up to a common numerical factor, the individual contributions in (\ref{equ:YM-4}) are therefore
\begin{equation}
\setlength{\arraycolsep}{7pt}
\begin{array}{|c|c|c|c|c|c|c|}
\hline
\rule[-6pt]{0pt}{18pt}
a_1 a_2 a_3 a_4
& {\color{Orange}1234}
& {\color{Orange}1324}
& {\color{Red}1243}
& {\color{Red}1423}
& {\color{Blue}1432}
& {\color{Blue}1342}
\\
\hline
\rule[-14pt]{0pt}{36pt}
A_\sigma
& {\color{Orange}\displaystyle \frac{f^{12b}f^{b34}}{{\cal E} {\cal E}_T\hs S}}
& {\color{Orange}\displaystyle \frac{f^{13b}f^{b24}}{{\cal E} {\cal E}_T\hs U}}
& {\color{Red}\displaystyle \frac{f^{12b}f^{b43}}{{\cal E} {\cal E}_U\hs S}}
& {\color{Red}\displaystyle \frac{f^{14b}f^{b23}}{{\cal E} {\cal E}_U\hs T}}
& {\color{Blue}\displaystyle \frac{f^{14b}f^{b32}}{{\cal E} {\cal E}_S\hs T}}
& {\color{Blue}\displaystyle \frac{f^{13b}f^{b42}}{{\cal E} {\cal E}_S\hs U}}
\\
\hline
\end{array}
\label{equ:contributions}
\end{equation}

\noindent
where we have stripped off the helicity factor $(12\bar 3\bar 4)^2$. We see that the Mandelstam minor $X \in \{S,T,U\}$ of each term is determined by the pair $a_1,a_2$, while the folded energy variable ${\cal E}_X$ is determined by the pair $a_2,a_3$. Every Mandelstam minor appears with the two folded energies of the other two channels, and the total energy variable ${\cal E}$ appears in every term.

\paragraph{Color ordering} At four points, there are two independent color structures, which we take to be $f^{12b}f^{b34}$ and $f^{13b}f^{b24}$. All other color factors in~\eqref{equ:contributions} can be expressed in terms of these two by using the antisymmetry of the structure constants and the Jacobi identity, $f^{14b}f^{b23}=-f^{12b}f^{b34}+f^{13b}f^{b24}$. This allows us to decompose the full (color-dressed) correlator \eqref{equ:YM-4} into a sum of {\it color-ordered correlators}:
\be
 A(1^- 2^- 3^+ 4^+)=f^{12b}f^{b34}\,\mathcal{A}(1^- 2^- 3^+ 4^+)+f^{13b}f^{b24}\,\mathcal{A}(1^- 3^+ 2^- 4^+)\,.
 \label{equ:4pt-DDM}
\ee
Collecting the coefficient of $f^{12b}f^{b34}$ from the four terms in~\eqref{equ:contributions} with poles in $S$ or $T$, and using ${\cal E}-{\cal E}_X = 2X$, we find
 \be \label{equ:AYM-kk}
\mathcal{A}(1^- 2^- 3^+ 4^+) = \frac{(12\bar 3\bar 4)^2}{ST}\left(\frac{3}{{\cal E}}-\frac{1}{{\cal E}_S}-\frac{1}{{\cal E}_T} +\frac{1}{{\cal E}_U}\right) .
\ee
As expected, the color-ordered correlator only has the planar poles at $S=0$ and $T=0$. Stripped of its helicity factor, the result is invariant under cyclic permutations and reflection of the ordering, and satisfies the {\it Kleiss--Kuijf relation}~\cite{Kleiss:1988ne} $\mathcal{A}(1,2,3,4)+\mathcal{A}(1,3,4,2)+\mathcal{A}(1,4,2,3)=0$. It agrees with the result of~\cite{Arundine:2026fbr}, and in Appendix~\ref{app:momentum} we show that it is the unique color-ordered correlator that is consistent with factorization and has only physical singularities in momentum space.

\paragraph{Reduced correlators} The color-ordered correlator can be decomposed further according to the folded energy that appears in each term:
\be
\mathcal{A}(1^- 2^- 3^+ 4^+) = \hat{\mathcal{A}}_S + \hat{\mathcal{A}}_T + \hat{\mathcal{A}}_U\,,
\label{equ:reduced-sum}
\ee
with
 \beq
\hat{\mathcal{A}}_U \equiv \frac{(1  2 \bar 3 \bar 4)^2}{S T} \left(\frac{1}{{\cal E}} + \frac{1}{{\cal E}_U}\right) , \qquad \hat{\mathcal{A}}_{S,T} \equiv \frac{(1  2 \bar 3 \bar 4)^2}{S T} \left(\frac{1}{{\cal E}} - \frac{1}{{\cal E}_{S,T}}\right) .
\label{equ:reduced}
\eeq
The {\it reduced correlators} $\hat{\mathcal{A}}_U$, $\hat{\mathcal{A}}_S$ and $\hat{\mathcal{A}}_T$ are the contributions of the {\color{Red}red}, {\color{Blue}purple} and {\color{Orange}orange} entries of the table~\eqref{equ:contributions} to the color-ordered correlator, i.e.~to the coefficient of $f^{12b}f^{b34}$ once all color factors are written in the basis of~\eqref{equ:4pt-DDM}. Each of them is invariant under a sign flip of one of the Mandelstam minors: $\hat{\mathcal{A}}_X$ is invariant under $X \to -X$, which exchanges ${\cal E}$ and ${\cal E}_X$. In momentum space, this property is what relates each reduced correlator to a specific discontinuity of the wavefunction coefficient (see Appendix~\ref{app:momentum}). Geometrically, a reduced correlator is associated to a single chamber of the orthogonal Grassmannian. This geometric interpretation is developed in~\cite{Arundine:2026qqg, Bala:2026jsj}, where the reduced correlators arise as canonical forms of positive geometries in the orthogonal Grassmannian.

\paragraph{Flat-space limit} As explained in Section~\ref{ssec:fourpoint}, the flat-space limit is controlled by the total energy variable ${\cal E}$, which vanishes at $\tau=0$. In the integrand~\eqref{equ:YM-4}, this pole comes from the energy minor $(a_1a_2a_3\bar a_1)$, which is proportional to ${\cal E}$ on the right branch; see~\eqref{equ:E4}. Since ${\cal E}$ appears in every entry of~\eqref{equ:contributions}, each ordering contributes to this limit, and we find that the corresponding term in~\eqref{equ:YM-4} becomes the Parke--Taylor factor of that ordering:
\beq
\frac{{\color{Brown}(12 \bar 3 \bar 4)^2}}{{\color{Purple}(a_1 a_2 a_3 \bar a_1) (\bar a_1 \bar a_2 \bar a_3 a_1)} {\color{Green}(a_1 a_2 \bar a_1 \bar a_2)}} \ \to\ \frac{\langle 12\rangle^4}{\langle a_1a_2\rangle\langle a_2 a_3\rangle\langle a_3 a_4\rangle \langle a_4 a_1\rangle} \frac{1}{E}\,,
\label{equ:4pt-flat-term}
\eeq
where $E$ is again the total energy. We denote the Parke--Taylor factor on the right-hand side by ${\rm PT}(a_1a_2a_3a_4)$. For the color-ordered correlator~\eqref{equ:AYM-kk}, the four contributing orderings enter with the coefficients of $f^{12b}f^{b34}$ in their color factors, so that
\be
{\rm PT}(1234)-{\rm PT}(1243)-{\rm PT}(1423)+{\rm PT}(1432) = 3\,{\rm PT}(1234)\,,
\label{equ:4pt-flat-sum}
\ee
where we used the reflection symmetry, ${\rm PT}(1432)={\rm PT}(1234)$, and the Kleiss--Kuijf relation ${\rm PT}(1234)+{\rm PT}(1243)+{\rm PT}(1423)=0$. The first term, the two middle terms and the last term on the left-hand side are the limits of $\hat{\mathcal{A}}_T$, $\hat{\mathcal{A}}_U$ and $\hat{\mathcal{A}}_S$, so that each reduced correlator contributes one Parke--Taylor factor. This is the origin of the coefficient of $1/{\cal E}$ in~\eqref{equ:AYM-kk}. Absorbing this factor in the normalization, we get
 \beq
 \mathcal{A}(1^- 2^- 3^+ 4^+)  \to \frac{\langle 12\rangle^3}{\langle 23\rangle\langle 34\rangle \langle 41\rangle} \frac{1}{E}\,,
 \label{equ:4pt-flat}
 \eeq
where the arrow, as in~\eqref{equ:4pt-flat-term}, denotes the residue of the $\tau$-integral at the pole ${\cal E}=0$ (i.e.~at $\tau=0$), evaluated to leading order in the limit $E \to 0$. As expected, the flat-space limit contains the color-ordered amplitude as the residue of the total energy pole.

\subsubsection*{Five-point function}
\label{sssec:YM5}

Given the pattern of the results (\ref{equ:YM-3}) and (\ref{equ:YM-4}), 
a natural guess for the Yang--Mills five-point function is
\beq
\boxed{A(1^- 2^- 3^+ 4^+ 5^+) =  \sum_{\sigma \in S_5/\mathbb{Z}_2} \frac{{\color{Brown}(12\bar 3 \bar 4 \bar 5)^2} \hs f^{a_1 a_2 b_1} f^{b_1 a_3 b_2} f^{b_2 a_4 a_5}}{{\color{Purple}(a_1a_2 a_3 a_4 \bar a_1) (\bar a_1 \bar a_2\bar a_3 \bar a_4 a_1)} {\color{Green}(a_1 a_2 a_3 \bar a_1 \bar a_2) (\bar a_1 \bar a_2 \bar a_3 a_1 a_2)}}}\ ,
\label{equ:YM-5}
\eeq
where the sum is over the orderings $\sigma = (a_1,\ldots,a_5)$ of the external legs, modulo the reversal $\sigma\to\tilde\sigma\equiv(a_5,a_4,a_3,a_2,a_1)$. Which of the two orderings represents each pair is specified below. Each ordering corresponds to a cubic diagram in which the legs $a_1,a_2$ and $a_4,a_5$ meet at the two outer vertices, while $a_3$ is attached to the middle vertex.

\vskip 4pt
As before, the prefactor is the square of the {\color{Brown}helicity minor}. The green factors are the two {\color{Green}Mandelstam minors} of this diagram, $S_{a_1a_2,a_3}$ and $\bar S_{a_1a_2,a_3}$, and the blue factors are the two {\color{Purple}energy minors} of the ordering $\sigma$; see~\eqref{equ:S123} and~\eqref{equ:E5-chart}. In terms of the Mandelstam factor~\eqref{equ:S5} and the energy factor~\eqref{equ:E15}, every term in~\eqref{equ:YM-5} takes the form
\beq
\frac{f^{a_1 a_2 b_1} f^{b_1 a_3 b_2} f^{b_2 a_4 a_5}}{{\color{Purple}{\cal K}_{a_1a_5}}\,{\color{Green}{\cal S}_{a_1a_2,a_3}}}\,.
\label{equ:YM-5-term}
\eeq
We recall that the Mandelstam factor is symmetric under the exchange of the two legs at each of the outer vertices, and antisymmetric under the exchange of the two outer vertices, ${\cal S}_{a_1a_2,a_3} = {\cal S}_{a_2a_1,a_3} = - {\cal S}_{a_4a_5,a_3}$, while the energy factor depends only on the first and the last label of the ordering and is antisymmetric, ${\cal K}_{a_1a_5}=-{\cal K}_{a_5a_1}$.

\vskip 4pt
The eight orderings that correspond to the same cubic diagram are related by the exchanges $a_1 \leftrightarrow a_2$ and $a_4 \leftrightarrow a_5$, and by the reversal of the ordering. The first two operations flip the sign of the color factor, leave the Mandelstam factor invariant, and produce the four distinct energy factors ${\cal K}_{a_1a_5}$, ${\cal K}_{a_1a_4}$, ${\cal K}_{a_2a_5}$ and ${\cal K}_{a_2a_4}$.

\vskip 4pt
The reversal of the ordering requires a comment. Under $\sigma \to \tilde \sigma$, the color factor, the energy factor ${\cal K}_{a_1a_5}$ and the Mandelstam factor ${\cal S}_{a_1a_2,a_3}$ are all odd. The orderings $\sigma$ and $\tilde\sigma$ therefore label the same function~\eqref{equ:YM-5-term} with opposite signs, and an unrestricted sum over $S_5$ would vanish identically. This is the reason for the quotient in~\eqref{equ:YM-5}: the sum contains one ordering of each pair, and hence $60$ terms, four for each of the $15$ cubic diagrams.\footnote{At three and four points, the summand is instead even under the reversal: for $n=3$, the color factor and the product of the energy minors are both odd, cf.~\eqref{equ:K}, and for $n=4$ every factor is even. Imposing the same quotient there would only remove equal terms: the sum in~\eqref{equ:YM-3} would contain three equal terms instead of six, and the $24$ orderings of four legs would reduce to $12$, in which each of the six terms of~\eqref{equ:YM-4} appears twice.} We choose the orderings as follows: of $\sigma$ and $\tilde\sigma$, we keep the one in which the leg $a_3+1$ stands to the right of the middle leg $a_3$, i.e.~$a_3+1\in\{a_4,a_5\}$, where the labels are understood modulo $5$. This rule keeps the ordering $(1,2,3,4,5)$ and it is invariant under the cyclic relabeling $i\to i+1$ of the external legs. For the three diagrams with the leg $3$ in the middle, it selects $(1,2,3,4,5)$, $(1,5,3,4,2)$ and $(2,5,3,4,1)$, together with the orderings obtained from these by the exchanges $a_1\leftrightarrow a_2$ and $a_4\leftrightarrow a_5$. The remaining $48$ orderings follow by cyclic relabeling.

\vskip 4pt
Had we kept $\tilde\sigma$ instead of $\sigma$, the four terms of the corresponding diagram would have the opposite sign. This sign drops out of all residues, provided that each term is evaluated with the minors of the ordering that labels it. Its residues on the factorization channels are obtained by stripping off its own Mandelstam factor, as in~\eqref{equ:fact5}, and since ${\cal S}_{a_4a_5,a_3}=-{\cal S}_{a_1a_2,a_3}$, the product of a term and its Mandelstam factor is $f^{a_1a_2 b_1}f^{b_1 a_3 b_2}f^{b_2 a_4 a_5}/{\cal K}_{a_1 a_5}$ for both orderings. The same is true for the residue at the total energy point. The rule above is therefore a convention, but one that has to be used consistently, because it fixes the relative signs with which the diagrams appear in the color-ordered correlators below.

\paragraph{Factorization} To check factorization,
we pick the ordering $[12345]$:
\beq
A(1^- 2^- 3^+ 4^+ 5^+) \supset \frac{\color{Brown}(12\bar 3 \bar 4 \bar 5)^2}{{\color{Purple}(12 3 4 \bar 1) (\bar 1 \bar 2\bar 3 \bar 4 1)}}  \frac{f^{1 2 b_1} f^{b_1 3 b_2} f^{b_2 4 5}}{ {\color{Green}(1 2 3 \bar 1 \bar 2) (\bar 1 \bar 2 \bar 3 1 2)}}\,.
\label{equ:A12345}
\eeq
Up to the color factor, this is the function~\eqref{equ:YM5-term}, and we denote it by $A$. As explained in Section~\ref{ssec:higherMandel}, its Mandelstam minors vanish on the two loci $Z_{12}$ and $Z_{45}$, which correspond to cutting the left and the right internal line of the diagram, respectively. On $Z_{12}$, we showed in~\eqref{equ: 5ptLeftFactorize} that it factorizes into the three-point function~\eqref{equ:YM-3} and $S_R$ times the term $[s345]$ of the four-point function~\eqref{equ:YM-4}, as required by~\eqref{equ:fact5}.
The same steps apply to the other orderings with a pole on this cut, with $S_{12,3}$ and $\bar S_{12,3}$ replaced by the Mandelstam minors of the corresponding ordering. For each of the six orderings $(1,2,a_3,a_4,a_5)$, the sum~\eqref{equ:YM-5} contains either this ordering or its reversal, and in both cases the product of the term with its own Mandelstam factor is the color factor of $(1,2,a_3,a_4,a_5)$ divided by ${\cal K}_{1a_5}$. These six terms therefore reproduce the six terms of the four-point correlator~\eqref{equ:YM-4} with external legs $(s,3,4,5)$, and the orderings $(2,1,a_3,a_4,a_5)$ give the same contributions, since both the color factor and the energy factor change sign, ${\cal K}_{2a_5} \to - {\cal K}_{1a_5}$, on the cut.

\vskip 4pt
On $Z_{12}$, the four-point function on the right-hand side of~\eqref{equ: 5ptLeftFactorize} still has a pole at $S_R=0$, where the right internal line of the diagram is cut as well. Its residue follows from the factorization property~\eqref{equ:4pt-fact} of the four-point correlator:
\beq
\underset{S_R=0}{\text{Res}}\,\sum_{h=\pm} A(1^-2^-s^{h})\hs A(3^+4^+5^+s^{-h})=\sum_{h,h'=\pm}A(1^-2^-s^h)\hs A(3^+s^{-h}s^{\prime h'})\hs A(4^+5^+s^{\prime -h'})\,.
\label{equ:5pt-double-cut}
\eeq

\vskip 4pt
The second component, $Z_{45}$, is treated in the same way. The energy minors now factorize as in~\eqref{equ:E5-glue2}, and the minor in the numerator becomes $(12\bar3\hs s')(\bar4\bar5\hs\bar s')+(12\bar3\hs\bar s')(\bar4\bar5\hs s')$, so that
\beq\label{equ: 5ptRightFactorize}
\begin{aligned}
S_{12,3}\hs\bar S_{12,3}\,A\ &\xrightarrow{\ Z_{45}\ }\ \frac{{\color{Blue}(12\bar 3\hs s')^2}{\color{Red}(\bar 4 \bar 5\hs \bar s')^2}+{\color{Blue}(12\bar 3\hs\bar s')^2}{\color{Red}(\bar4\bar5\hs s')^2}}{{\color{Blue}(123\hs\bar1)(\bar1\bar2\bar3\hs 1)}\, {\color{Red}(4\hs s'\bar s')(\bar 4\hs s'\bar s')}}\\[4pt]
&\ \;=\ S_L\sum_{h=\pm} {\color{Blue}A(1^-2^-3^+s^{\prime h})}\,{\color{Red}A(4^+5^+s^{\prime -h})}\,,
\end{aligned}
\eeq
where $S_L$ is the Mandelstam minor of the four-point function with the legs $(1,2,3,s')$, see~\eqref{equ:Sfactor}. The {\color{Blue}purple factor} is $S_L$ times the term $[123s']$ of this four-point function, and the {\color{Red}red factor} is the three-point function with the legs $(s',4,5)$.

\paragraph{Color ordering} There are six independent color factors at five points, which we take to be the half-ladders with the legs $1$ and $5$ at the two ends. We define color-ordered correlators by~\cite{DelDuca:1999rs}
\beq
A(1^- 2^-3^+4^+5^+)=\sum_{\rho}\,f^{1 a_2b_1}f^{b_1a_3b_2}f^{b_2a_4 5}\,\mathcal{A}(1,a_2,a_3,a_4,5)\,,
\label{equ:5pt-DDM}
\eeq
where the sum is over the permutations  $\rho=(1,a_2,a_3,a_4,5)$. For example, we have
\beq
\mathcal{A}(1,2,3,4,5)=(12\bar 3\bar 4\bar 5)^2\left(\frac{n_{12,45}}{{\cal S}_{12,3}}+\frac{n_{23,51}}{{\cal S}_{23,4}}+\frac{n_{34,12}}{{\cal S}_{34,5}}+\frac{n_{45,23}}{{\cal S}_{45,1}}+\frac{n_{51,34}}{{\cal S}_{51,2}}\right) ,
\label{equ:5pt-co}
\eeq
which is a sum over the five cubic diagrams that are planar with respect to the ordering. The numerator of each diagram collects the four energy factors of that diagram,
\beq
		n_{a_1 a_2,a_4 a_5} \equiv \frac{1}{{\cal K}_{a_1a_5}}-\frac{1}{{\cal K}_{a_1a_4}}-\frac{1}{{\cal K}_{a_2a_5}}+\frac{1}{{\cal K}_{a_2a_4}}\,,
\label{equ:n5}
\eeq
where ${\cal K}_{a_i a_j}$ is the energy factor~\eqref{equ:E15}.
These kinematic factors inherit the antisymmetry of the color factors at the two outer vertices, $n_{a_1a_2,a_4a_5}=-n_{a_2a_1,a_4a_5}=-n_{a_1a_2,a_5a_4}$, and satisfy $n_{a_1a_2,a_4a_5}=-n_{a_4a_5,a_1a_2}$. Moreover, they obey the same Jacobi identity as the color factors,
\beq
n_{a_1a_2,a_4a_5}+n_{a_1a_2,a_5a_3}+n_{a_1a_2,a_3a_4}=0\,,
\label{equ:n5-Jacobi}
\eeq
which mirrors the relation~\eqref{equ:Mandel-rel} between the Mandelstam factors.

\vskip 4pt
Both $n_{a_1a_2,a_4a_5}$ and ${\cal S}_{a_1a_2,a_3}$ are odd under the
exchange of the two outer vertices, $(a_1,a_2)\leftrightarrow(a_4,a_5)$, so
their ratio is the same for both ways of reading a diagram. The sign with
which a diagram enters a color-ordered correlator is instead fixed by the
choice of orderings in~\eqref{equ:YM-5}. The five diagrams that are planar
with respect to an ordering $\rho$ correspond to the five cyclic rotations
of $\rho$, each read as $(a_1a_2|a_3|a_4a_5)$. A diagram enters
${\cal A}(\rho)$ with a plus sign if the rule below~\eqref{equ:YM-5} keeps
the corresponding rotation, and with a minus sign if it keeps the reversed
ordering, since the two have opposite color factors. For  $\rho=(1,2,3,4,5)$,
all five rotations are kept, which is why all terms in~\eqref{equ:5pt-co}
have the same sign. For $\rho=(1,3,2,4,5)$, the rule keeps every rotation
except $(1,3,2,4,5)$ itself, in which the leg $3$ comes before the middle
leg $2$. The correlator ${\cal A}(1,3,2,4,5)$ is therefore obtained
from~\eqref{equ:5pt-co} by exchanging the labels $2$ and $3$ in the kinematic factors, but not in the helicity factor $(12\bar3\bar4\bar5)^2$, and flipping
the sign of the term $n_{13,45}/{\cal S}_{13,2}$.

\paragraph{Reduced correlators} As at four points, the color-ordered correlator can be decomposed further. Each of the $20$ terms in~\eqref{equ:5pt-co} contains a single energy factor ${\cal K}_{ij}$, where $i$ and $j$ are the two ends of the corresponding ordering. For a set $F$ of three legs, we define the reduced correlator $\hat{\mathcal{A}}_F$ as the sum of those terms whose two ends are either both in $F$ or both in its complement. This is the direct analog of~\eqref{equ:reduced}: at four points, $\hat{\mathcal{A}}_U$ consists of the terms with the ends $\{1,3\}$, and $U$ is the channel that separates the legs $1,3$ from the legs $2,4$. For $F=\{1,3,5\}$, the allowed ends are $\{1,3\}$, $\{1,5\}$, $\{3,5\}$ and $\{2,4\}$, and we find
\be
\begin{aligned}
\hat{\mathcal{A}}_{[135]} = (12\bar 3\bar 4\bar 5)^2\,\Bigg[&\frac{1}{{\cal S}_{12,3}}\bigg(\frac{1}{{\cal K}_{15}}+\frac{1}{{\cal K}_{24}}\bigg)+\frac{1}{{\cal S}_{23,4}}\bigg(\frac{1}{{\cal K}_{13}}+\frac{1}{{\cal K}_{35}}\bigg)+\frac{1}{{\cal S}_{34,5}}\bigg(\frac{1}{{\cal K}_{13}}+\frac{1}{{\cal K}_{24}}\bigg)\\[2pt]
&+\frac{1}{{\cal S}_{45,1}}\bigg(\frac{1}{{\cal K}_{24}}+\frac{1}{{\cal K}_{35}}\bigg)+\frac{1}{{\cal S}_{51,2}}\bigg(\frac{1}{{\cal K}_{13}}+\frac{1}{{\cal K}_{35}}\bigg)\Bigg]\,,
\end{aligned}
\label{equ:reduced5}
\ee
which contains two of the four terms of every planar diagram. The five sets of the form $\{i,i+1,i+3\}$ all give $10$ terms in this way, while the five sets of three consecutive legs give $6$ terms. A given pair of ends is contained in three of the sets $F$ and is the complement of a fourth, so that every term of~\eqref{equ:5pt-co} appears in exactly four of the ten reduced correlators:
\be
\mathcal{A}(1^-2^-3^+4^+5^+) = \frac{1}{4}\sum_{F}\hat{\mathcal{A}}_F\,.
\label{equ:reduced-sum5}
\ee
In momentum space, $\hat{\mathcal{A}}_F$ is related to the discontinuity of the wavefunction coefficient with respect to the energies of the three legs in $F$ (see Appendix~\ref{app:momentum}).

\paragraph{Flat-space limit} As explained in Section~\ref{ssec:higherMandel}, the total energy singularity of the five-point function arises at the point at which all ${\cal E}_m$ vanish. On the right branch, the matrix $c_{ij}$ has rank two at this point and its entries are proportional to the spinor brackets, $c_{ij} \propto \langle ij\rangle$. For the term with ordering $\sigma$ in~\eqref{equ:YM-5}, three factors in the denominator vanish there: the two factors ${\cal E}_{a_1}$ and ${\cal E}_{a_5}$ of the energy minor $(a_1 a_2 a_3 a_4\bar a_1)$, and the Mandelstam minor $\bar S_{a_1a_2,a_3}=(a_1a_2a_3\bar a_1\bar a_2)$; cf.~\eqref{equ:S-eps}. These three conditions localize the three integrals. The remaining factors are finite and become 
\beq
\begin{aligned}
(12\bar3\bar4\bar5) \to \langle 12\rangle^2\,, \quad (\bar a_1 \bar a_2\bar a_3\bar a_4 a_1) &\to {\rm sgn}(\sigma)\hs\langle a_1 a_5\rangle\,,  \\(\bar a_1 \bar a_2 \bar a_3 a_1 a_2) &\to {\rm sgn}(\sigma)\hs\langle a_1a_2\rangle\langle a_4a_5\rangle\,,
\end{aligned}
\label{equ:5pt-flat-minors}
\eeq
up to powers of $E$, where the last relation follows from the Schouten identity. The Jacobian of the localization supplies the missing brackets. We define the residue of the term $\sigma$ as the coefficient of its pole multiplied by the factor in the measure of the integral, and divided by the Jacobian $J_\sigma$ of the three vanishing factors, taken in the order $(\bar S_{a_1a_2,a_3},{\cal E}_{a_1},{\cal E}_{a_5})$, with respect to the three parameters $(\tau_{a_1},\tau_{a_2},\tau_{a_5})$. Near the total energy point, \eqref{equ:E-tau} and~\eqref{equ:S-eps} give
\be
{\cal E}_m=-2\hs E\,\tau_m\,,\qquad \bar S_{a_1a_2,a_3} \approx -\big(\langle a_1a_3\rangle\hs\tau_{a_1}+\langle a_2a_3\rangle\hs\tau_{a_2}\big)\,,
\ee
so that the Jacobian of the three factors with respect to $(\tau_{a_1},\tau_{a_2},\tau_{a_5})$ is $4E^2\langle a_2a_3\rangle$. Writing the denominator in terms of the Mandelstam and energy factors, we find
\beq
\frac{{\color{Brown}(12\bar 3 \bar 4 \bar 5)^2}}{{\color{Purple}{\cal K}_{a_1a_5}}\, {\color{Green}{\cal S}_{a_1a_2,a_3}}} \ \to\ \frac{\langle 12\rangle^4}{\langle a_1a_2\rangle\langle a_2 a_3\rangle\langle a_3 a_4\rangle \langle a_4 a_5\rangle\langle a_5 a_1\rangle} \frac{1}{E}\,,
\label{equ:5pt-flat-term}
\eeq
where the arrow denotes the residue of the three-dimensional integral at the total energy point, evaluated to leading order in the limit $E\to 0$. As at four points, every term in the sum over orderings becomes the Parke--Taylor factor of its ordering; see~\eqref{equ:4pt-flat-term}. 

\vskip 4pt
We denote the Parke--Taylor factor on the right-hand side of~\eqref{equ:5pt-flat-term} by ${\rm PT}(\sigma)$. The $20$ terms of the color-ordered correlator~\eqref{equ:5pt-co} become the Parke--Taylor factors of $20$ different orderings, and to add them up we use the Kleiss--Kuijf relations~\cite{Kleiss:1988ne}. One can then show that every pair of ends $\{ i,j \}$ contributes one factor of ${\rm PT}(12345)$, so that the $20$ terms of~\eqref{equ:5pt-co}, which contain all possible pairs, combine into $10$ times the Parke--Taylor factor of the ordering $(1,2,3,4,5)$. The factor of $3$ in~\eqref{equ:4pt-flat-sum} arises in the same way, from the three pairs of ends $\{1,4\}$, $\{1,3\}$ and $\{1,2\}$. The same argument applies to the reduced correlators: the terms of~\eqref{equ:reduced5} have four different pairs of ends, so that its $10$ terms combine into $4\,{\rm PT}(12345)$, and the same is true for every $\hat{\mathcal{A}}_F$, in agreement with~\eqref{equ:reduced-sum5}. 
Absorbing the factor of $10$ into the normalization, we obtain
\beq
\mathcal{A}(1^-2^-3^+4^+5^+) \to \frac{\langle 12\rangle^3}{\langle 23\rangle\langle 34\rangle\langle 45\rangle\langle 51\rangle} \frac{1}{E}\,,
\label{equ:5pt-flat}
\eeq
which is the expected total energy singularity, with the color-ordered five-point amplitude as its residue.

\vskip 4pt
Finally, the formula~\eqref{equ:YM-5}, and more precisely~\eqref{equ:reduced5}, can be tested directly in momentum space. In Appendix~\ref{app:momentum}, we perform the Grassmannian integral explicitly, by summing over the relevant residues, and show that the result reproduces the expected discontinuity of the five-point Yang--Mills wavefunction coefficient, in the example of all-plus external helicities.

\subsubsection*{Half-ladder sums}
\label{sssec:halfladder}

It is tempting to apply these formulas at arbitrary multiplicity. As we now show, however, they capture only the half-ladder contributions and miss other topologies,
such as the star diagrams that first appear at six points.

\vskip 4pt
For an ordering $\sigma = (a_1,a_2,\cdots, a_n)$, we define two energy minors
\beq
\begin{aligned}
{\cal K}_\sigma &\equiv (a_1 a_2 \cdots a_{n-1} \bar a_1)\,,\\
\bar{\cal K}_\sigma &\equiv (\bar a_1 \bar a_2 \cdots \bar a_{n-1} a_1)\,,
\end{aligned}
\label{equ:Epm}
\eeq
as well as the Mandelstam minors
\beq
P_{\sigma,r} \equiv (a_1 \cdots a_{n-r} \,\bar a_1 \cdots \bar a_r)\, , \quad r = 2,\cdots, n-2\,.
\label{equ:Psigma}
\eeq
For $n\le5$, these are the energy minors and the Mandelstam minors of Section~\ref{sec:grassmannian}; in particular, at five points, ${\cal K}_\sigma \bar{\cal K}_\sigma$ is the energy factor ${\cal K}_{a_1a_5}$. 

\vskip 4pt
For the helicity configuration $1^-2^- 3^+ \cdots n^+$, we further introduce the helicity minor ${\cal H}_n \equiv (12\bar 3 \bar 4 \cdots \bar n)$.
The natural ansatz for the half-ladder diagrams of the $n$-point Yang--Mills correlator is then
\beq
\boxed{A(1^- 2^- 3^+ \cdots n^+) = \sum_{\sigma \in S_n/\mathbb{Z}_2} \frac{{\color{Brown}{\cal H}_n^2}  \hs c_\sigma}{{\color{Purple}{\cal K}_\sigma \bar{\cal K}_\sigma} \,{\color{Green}\prod_r P_{\sigma,r}}}}\ ,
\label{equ:half-ladder}
\eeq
where $c_\sigma \equiv f^{a_1 a_2 b_1} f^{b_1 a_3 b_2} \cdots f^{b_{n-3} a_{n-1} a_n}$
is the half-ladder color factor. For odd $n$, the sum runs over orderings up
to reversal, and we pick the representative in which the leg labeled
$a_m + 1$ (mod $n$) comes after the middle leg $a_m$, where $m = (n+1)/2$.
For even $n$, no such quotient is needed. 
At five points, the Mandelstam factor $\prod_r P_{\sigma,r}$ encoded all
factorization channels of a cubic graph at once. This remains true at higher
multiplicity, but factors of this form correspond only to \textit{half-ladder}
graphs. For $n=6$, for example, the Mandelstam factor is
\be
\prod_{r=2}^{4}P_{\sigma,r}=(a_1a_2a_3a_4\bar{a}_1\bar{a}_2)\,(a_1a_2a_3\bar{a}_1\bar{a}_2\bar{a}_3)\,(a_1a_2\bar{a}_1\bar{a}_2\bar{a}_3\bar{a}_4)\,.
\ee
It is easy to show that this Mandelstam factor vanishes for the channels $(a_1a_2)(a_3a_4a_5a_6)$, $(a_1a_2a_3)(a_4a_5a_6)$ and $(a_1a_2a_3a_4)(a_5a_6)$, which are exactly the half-ladder factorization channels. Importantly, permutations of this will {\it not} generate the Mandelstam corresponding to the star diagram.\footnote{Interestingly, at $n=6$, the half-ladder sum formula contains \textit{both} the MHV and NMHV flat-space amplitudes as residues. While the factorization channel for the star diagram exists for these amplitudes, this should not be taken as evidence that these channels secretly exist in the sum~\eqref{equ:half-ladder}.}
Since star diagrams are expected to contribute to the full correlator, the ansatz \eqref{equ:half-ladder} is not complete for $n>5$. We leave a further investigation of this feature to future work.

\subsection{Gravity Correlators}
\label{ssec:GR}

In the following, we show that our Yang--Mills results in Grassmannian space can be squared to give the corresponding gravity correlators. At three and four points, this double copy is as simple as it could be: we drop the color factors and square the helicity and energy minors of every term. At five points, the squaring is more subtle, and the two copies of a Yang--Mills term must be taken with different orderings of the external legs. We continue to work with the helicity configuration $1^-2^-3^+\cdots n^+$, where the superscripts now refer to the helicities of the gravitons.

\subsubsection*{Three-point function}

To obtain the gravity three-point function, we drop the color factors in (\ref{equ:YM-3}) and square the rest. This gives
\beq
\boxed{A(1^-2^-3^+)= \sum_{\sigma \in S_3}\frac{{\color{Brown}(12\bar3)^4}}{{\color{Purple}(a_1a_2\bar a_1)^2(\bar a_1\bar a_2 a_1)^2}}}\ .
\label{equ:GR-3}
\eeq
By~\eqref{equ:K}, the six terms in the sum are again equal, and the result is the square of the Yang--Mills three-point function~\eqref{equ:YM3-chart}:
\beq
A(1^-2^-3^+) \,\propto\, \frac{(12\bar3)^4}{{\cal K}^2} \to \frac{\langle12\rangle^6}{\langle 23\rangle^2\langle 31\rangle^2}\hs \frac{1}{E^2}\,.
\label{equ:GR3-chart}
\eeq
The total energy singularity has become a double pole, whose coefficient is the three-graviton amplitude. This double-copy relation between the three-point functions is not surprising, since both functions are fixed by symmetry~\cite{Arundine:2026fbr}. What is more nontrivial is that it extends to higher points.

\subsubsection*{Four-point function}

To obtain the gravity four-point function, we drop the color factors in (\ref{equ:YM-4}) and square the helicity minor and the energy minors. This gives
\beq
\boxed{A(1^- 2^- 3^+ 4^+) = \sum_{\sigma} \frac{{\color{Brown}(12 \bar 3 \bar 4)^4}}{{\color{Purple}(a_1 a_2 a_3 \bar a_1)^2 (\bar a_1 \bar a_2 \bar a_3 a_1)^2}\, {\color{Green}(a_1 a_2 \bar a_1 \bar a_2)}}}\ ,
\label{equ:GR-4}
\eeq
where the sum runs over the same six orderings as in~\eqref{equ:YM-4}. Note that the Mandelstam minor still appears to the first power, as required by factorization. We further observe that, since we are summing over all permutations $\sigma$ rather than over cubic graphs, this squaring procedure is not the same as the conventional double copy of flat-space amplitudes. For the term with the ordering $[1234]$, squaring the minors in~\eqref{equ:4pt-fact} gives
\beq
\begin{aligned}
\underset{S=0}{\text{Res}}\,\frac{(12\bar3\bar4)^4}{(123\hs\bar1)^2(\bar1\bar2\bar3\hs1)^2\,(12\hs\bar1\bar2)} &= \frac{(12s)^4(\bar3\bar4\bar s)^4+(12\bar s)^4(\bar3\bar4s)^4}{(12\bar1)^2(\bar1\bar2 1)^2\hs(3\hs s\bar s)^2(\bar 3\hs s\bar s)^2} \\
&=\sum_{h=\pm}A(1^-2^-s^h)\hs A(3^+4^+s^{-h})\,,
\end{aligned}
\label{equ:GR-4-fact}
\eeq
where the factors on the right-hand side are now the gravity three-point functions~\eqref{equ:GR-3}. As in Yang--Mills theory, the ordering $[1243]$ gives the same residue, while the remaining four orderings are regular at $S=0$. 

\vskip 4pt
Writing~\eqref{equ:GR-4} in terms of the Mandelstam minors, we get a remarkably compact result. By~\eqref{equ:EEX-chart}, the denominator of the term with the ordering $\sigma$ is proportional to ${\cal E}^{\hs 2}{\cal E}_X^{\hs 2}\hs X'$, where $X$ is the channel in which the legs $a_2$ and $a_3$ meet and $X'$ is the channel in which the legs $a_1$ and $a_2$ meet. The six terms are therefore obtained from the entries of the table~\eqref{equ:contributions} by removing the color factors and squaring the energy variables. Using ${\cal E}-{\cal E}_X=2X$, the sum becomes
\be
\boxed{A(1^- 2^- 3^+ 4^+) = -4\,\frac{(1 2 \bar 3 \bar 4)^4}{S\hs T\hs U}  \left( \frac{3}{{\cal E}^{\hs 2}}
-\frac{1}{{\cal E}_S^{\hs 2}}-\frac{1}{{\cal E}_T^{\hs 2}} -\frac{1}{{\cal E}_U^{\hs 2}} \right)}\ .
\label{equ:GR-4-closed}
\ee
Up to its normalization, this is precisely the result presented in~\cite{Arundine:2026fbr}, and in Appendix~\ref{app:momentum} we show that it is the unique four-point correlator with the correct singularities in momentum space. The function in~\eqref{equ:GR-4-closed} is manifestly invariant under permutations of the three channels. It has simple poles on all three factorization channels and double poles in the total energy variable and in the three folded energies.

\paragraph{Flat-space limit} The total energy singularity again comes from the point $\tau=0$, at which ${\cal E}$ vanishes. Since the energy minors are squared, the integrand now has a double pole at this point. Only the first term in~\eqref{equ:GR-4-closed} is singular there, and with ${\cal E}=-2 E\hs\tau$ its residue is a derivative with respect to $\tau$:
\beq
\underset{\tau=0}{\text{Res}}\,A(1^- 2^- 3^+ 4^+) = -\frac{3}{E^2}\,\frac{\partial}{\partial\tau}\bigg[\frac{(12\bar3\bar4)^4}{S\hs T\hs U}\bigg]_{\tau=0}\,.
\label{equ:GR-4-res}
\eeq
At $\tau=0$, the minors are fixed by $c_{ij}=\langle ij\rangle/E$, while their derivatives are linear in the brackets $\langle\bar k\bar l\rangle$; see~\eqref{equ:c4}. This is how the gravity correlator, whose integrand is built from the same minors as that of Yang--Mills theory, acquires the additional momentum dependence of the gravity amplitude. Absorbing a numerical factor in the normalization, we find
\beq
A(1^- 2^- 3^+ 4^+)\ \to\ \frac{\langle 12\rangle^4\langle\bar3\bar4\rangle^4}{s\hs t\hs u}\,\frac{1}{E^3}\,,
\label{equ:GR-4-flat}
\eeq
where $s\equiv\langle12\rangle\langle\bar1\bar2\rangle$, $t\equiv\langle14\rangle\langle\bar1\bar4\rangle$ and $u\equiv\langle13\rangle\langle\bar1\bar3\rangle$, and the arrow has the same meaning as in~\eqref{equ:4pt-flat-term}. This is the expected total energy singularity of the gravity correlator, with the four-graviton amplitude as its coefficient.

\vskip 4pt
It is instructive to compare this result to the flat-space limit of the Yang--Mills correlator. The amplitude in~\eqref{equ:GR-4-flat} can be written as
\beq
\frac{\langle 12\rangle^4\langle\bar3\bar4\rangle^4}{s\hs t\hs u} = s\ \frac{\langle 12\rangle^4}{\langle 12\rangle\langle 23\rangle\langle 34\rangle \langle 41\rangle}\,\frac{\langle 12\rangle^4}{\langle 12\rangle\langle 24\rangle\langle 43\rangle \langle 31\rangle} = s \hs {\rm PT}(1234) \hs {\rm PT}(1243)\,,
\label{equ:KLT4}
\eeq
which is the KLT relation: the gravity amplitude is the product of two Parke--Taylor factors with {\it different} orderings, i.e.~of the limits~\eqref{equ:4pt-flat-term} of two different terms in~\eqref{equ:YM-4}. In the Grassmannian, in contrast, every term in~\eqref{equ:GR-4} is the square of a single Yang--Mills term. The two statements are consistent because the individual terms in~\eqref{equ:GR-4} are not separately proportional to the amplitude in the flat-space limit. Only the sum of the two terms with the same folded energy is, and each of the three pairs contributes one third of the result~\eqref{equ:GR-4-flat}. This is the gravitational analog of the three reduced correlators in~\eqref{equ:reduced-sum}, and of the factor of $3$ in~\eqref{equ:AYM-kk}.

\subsubsection*{Five-point function}
\label{sssec:GR5}

At five points, the double copy is more subtle. The direct generalization of~\eqref{equ:GR-3} and~\eqref{equ:GR-4} would be to square the helicity minor and the energy minors of every term in~\eqref{equ:YM-5}:
\beq
A(1^- 2^- 3^+ 4^+ 5^+) \,\stackrel{?}{=}\,  \sum_{\sigma \in S_5/\mathbb{Z}_2} \frac{{\color{Brown}(12\bar 3 \bar 4 \bar 5)^4}}{{\color{Purple}{\cal K}_{a_1a_5}^{\hs 2}}\,{\color{Green}{\cal S}_{a_1a_2,a_3}}}\,,
\label{equ:GR-5-naive}
\eeq
where ${\cal K}_{a_1a_5} \equiv {\cal K}_\sigma \bar {\cal K}_\sigma$ is the product of the two energy minors and ${\cal S}_{a_1a_2,a_3}$ is the product of its two Mandelstam minors. As in Yang--Mills theory, the sum is over the orderings modulo reversal, with the same choice of orderings as in~\eqref{equ:YM-5}. The quotient is again necessary: the summand is odd under $\sigma \to \tilde \sigma$, because $\mathcal{S}_{a_1 a_2, a_3}$ is odd while $\mathcal{K}^2_{a_1 a_5}$ is even, so that an unrestricted sum over $S_5$ would vanish.

\vskip 4pt
This ``naive square'' has the correct factorization properties. Indeed, the steps that led to~\eqref{equ: 5ptLeftFactorize} go through unchanged. For the term with the ordering $[12345]$, which we denote by $A$, we find
\beq
S_{12,3}\hs\bar S_{12,3}\,A\ \xrightarrow{\ Z_{12}\ }\ \frac{{\color{Red}(12s)^4}{\color{Blue}(\bar3 \bar4\bar5\hs\bar s)^4}+{\color{Red}(12\bar s)^4}{\color{Blue}(\bar3\bar4\bar5\hs s)^4}}{{\color{Red}(12\bar1)^2(\bar1\bar2 1)^2}\, {\color{Blue}(34\hs s\bar s)^2(\bar3\bar4\hs s\bar s)^2}}=S_R\sum_{h=\pm} {\color{Red}A(1^-2^-s^{h})}\, {\color{Blue}A(3^+4^+5^+s^{-h})}\,,
\label{equ:GR-5-fact}
\eeq
where the {\color{Red}red factor} is the gravity three-point function~\eqref{equ:GR-3} and the {\color{Blue}purple factor} is $S_R$ times the term $[s345]$ of the gravity four-point function~\eqref{equ:GR-4}. The same holds on $Z_{45}$ and for all other orderings, so that~\eqref{equ:GR-5-naive} satisfies the factorization condition~\eqref{equ:fact5} on all channels.

\vskip 4pt
However, the naive square does {\it not} have the correct flat-space limit. At the total energy point, the term with the ordering $\sigma$ has double poles at ${\cal E}_{a_1}=0$ and ${\cal E}_{a_5}=0$, and a simple pole at $\bar S_{a_1a_2,a_3}=0$. Its residue is of order $1/E^4$, which is the expected order of the total energy singularity of the five-point function in gravity. Yet, in contrast to the situation at four points, the sum of these residues is {\it not} proportional to the five-graviton amplitude.

\vskip 4pt
The resolution is suggested by the factorization channels themselves. By~\eqref{equ:eps-Z12}, the variables ${\cal E}_1$ and ${\cal E}_2$ become proportional on $Z_{12}$, so that the energy factors of two orderings that differ by the exchange of the legs at an outer vertex become equal, up to a sign, when the corresponding internal line is cut:
\beq
{\cal K}_{a_2a_5}\ \xrightarrow{\ Z_{a_1a_2}\ }\ -\,{\cal K}_{a_1a_5}\,, \qquad {\cal K}_{a_1a_4}\ \xrightarrow{\ Z_{a_4a_5}\ }\ -\,{\cal K}_{a_1a_5}\,.
\label{equ:E-flip}
\eeq
On a factorization channel, the square of an energy factor therefore cannot be distinguished from (minus) the product of the energy factors of two different orderings of the same diagram. Away from these channels, however, the two are different functions with different flat-space limits. This suggests replacing the squares in~\eqref{equ:GR-5-naive} by products of this type. Let $\pi$ denote one of the three nontrivial permutations that exchange the legs at the outer vertices of the diagram, i.e.~$a_1\leftrightarrow a_2$, $a_4\leftrightarrow a_5$, or both. We are then led to
\beq
\boxed{A(1^- 2^- 3^+ 4^+ 5^+) = -\, \sum_{\sigma \in S_5/\mathbb{Z}_2}\sum_{\pi} \frac{{\color{Brown}(12\bar 3 \bar 4 \bar 5)^4}}{{\color{Purple}({\cal K}_{\sigma}\bar {\cal K}_\sigma)({\cal K}_{\pi(\sigma)} \bar {\cal K}_{\pi(\sigma)})}\,{\color{Green}{\cal S}_{a_1a_2,a_3}}}}\ ,
\label{equ:GR-5}
\eeq
where ${\cal K}_\sigma \bar {\cal K}_\sigma \equiv{\cal K}_{a_1a_5}$ is the energy factor of the ordering $\sigma$, so that ${\cal K}_{\pi(\sigma)} \bar {\cal K}_{\pi(\sigma)}$ is one of ${\cal K}_{a_2a_5}$, ${\cal K}_{a_1a_4}$ and ${\cal K}_{a_2a_4}$. Every term in this sum is the product of two terms~\eqref{equ:YM-5-term} of the Yang--Mills correlator, with different orderings of the same diagram, multiplied by the Mandelstam factor of this diagram. This is the sense in which the squaring requires an extra permutation.

\vskip 4pt
To see that~\eqref{equ:GR-5} has the same factorization properties as the naive square, it is useful to collect the terms of a single diagram. Up to a common factor, the diagram in which the legs $1,2$ and $4,5$ meet at the outer vertices contributes
\beq
-\frac{2}{{\cal S}_{12,3}}\sum_{i<j}\frac{1}{{\cal K}_i\hs{\cal K}_j} = \frac{1}{{\cal S}_{12,3}}\Bigg[\,\sum_{i}\frac{1}{{\cal K}_i^{\hs 2}} - \bigg(\sum_i \frac{1}{{\cal K}_i}\bigg)^{\!2}\,\Bigg]\,,
\label{equ:GR-5-diagram}
\eeq
where ${\cal K}_i\in\{{\cal K}_{15},{\cal K}_{25},{\cal K}_{14},{\cal K}_{24}\}$ are the four energy factors of this diagram. The first term on the right-hand side is the contribution of the same diagram to the naive square~\eqref{equ:GR-5-naive}. By~\eqref{equ:E-flip}, the sum of the four inverse energy factors vanishes both on $Z_{12}$ and on $Z_{45}$, so that the second term does not contribute on either factorization channel. The result~\eqref{equ:GR-5-fact} therefore also holds for~\eqref{equ:GR-5}. Moreover, among the combinations of products of two energy factors of the same diagram that are symmetric under the exchange of the legs at each outer vertex, \eqref{equ:GR-5-diagram} is the \emph{only one} that satisfies~\eqref{equ:fact5} on both channels and does not contain any squares.

\paragraph{Flat-space limit} To take the flat-space limit of~\eqref{equ:GR-5}, we first take the residue at $\bar S_{a_1a_2,a_3}=0$. By~\eqref{equ:S-eps} and~\eqref{equ:5pt-Mandelstams}, we have ${\cal E}_{a_2}\propto{\cal E}_{a_1}$ and ${\cal E}_{a_4}\propto{\cal E}_{a_5}$ on this surface, so that every term in~\eqref{equ:GR-5} has double poles on the same two curves through the total energy point as the corresponding term of the naive square. As at four points, the residue therefore involves derivatives of the minors, which now produce two powers of the brackets $\langle\bar k\bar l\rangle$. It can be evaluated using the techniques described in Appendix~\ref{app:momentum}, which give
\be
    A(1^- 2^- 3^+ 4^+ 5^+) \to \left[ \sum_{\sigma \in S_5/\mathbb{Z}_2} \sum_\pi s_{a_1 a_2} \hs s_{a_4 a_5} \hs {\rm PT}(\sigma) \hs {\rm PT}(\pi(\sigma)) \right] \frac{1}{E^4} \,.
\ee
Absorbing a numerical factor in the normalization and using the Kleiss--Kuijf and BCJ relations~\cite{Bern:2008qj}, we find
\beq
A(1^- 2^- 3^+ 4^+ 5^+)\ \to\ \Big[s_{12}\hs s_{34}\,{\rm PT}(12345)\,{\rm PT}(21435)+ s_{13}\hs s_{24}\,{\rm PT}(13245)\,{\rm PT}(31425)\Big]\,\frac{1}{E^4}\,,
\label{equ:GR-5-flat}
\eeq
where $s_{ij}\equiv\langle ij\rangle\langle\bar\imath\bar\jmath\rangle$ and ${\rm PT}(\sigma)$ denotes the Parke--Taylor factor on the right-hand side of~\eqref{equ:5pt-flat-term}. The expression in brackets is the five-graviton amplitude in its KLT form. Interestingly, the terms in~\eqref{equ:GR-5} in which $\pi$ exchanges the legs at one of the outer vertices, and those in which it exchanges the legs at both, are separately proportional to the amplitude in this limit, with relative weights $4$ and $-3$. It is only the squares of~\eqref{equ:GR-5-naive} that are not, and are therefore excluded. Nonetheless, both types of permutations with equal weights, as in~\eqref{equ:GR-5}, are required by factorization, which finally establishes~\eqref{equ:GR-5} as the desired correlator.

\newpage
\section{Conclusions and Outlook}
\label{sec:conclusions}

The orthogonal Grassmannian has recently emerged as a natural kinematic space for correlators of massless spinning fields in de Sitter space~\cite{Arundine:2026fbr}. Because it automatically encodes the constraints of conformal symmetry and current conservation, the correlators simplify drastically in this description. 
 The framework has since been
developed in several directions: the scalar four-point function of
higher-spin gravity was written as a Grassmannian integral~\cite{De:2026shn};
the Grassmannian was extended to supersymmetric
theories~\cite{Huang:2026tsh, Bala:2026hdm, Bala:2026bdx}; the four-point
Yang--Mills correlators were connected to positive
geometry~\cite{Arundine:2026qqg}; and gluon and graviton correlators were
derived from scalar generating potentials, giving a differential form of
the double copy~\cite{Bala:2026jsj} (see also~\cite{Bala:2026sfh}). So far, however, these results have
been restricted to four points, and the Grassmannian correlators have been
found one at a time, without a principle that organizes them.

\vskip 4pt
In this paper, we have explored the Grassmannian at five points and highlighted some of its new features, such as the structure of the Mandelstam invariants and how it is reflected in the different types of tree-level diagrams. We have also shown that tree-level correlators of gluons and gravitons in de Sitter space have a very simple representation in the Grassmannian that extends beyond four points. Our main result is that the Yang--Mills correlators up to five points can be written as a single sum over orderings of the external legs, 
\beq
A_{\rm YM}(1^- 2^- 3^+ \cdots n^+) =  \sum_{\sigma} \frac{{\color{Brown}{\cal H}_n^2} \hs c_\sigma}{{\color{Purple}{\cal K}_\sigma \bar {\cal K}_\sigma} \hs{\color{Green}{\cal S}_{\sigma}}}\, .
\label{equ:concl-YM}
\eeq
 Apart from its color factor ($c_\sigma$),
each term is built from just three ingredients: 
a helicity factor (${\color{Brown}{\cal H}_n^2}$), which is the same for all
terms; an energy factor (${\color{Purple}{\cal K}_\sigma \bar{\cal K}_\sigma}$),
which depends on the ordering and controls the energy singularities; and a
Mandelstam factor (${\color{Green}{\cal S}_{\sigma}}$), which vanishes on the
factorization channels of the corresponding diagram.
Expressed through minors of the Grassmannian, these ingredients make conformal symmetry and the correct factorization manifest, and the formula reduces to the Parke--Taylor form of the amplitude in the flat-space limit. Gravity correlators have a closely related form, 
\beq
A_{\rm GR}(1^- 2^- 3^+ \cdots n^+) =  \sum_{\sigma} \sum_\pi \frac{{\color{Brown}{\cal H}_n^4}}{{\color{Purple}({\cal K}_\sigma \bar {\cal K}_\sigma) ({\cal K}_{\pi(\sigma)} \bar {\cal K}_{\pi(\sigma)})} \,{\color{Green}{\cal S}_{\sigma}}}\, ,
\label{equ:concl-GR}
\eeq
where the color factors are dropped, the helicity factor is squared, and the two energy factors are evaluated on orderings related by a permutation. This structure is reminiscent of the KLT form of the double copy, and suggests that the double copy has a natural formulation in the Grassmannian.

\vskip 4pt
Several important problems are still open:
\begin{itemize}
\item The elephant in the room remains that the Grassmannian representation only captures certain discontinuities of the wavefunction coefficients. Extending these results to the full answers beyond discontinuities continues to be an important challenge.
\item Equations~\eqref{equ:concl-YM} and~\eqref{equ:concl-GR} capture the full results only for $n\leq 5$. Beyond five points, they miss additional topologies, such as the star diagrams that first appear at six points. Finding the ingredient that describes these topologies is a natural next step.
\item The gravity correlators~\eqref{equ:concl-GR} give first hints of a double-copy relation for cosmological correlators: they are built from the same ingredients as the Yang--Mills correlators, and they reduce to the KLT form of the graviton amplitude in the flat-space limit. It would be interesting to understand the origin of the additional permutation, to find out whether a kernel in the spirit of KLT can be defined directly in the Grassmannian, and to explore whether the same structure extends to other theories. This deserves further investigation.
\item Finally, it would be interesting to connect our results to positive geometry. At four points, the correlators were shown to be canonical forms~\cite{Arundine:2026qqg}. In Appendix~\ref{app:Permutations}, we show that factorization can be understood in terms of linear dependencies among the columns of the Grassmannian.  This points to a formulation of cosmological correlators in terms of on-shell diagrams, and suggests that the half-ladder sum is a sum over canonical forms. Making this precise would extend the results of~\cite{Arundine:2026qqg} to higher points.
\end{itemize}
We hope to report on some of these questions in future work.

\vspace{0.2cm}

\paragraph{Acknowledgments} We are grateful to Nima Arkani-Hamed, Mariana Carrillo-Gonz\'alez, Carolina Figueiredo, Harry Goodhew, Johannes Henn, Yu-tin Huang, Austin Joyce, Th\'eo Keseman, Lionel Mason, Ugo Moschella, Melvyn Nabavi, Marcelo dos Santos, David Skinner, and Jaroslav Trnka for helpful discussions.

\vskip 4pt
The research of MA, DB and CKK is funded by the European Union (ERC, \raisebox{-2pt}{\includegraphics[height=0.9\baselineskip]{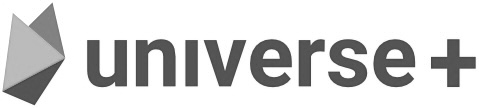}}, 101118787). DB is grateful to the Avery--Tsui Foundation for funding the Stephen W.~Hawking Professorship of Cosmology at the University of Cambridge. DB is further supported by a Yushan Professorship at National Taiwan University (NTU) funded by the Ministry of Education (MOE). GLP and FR are supported by the ERC (NOTIMEFORCOSMO, 101126304), by Scuola Normale, and by INFN (IS GSS-Pi). GLP is also supported by the Italian Ministry of Universities and Research (MUR) under contract 20223ANFHR
(PRIN2022). MHGL is funded by grant 116L104044 (Max Planck--IAS--NTU Center) at National Taiwan University. LDG acknowledges the Scuola Normale Superiore (Pisa, Italy), where this work was carried out. LDG is currently supported by the Austrian Science Fund (FWF) [10.55776/DOC3389025] at the University of Graz (Graz, Austria).

\vskip 4pt
We acknowledge the use of GPT-6.2 (OpenAI) and Opus 5.5/Fable 5.2 (Anthropic) to assist with fact-checking and editing. The authors take full responsibility for the content of the paper.

\newpage
\appendix

\section{Going to Momentum Space}
\label{app:momentum}

In this appendix, we describe how to perform the integrals over Grassmannian space to reproduce known momentum-space results up to five points.

\subsection{Grassmannian Integrals}
\label{app:fivepointsws}

In Section~\ref{sec:grassmannian}, we introduced the integral~\eqref{eq:masterint}:
\be
     \psi_n(\Lambda)  = \int \frac{\dif^{n \times 2n} C}{\mathrm{GL}(n)} \, \delta(C \cdot Q \cdot C^T) \, \delta(C \cdot \Lambda) \, A_n(C) \,.
    \label{eq:masterint-app}
\ee
In the following, we will explain how to evaluate this integral for $n=4$ and $5$. We specialize to the right branch of the Grassmannian and choose the standard chart $C=(1,-c)$, with $c_{ij}=-c_{ji}$. At four and five points, the solutions to the constraint $C\cdot\Lambda=0$ are then
\begin{align}
c_{ij}(\tau) &= \frac{\langle ij\rangle}{E} + \frac{\tau}{2}\hs \epsilon_{ijkl}\hs\langle\bar k\bar l\rangle\,, \label{equ:tau}\\
c_{ij}(\tau_m) &= \frac{\langle ij\rangle}{E} + \frac{\tau_m}{2}\hs \epsilon_{ijklm}\hs\langle\bar k\bar l\rangle\,, \label{equ:tau-m}
\end{align}
where $E$ is the total energy of the external legs. 
The integral in~\eqref{eq:masterint-app} then runs over the moduli $\tau$ and $\tau_m$, respectively. We discuss the two cases in turn.

\subsubsection*{Four points}

For $n=4$, we are then left with a one-dimensional integral. Dropping a momentum-conserving delta
function and a constant Jacobian, we get
\be
   \psi_4=\oint_\Gamma\frac{\dif\tau}{2\pi i}\,A_4(c(\tau))
     =\sum_{\tau_*}
        \underset{\tau=\tau_*}{\rm Res}\,A_4(c(\tau))\,,
  \label{equ:tau4-integral}
\ee
where $\tau_*$ denotes all poles of $A_4(c(\tau))$ inside the closed contour $\Gamma$.  
For the $s$-channel, the Mandelstam variable appearing in the denominator of $A_4(c(\tau))$ becomes~\cite{Arundine:2026fbr} 
\be
  S(\tau)= \langle\bar1\bar2\rangle\langle\bar3\bar4\rangle(\tau-\tau_s)(\tau-\bar\tau_s)\,,\qquad
  \tau_s \equiv \frac{E_LE_R}{E \langle\bar1\bar2\rangle\langle\bar3\bar4\rangle}\,,\quad
  \bar\tau_s \equiv \frac{\bar E_L\bar E_R}{E \langle\bar1\bar2\rangle\langle\bar3\bar4\rangle}\,,
  \label{equ:tau4-roots}
\ee
where $E_L \equiv k_{12}+k_s$ and $E_R \equiv k_{34}+k_s$, with $k_s=|\vec k_1+\vec k_2|$. 
Reversing the sign of $k_s$ yields the barred partial energies
$\bar E_L \equiv k_{12}-k_s$ and $\bar E_R \equiv k_{34}-k_s$. The $t$- and
$u$-channel functions $T(\tau)$ and $U(\tau)$ follow by relabeling
$(1,2,3,4)$ as $(1,4,2,3)$ and $(1,3,4,2)$, respectively.
Finally, the variables ${\cal E}$ and
${\cal E}_X$ defined in~\eqref{equ:folded-chart} 
become
\begin{align}
{\cal E}(\tau) &= -2E \hs \tau\,,\\
{\cal E}_X(\tau) &=-2 \langle\bar \imath \bar \jmath\rangle\langle\bar k\bar l\rangle (\tau-\tau_{ij})(\tau-\tau_{kl})\,,\qquad
  \tau_{ij}\equiv -\frac{(k_i+k_j)^2-|\vec k_i+\vec k_j|^2}{E\hs \langle\bar \imath \bar \jmath\rangle\langle\bar k\bar l\rangle}\,,
  \label{equ:tau4-folded}
\end{align}
where $\tau_{ij}$ and $\tau_{kl}$ are the zeros of $c_{ij}(\tau)$ and $c_{kl}(\tau)$, respectively.

\begin{figure}[t!]
	\centering
	\includegraphics[scale=1.2]{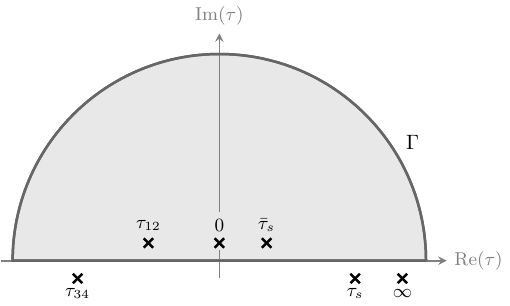} 
    \caption{Integration contour in the complex $\tau$-plane for the $s$-channel integral, assuming $E_{12}>0$. The integrand has poles at $\tau=0$, where ${\cal E}=0$; at the two roots $\tau_s$ and $\bar\tau_s$ of $S=0$; and at the two roots $\tau_{12}$ and $\tau_{34}$ of ${\cal E}_S=0$. After the $i\epsilon$ shifts, the contour encloses one root of each factor: $\tau=0$, $\bar\tau_s$ and $\tau_{12}$. The pole at infinity is shifted below the real axis and is not enclosed.}
\label{fig:tau4-contour}
\end{figure}

\vskip 4pt
We work with generic real kinematics in $(2,2)$ signature, assuming $E,k_s,k_t,k_u>0$. To regulate the behavior at the poles of $A_4$, we shift $S,T,U$ by $+i\epsilon$ and close the contour $\Gamma$ counterclockwise in
the upper half-plane, as shown in Figure~\ref{fig:tau4-contour}. This shifts ${\cal E}$
by $3i\epsilon$ and each ${\cal E}_X$ by $i\epsilon$. The same prescription moves the point at infinity to the lower half-plane, so that it is not included in the contour.
The sum in~\eqref{equ:tau4-integral} then runs over the poles at
\be
  \tau_* \ \equiv \ \{0,\bar\tau_s,\bar\tau_t,\bar\tau_u\}
  \ \cup\ \{\tau_{ij}\mid E_{ij}>0\}\,,
  \label{equ:tau4-sum}
\ee
where we have defined $E_{ij} \equiv E-2k_i-2k_j$. The contour encloses exactly one of the two zeros of each factor in the denominator of $A_4$: $\bar\tau_{s,t,u}$ rather than $\tau_{s,t,u}$, $\tau=0$ rather than $\tau=\infty$, and $\tau_{ij}$ or $\tau_{kl}$. 
In Section~\ref{ssec:4pt-examples}, we will apply this to some explicit examples.

\subsubsection*{Five points}

The five parameters $\tau_m$ in \eqref{equ:tau-m} are not independent, but are redundant under the shifts $\tau_m \to \tau_m+\langle\eta\hs\bar\lambda_m\rangle$, 
for an arbitrary spinor $\eta$. This implies that the integral for $\psi_5$ is over a three-dimensional parameter space. 
We fix the gauge redundancy by the condition~\eqref{equ:tau-gauge}. Including the Faddeev--Popov determinant, the integration measure then becomes
\be
    \dif\mu\equiv E^2\,\dif^5\tau\: \delta^2\bigg(\sum_{m=1}^5\tau_m\lambda_m\bigg)={\rm sgn}(j_1,j_2,i_1,i_2,i_3)\,\frac{E^2}{\langle j_1j_2\rangle}\,\dif\tau_{i_1}\wedge \dif\tau_{i_2}\wedge \dif\tau_{i_3}\,,
\label{equ:B1-measure}
\ee
where $\{i_1,i_2,i_3,j_1,j_2\}=\{1,\ldots,5\}$ and ${\rm sgn}$ is the sign of the permutation. This result can also be obtained directly from the measure $\dif^{10}C \: \delta(C\cdot \Lambda)$ in~\eqref{eq:masterint-app}. Up to the delta function of the spatial momentum, $\psi_5$ is a sum of iterated residues of $\dif\mu\,A_5$. Which residues contribute again depends on the poles of $A_5$ and on the $i\epsilon$ prescription.

\vskip 4pt
Contact integrands have poles only at ${\cal E}_m=-2E\tau_m=0$. For example, in Section~\ref{ssec:contact}, we found
\be
A^{--+++}_5 = \frac{c_{12}^6}{({\cal E}_3 \hs {\cal E}_4 \hs {\cal E}_5)^2}\,.
    \label{equ:contact-app}
\ee
The three planes ${\cal E}_{3,4,5}=0$ meet at $\tau_m=0$, which we call  the {\it total energy point} and denote by $O$. We use ${\cal E}_{3,4,5}$ as coordinates, and ${\cal E}_{1,2}$ are then fixed by $\sum_m{\cal E}_m\lambda_m=0$. Since $\tau_m=-{\cal E}_m/(2E)$, the measure~\eqref{equ:B1-measure}, with $(j_1,j_2)=(1,2)$, becomes $\dif\mu = - (8E\hs \langle12\rangle)^{-1} \dif{\cal E}_3\wedge\dif{\cal E}_4\wedge\dif{\cal E}_5$.
Using $E\hs c_{12}=\langle12\rangle-\tfrac12\big(\langle\bar4\bar5\rangle\hs{\cal E}_3+\langle\bar5\bar3\rangle\hs{\cal E}_4+\langle\bar3\bar4\rangle\hs{\cal E}_5\big)$ in the numerator of (\ref{equ:contact-app}), we then find
\be
\underset{O}{\rm Res} \hs \big(\dif \mu\,A^{--+++}_5\big)=\frac{15}{8}\,\frac{\langle12\rangle^2\langle\bar3\bar4\rangle\langle\bar4\bar5\rangle\langle\bar5\bar3\rangle}{E^7}\,.
\label{equ:B1-contact-residue}
\ee
Other contact diagrams can be obtained in the same way, from the residue at
the total energy point. Consider a contact integrand of the form  $A_5 = N(c_{ij})/(\mathcal{E}_{i_1}^{p_1} \mathcal{E}_{i_2}^{p_2} \mathcal{E}_{i_3}^{p_3})$.
If the three variables $\mathcal{E}_i = -2E\tau_i$ are used as coordinates,
the residue at the total energy point $O$ picks out the term in the
numerator proportional to
$\mathcal{E}_{i_1}^{p_1-1}\mathcal{E}_{i_2}^{p_2-1}\mathcal{E}_{i_3}^{p_3-1}$.
This residue diverges as $1/E^{d+1}$, where $d$ is the degree of $N(c_{ij})$.
In the limit $E \to 0$, the amplitude can therefore be read off from the
numerator by replacing each spinor helicity variable with its flat-space
counterpart.

\vskip 4pt
Exchange integrands have additional poles at $S_{12,3}=0$ and $\bar S_{12,3}=0$, where the Mandelstam minors were defined in~\eqref{equ:S123}. In the discussion below, we specialize for concreteness to Grassmannian correlators that integrate to the \emph{full} momentum-space wavefunction coefficients, as is the case for the examples in Section~\ref{sec:examples}. Theories like Yang--Mills and gravity have a richer singularity structure, as we will see explicitly in Section~\ref{app:YM5ptmomentum}.

\begin{figure}
\centering
\includegraphics[scale=1.15]{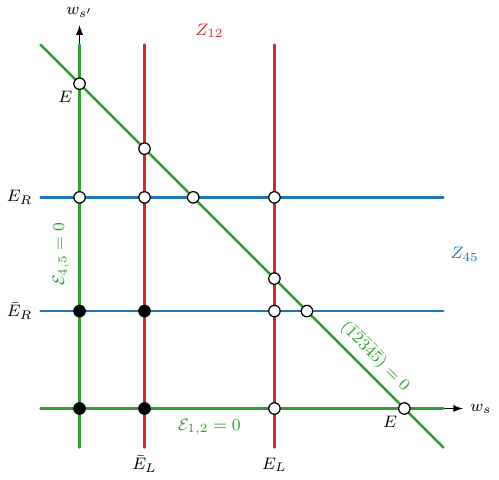}
\caption{The surface $\bar S_{12,3}=0$ in the variables $(w_s, w_{s'})$. The {\color{Red} red} lines are the singularities at $w_s=E_L$ and $w_s = \bar E_L$ ($Z_{12}$),
while the {\color{Purple} blue} lines are those at  $w_{s'}=E_R$ and $w_{s'} = \bar E_R$ ($Z_{45}$). The {\color{Green} green} lines denote singularities at $w_s=0$ (${\cal E}_{4,5}=0$), $w_{s'}=0$ (
${\cal E}_{1,2}=0$), and the line  $w_s+w_{s'}=E$, where $(\bar1\bar2\bar3\bar4\bar5)=0$. The black dots are the four residues that define the correlator in~\eqref{equ:B1-four-points}.}
\label{fig:Wplane}
\end{figure}

\vskip 4pt
For the first class of correlators, all residues that contribute lie on the surface $\bar S_{12,3}=0$: the point $O$ and the loci $Z_{12}$ and $Z_{45}$ of Section~\ref{ssec:higherMandel}. We therefore take the residue on this surface first. By~\eqref{equ:S-eps} and~\eqref{equ:5pt-Mandelstams}, we have $\bar S_{12,3}=\tfrac12(c_{13}{\cal E}_1+c_{23}{\cal E}_2)=\tfrac12(c_{34}{\cal E}_4+c_{35}{\cal E}_5)$, and we parametrize the surface as
\be
{\cal E}_1=-\frac{2w_{s'}}{\langle\bar4\bar5\rangle}\,c_{23}\,,\qquad {\cal E}_2=\frac{2w_{s'}}{\langle\bar4\bar5\rangle}\,c_{13}\,,\qquad {\cal E}_4=\frac{2w_s}{\langle\bar1\bar2\rangle}\,c_{35}\,,\qquad {\cal E}_5=-\frac{2w_s}{\langle\bar1\bar2\rangle}\,c_{34}\,.
\label{equ:B1-surface-equations}
\ee
The coordinates $w_s$ and $w_{s'}$ are the (off-shell) energies of the vertices $(1,2,s)$ and $(s',4,5)$ of the double-exchange diagram, and $w_3\equiv E-w_s-w_{s'}$ is the energy of its middle vertex. The origin $w_s=w_{s'}=0$ is the total energy point $O$.  The internal lines carry the off-shell momenta $P_s\equiv\lambda_1\bar\lambda_1^{T}+\lambda_2\bar\lambda_2^{T}+w_s\hs\epsilon$ and $P_{s'}\equiv\lambda_4\bar\lambda_4^{T}+\lambda_5\bar\lambda_5^{T}+w_{s'}\hs\epsilon$, with $\det P_s=(w_s-k_1-k_2)^2-k_s^2$ and $\det P_{s'}=(w_{s'}-k_4-k_5)^2-k_{s'}^2$. On the surface $\bar S_{12,3} =0$, we have
\be
\begin{aligned}
c_{12} &=\frac{w_s\hs w_3+\det P_s}{\langle\bar1\bar2\rangle\hs w_3}\,,\quad c_{45}=\frac{w_{s'}\hs w_3+\det P_{s'}}{\langle\bar4\bar5\rangle\hs w_3}\,,\\[4pt]
c_{a3} &=\frac{\langle\bar a'|P_s|3\rangle}{\langle\bar a'\bar a\rangle\hs w_3}\,, \quad c_{3b}=\frac{\langle3|P_{s'}|\bar b'\rangle}{\langle\bar b\bar b'\rangle\hs w_3}\,,\quad
c_{ab}=\frac{\langle\bar a'|P_sP_{s'}|\bar b'\rangle}{\langle\bar a'\bar a\rangle\langle\bar b\bar b'\rangle\hs w_3}\,,
\end{aligned}
\label{equ:B1-c}
\ee
where $\{a,a'\}=\{1,2\}$ and $\{b,b'\}=\{4,5\}$. Summing over $l\in\{1,2\}$ and $r\in\{4,5\}$, the brackets are $\langle\bar a|P_s|3\rangle\equiv\langle\bar a\bar l\rangle\langle l3\rangle+w_s\langle\bar a\hs3\rangle$, $\langle3|P_{s'}|\bar b\rangle\equiv\langle3r\rangle\langle\bar r\bar b\rangle-w_{s'}\langle3\hs\bar b\rangle$ and $\langle\bar a|P_sP_{s'}|\bar b\rangle\equiv\langle\bar a\bar l\rangle\langle lr\rangle\langle\bar r\bar b\rangle+w_s\langle\bar a\hs r\rangle\langle\bar r\bar b\rangle-w_{s'}\langle\bar a\bar l\rangle\langle l\hs\bar b\rangle-w_sw_{s'}\langle\bar a\bar b\rangle$. The other Mandelstam minor factorizes into the inverse propagators of the two internal lines,
\be
S_{12,3}=\frac{\det P_s\,\det P_{s'}}{\langle\bar1\bar2\rangle\langle\bar4\bar5\rangle\hs w_3^2}\,,
\label{equ:B1-S}
\ee
which is the analog of~\eqref{equ:tau4-roots}. Its zeros, $w_s= E_L \equiv k_{12}+k_s$ and $w_s = \bar E_L \equiv k_{12}-k_s$, and similarly $w_{s'}=E_R \equiv k_{45}+k_{s'}$ and $w_{s'} = \bar E_R \equiv k_{45}-k_{s'}$, are the lines of $Z_{12}$ and $Z_{45}$, on which the internal line has the energy $\pm k_s$ or $\pm k_{s'}$. Completing $(w_s,w_{s'})$ by a coordinate that rescales all $\tau_m$, the residue on the surface is
\be
\underset{\bar S_{12,3}=0}{\rm Res}\big(\dif\mu\,A_5\big)=-\frac{\big(A_5\hs\bar S_{12,3}\big)\big|_{\bar S_{12,3}=0}}{\langle\bar1\bar2\rangle\langle\bar4\bar5\rangle\hs w_3^2}\ \dif w_s\wedge \dif w_{s'}\,.
\label{equ:B1-first-residue}
\ee
By~\eqref{equ:B1-surface-equations}, the energy variables in the denominator become vertex energies times entries of $c$, and the entries of $c$ have the common denominator $w_3$. The remaining two-form is therefore singular only on the lines of Figure~\ref{fig:Wplane}: the axes $w_s=0$ and $w_{s'}=0$, the diagonal $w_3=0$, and the four lines of $Z_{12}$ and $Z_{45}$. Its denominators are those of the bulk diagram, written as an integral over the energies of its internal lines.

\vskip 4pt
The residue at $O$ is computed at $w_s = w_{s'} = 0$, and the leading contribution for $E \to 0$ reads
\be
    \underset{O}{\rm Res} \hs \bigg(\dif \mu \: \frac{c_{13}^p c_{35}^q \hat N(c_{ij})}{S_{12,3} \hs \bar S_{12,3} \hs \mathcal{E}_2^p \hs \mathcal{E}_4^q} \bigg) \propto \frac{\langle \bar 1 \bar 2 \rangle^{q-1} \langle \bar 4 \bar 5 \rangle^{p-1} \hat N(\langle i j \rangle)}{\langle 12 \rangle \langle 4 5 \rangle \hs E^{d-2}} + \mathcal{O}\big(E^{3-d}\big) \,.
\ee
In particular, it is obtained when all derivatives in the computation of the residue (whenever $p,q>1$) act on the negative powers of $w_3 \sim E$. This is the formula we used in Section~\ref{sec:examples}, which also determines the map~\eqref{equ:5pt-flat-minors}.

\vskip 4pt
As at four points, the contour follows from an $i\epsilon$ prescription. The vertex energies are shifted as $w_i\to w_i -i\epsilon$, and the propagators as $\det P\to\det P+i\epsilon$. In each variable, the contour then encloses exactly one of the two zeros of each factor: $w_s=0$ rather than $w_3=0$, and $w_s = \bar E_L$ rather than $E_L$, and likewise for $w_{s'}$ (with $E_L$ and $\bar E_L$ replaced by $E_R$ and $\bar E_R$). The analog of~\eqref{equ:tau4-sum} is the sum over the four black points of Figure~\ref{fig:Wplane},
\be
\psi_5\ \propto\ \bigg[\underset{w_s=0}{\rm Res}+\underset{w_s=\bar E_L}{\rm Res}\bigg]\bigg[\underset{w_{s'}=0}{\rm Res}+\underset{w_{s'}=\bar E_R}{\rm Res}\bigg]\,\underset{\bar S_{12,3}=0}{\rm Res}\big(\dif\mu\,A_5\big)\,.
\label{equ:B1-four-points}
\ee
This prescription was used in Section~\ref{sec:examples}. Further five-point examples (with more complicated analytic structure and contour choices) are presented in Section~\ref{app:YM5ptmomentum}.

\subsection{Four-Point Examples}
\label{ssec:4pt-examples}

In this subsection, we derive the momentum-space counterparts of the four-point Yang--Mills and gravity correlators described in Section~\ref{sec:YM+GR}. Requiring the momentum-space answers to be free of unphysical singularities, we also prove that our results in Grassmannian space are unique. The only singularities allowed in a momentum-space correlator are at the zeros of the total energy $E$, the partial energies $E_{L,R}^{(s,t,u)}$, and the exchanged energies $k_{s,t,u}$. Since the Grassmannian integrals produce discontinuities, their momentum-space counterparts can also be singular at the zeros of the folded partial energies $\bar E_{L,R}^{(s,t,u)}$. In the Grassmannian, these correspond to singularities at the zeros of the Mandelstam minors $S$, $T$, $U$, the total energy variable $\mathcal{E}$, and the energy minors~$\mathcal{E}_{S,T,U}$.

\paragraph{Yang--Mills} We begin with the study of Yang--Mills correlators. Up to the helicity factor, the most general Bose-symmetric and color-ordered correlator that is consistent with factorization on $S=0$ and $T = 0$ and satisfies the Kleiss--Kuijf relation is
\be
    \label{eq:appYMambig}
        A_4(a) = \frac{1}{S \hs T} \bigg( \frac{3-a}{\mathcal{E}} + \frac{1+a}{\mathcal{E}_U} - \frac{1-a}{\mathcal{E}_S} - \frac{1-a}{\mathcal{E}_T} \bigg) - \frac{8 \hs a}{3\hs \mathcal{E}_S \hs \mathcal{E}_T \hs \mathcal{E}_U} \,,
\ee
where $a$ is a free parameter.
We can easily set $a = 0$ by observing that, for example on $\tau=\tau_{34}$, we find $\langle \bar 1 \bar 2 \rangle^2 \mathcal{E}_T(\tau_{34}) = 2 \hs \langle 3 \bar 1 \rangle \langle 4 \bar 2 \rangle$. This amounts to the $u$-channel singularities $\langle 3 \bar 1 \rangle = 0$ and $\langle 4 \bar 2 \rangle = 0$ that should not appear in the color-ordered correlator or any discontinuity thereof. A similar problem appears on $\tau_{14}$ and $\tau_{23}$. Indeed, the value $a = 0$ amounts precisely to the result~(5.5) in~\cite{Arundine:2026fbr}. From the Grassmannian perspective, we have $\mathcal{E}_T \big|_{\mathcal{E}_S=0} =2 \hs U$, so the last term in (\ref{eq:appYMambig}) is ruled out by having the wrong ``folded'' flat-space limit at $\mathcal{E}_S = 0$.
More generally, the correlator must reduce to the amplitude not only at the zero of $\mathcal{E}$, but also at the zeros of $\mathcal{E}_S$, $\mathcal{E}_T$ and $\mathcal{E}_U$. This condition alone sets $a = 0$, without integrating to momentum space.

\vskip 4pt
In~\cite{Arundine:2026fbr}, it was found that
\be\label{equ:disc-123-4ptgrav}
    \int_{\Gamma} \frac{\dif \tau}{2 \pi i} \hs (12\bar3\bar4)^2 A_4(0) = \mathrm{Disc}_{k_1^2, k_2^2, k_3^2} \hs [\psi_4(1^- 2^- 3^+ 4^+)]\,,
\ee
where the contour $\Gamma$ contained residues with fractional weights. Here, we observe that, if we instead add together the residues at $\tau = 0, \hs \bar \tau_{s,t}, \hs \tau_{12}, \hs \tau_{23}, \hs \tau_{13}$ with {\it unit} coefficients, as prescribed in~\eqref{equ:tau4-sum} (in the region $E_{12}, E_{23}, E_{13} > 0$), we find
\be\label{equ:decomposition-momentum-gluon}
    \int \frac{\dif \tau}{2 \pi i} \hs (12\bar3\bar4)^2 A_4(0) = \mathrm{Disc}_{k_1^2, k_2^2} \hs [(\psi_4)_{k_s}] + \mathrm{Disc}_{k_2^2, k_3^2} \hs [(\psi_4)_{k_t}] + \mathrm{Disc}_{k_1^2, k_3^2} \hs [(\psi_4)_{k_u}] \,,
\ee
where we dropped the helicity labels, and defined $(f)_x \equiv \frac{1}{2}(f(x)+f(-x))$ as the even part with respect to the internal energies. The fractional residues needed to construct the triple discontinuity in \eqref{equ:disc-123-4ptgrav} are then clearly explained by the relation
\be
\begin{aligned}
\label{eq:tripleasevdisc}
    \mathrm{Disc}_{k_1^2, k_2^2, k_3^2} \hs [\psi_4] = \; & \mathrm{Disc}_{k_1^2, k_2^2} \hs [(\psi_4)_{k_s}] + \mathrm{Disc}_{k_2^2, k_3^2} \hs [(\psi_4)_{k_t}] + \mathrm{Disc}_{k_1^2, k_3^2} \hs [(\psi_4)_{k_u}] \\[4pt]
        & -\frac{1}{3} \int_{0|\infty} \frac{\dif\tau}{2\pi i} \hs (12\bar3\bar4)^2 A_4(0) \,,
\end{aligned}
\ee
where $0|\infty$ denotes the difference between residues at $\tau = 0$ and at $\tau = \infty$. This discussion addresses an open point of our previous work~\cite{Arundine:2026fbr}.

\paragraph{Gravity} We now turn to the four-point gravity correlator. Stripped
of its helicity factor, the most general Bose-symmetric correlator that
factorizes correctly on $S = 0$, $T = 0$ and $U = 0$ is
\be\label{equ:A4-abc}
    A_4(a,b,c) = A_4(0,0,0) + \frac{a \hs \mathcal{E}^3 + b \hs \mathcal{E} \hs (S \hs T + S \hs U + T \hs U) + c \hs S\hs T \hs U}{\mathcal{E}^2 \hs \mathcal{E}_S^2 \hs \mathcal{E}_T^2 \hs \mathcal{E}_U^2} \,,
\ee
where $A_4(0,0,0)$ is the correlator~\eqref{equ:GR-4}. To fix the parameters,
we require that the integral reproduces the same combination of
discontinuities as for Yang--Mills. Summing the residues at
$\tau = 0, \hs \bar \tau_{s,t,u}, \hs \tau_{12}, \hs \tau_{23}, \hs \tau_{13}$,
each with unit coefficient, as prescribed in~\eqref{equ:tau4-sum}, we must find
\be
    \label{eq:discevapp}
    \int \frac{\dif \tau}{2 \pi i} \hs (12\bar3\bar4)^4 A_4 = \mathrm{Disc}_{k_1^2, k_2^2} \hs [(\psi_4)_{k_s}] + \mathrm{Disc}_{k_2^2, k_3^2} \hs [(\psi_4)_{k_t}] + \mathrm{Disc}_{k_1^2, k_3^2} \hs [(\psi_4)_{k_u}] \,,
\ee
where we have again dropped the helicity labels.

\vskip 4pt
The three terms on the right-hand side of~\eqref{eq:discevapp} have two
properties that constrain the integrand. First, each of them contains the
total energy singularity, with the full amplitude as its coefficient, but only
one of the three folded singularities. Second, the first term is
invariant under flipping the signs of $k_1$ and $k_2$,
i.e.~under $\lambda_{1,2} \leftrightarrow \bar\lambda_{1,2}$ while keeping their helicities fixed, and similarly for
the other two terms. In the Grassmannian, this flip exchanges the columns
$1 \leftrightarrow \bar 1$ and $2 \leftrightarrow \bar 2$, and effectively acts on the
integrand as $\sigma_S \colon S \mapsto -S$, which exchanges $\mathcal{E}$ and
$\mathcal{E}_S$, without altering the polarization factor. The correlator must therefore be of the form
\be
    \label{eq:A4Evdec}
    A_4 = A_{4,S} + A_{4,T} + A_{4,U} \,, \qquad \sigma_X A_{4,X} = A_{4,X}\,,
\ee
where $A_{4,X}$ generates the corresponding term in~\eqref{eq:discevapp}. It
is singular at $\mathcal{E}=0$ and $\mathcal{E}_X=0$, but regular at the folded
singularities of the other two channels and at $X = 0$. Near $\mathcal{E}_S=0$, the
correlator is then dominated by $A_{4,S}$, while all three terms of
$\sigma_S A_4$ are singular there, with the same singular part. The
combination $A_4 - \frac{1}{3} \hs \sigma_X A_4$
must therefore be regular at $\mathcal{E}_X=0$. 
The correlator $A_4(0,0,0)$ satisfies this condition, so that it only
constrains the second term in~\eqref{equ:A4-abc}. For $X=S$, the double pole
of this term at $\mathcal{E}_S=0$ cancels only for $b=-4a$ and $c=6a$. This
leaves a simple pole,
\be
    A_4 - \frac{1}{3} \hs \sigma_S A_4 = -\frac{a}{3}\, \frac{\mathcal{E}_T^2 + 4\hs \mathcal{E}_T \mathcal{E}_U + \mathcal{E}_U^2}{\mathcal{E}_S\,\mathcal{E}^2\hs \mathcal{E}_T^2 \hs \mathcal{E}_U^2} + \mathcal{O}(\mathcal{E}_S^0)\,,
\ee
which cancels only for $a=0$, so that $a=b=c=0$.
The correlator~\eqref{equ:GR-4} is therefore the unique Bose-symmetric
function with the correct factorization and folded singularities.

\vskip 4pt
With the integrand fixed, we have confirmed~\eqref{eq:discevapp} by summing
the residues explicitly. The correlator~\eqref{equ:GR-4} thus reproduces the
expected discontinuities of the graviton wavefunction coefficient. As for
Yang--Mills, the triple discontinuity
$\mathrm{Disc}_{k_1^2, k_2^2, k_3^2} \hs [\psi_4]$ can be obtained
from~\eqref{eq:discevapp} by the same subtraction as
in~\eqref{eq:tripleasevdisc}, with $(12\bar3\bar4)^2 A_4(0)$ replaced by
$(12\bar3\bar4)^4 A_4(0,0,0)$. The subtraction removes the overcounting of the
total energy singularity, to which all three terms of~\eqref{eq:A4Evdec}
contribute.

\subsection{Five-Point Examples}
\label{app:YM5ptmomentum}

We now turn to a concrete five-point example: the all-plus Yang--Mills five-point function, whose momentum-space form was derived in~\cite{He:2026bwn}. We show that the Grassmannian integral reproduces the discontinuity $\mathrm{Disc}_{k_1^2,k_3^2,k_5^2} [\psi_5^{+++++}]$.

\begin{table}[t!]
\centering
\footnotesize
\setlength{\tabcolsep}{3.5pt}
\renewcommand{\arraystretch}{1.25}
\begin{tabular}{@{}l c c c c c c c@{}}
\toprule
term & $\sigma$ & $\varsigma_\sigma$ & \begin{tabular}[b]{@{}c@{}}{\color{Purple}total}\\[-4pt]{\color{Purple}energy}\end{tabular} & \begin{tabular}[b]{@{}c@{}}{\color{Orange}folded}\\[-4pt]{\color{Orange}energy}\end{tabular} & {\color{Green}cut of $s$} & {\color{Green}cut of $s'$} & {\color{Red}double cut}\\
\midrule
$1/({\cal K}_{15}\hs{\cal S}_{12,3})$ & $(1,2,3,4,5)$ & $+$ & -- & {\color{Orange}$O_{15}$} & {\color{Green}$Z^-_{12},\ c_{34}$} & {\color{Green}$Z^-_{45},\ c_{23}$} & {\color{Red}$Z^-_{12},\ Z^-_{45}$}\\
$1/({\cal K}_{24}\hs{\cal S}_{12,3})$ & $(2,1,3,5,4)$ & $+$ & {\color{Purple}$O$} & {\color{Orange}$O_{24}$} & {\color{Green}$Z^+_{12},\ c_{35}$} & {\color{Green}$Z^+_{45},\ c_{13}$} & {\color{Red}$Z^+_{12},\ Z^+_{45}$}\\[2pt]
$1/({\cal K}_{13}\hs{\cal S}_{23,4})$ & $(3,2,4,5,1)$ & $-$ & -- & {\color{Orange}$O_{13}$} & {\color{Green}$Z^-_{23},\ c_{45}$} & {\color{Green}$Z^-_{51},\ c_{24}$} & {\color{Red}$Z^-_{23},\ Z^-_{51}$}\\
$1/({\cal K}_{35}\hs{\cal S}_{23,4})$ & $(3,2,4,1,5)$ & $+$ & -- & {\color{Orange}$O_{35}$} & {\color{Green}$Z^-_{23},\ c_{14}$} & {\color{Green}$Z^-_{51},\ c_{24}$} & {\color{Red}$Z^-_{23},\ Z^-_{51}$}\\[2pt]
$1/({\cal K}_{13}\hs{\cal S}_{34,5})$ & $(3,4,5,2,1)$ & $-$ & -- & {\color{Orange}$O_{13}$} & {\color{Green}$Z^-_{34},\ c_{25}$} & {\color{Green}$Z^-_{12},\ c_{45}$} & {\color{Red}$Z^-_{34},\ Z^-_{12}$}\\
$1/({\cal K}_{24}\hs{\cal S}_{34,5})$ & $(4,3,5,1,2)$ & $-$ & {\color{Purple}$O$} & {\color{Orange}$O_{24}$} & {\color{Green}$Z^+_{34},\ c_{15}$} & {\color{Green}$Z^+_{12},\ c_{35}$} & {\color{Red}$Z^+_{34},\ Z^+_{12}$}\\[2pt]
$1/({\cal K}_{24}\hs{\cal S}_{45,1})$ & $(4,5,1,3,2)$ & $-$ & {\color{Purple}$O$} & {\color{Orange}$O_{24}$} & {\color{Green}$Z^+_{45},\ c_{13}$} & {\color{Green}$Z^+_{23},\ c_{15}$} & {\color{Red}$Z^+_{45},\ Z^+_{23}$}\\
$1/({\cal K}_{35}\hs{\cal S}_{45,1})$ & $(5,4,1,2,3)$ & $-$ & -- & {\color{Orange}$O_{35}$} & {\color{Green}$Z^-_{45},\ c_{12}$} & {\color{Green}$Z^-_{23},\ c_{14}$} & {\color{Red}$Z^-_{45},\ Z^-_{23}$}\\[2pt]
$1/({\cal K}_{13}\hs{\cal S}_{51,2})$ & $(1,5,2,4,3)$ & $+$ & -- & {\color{Orange}$O_{13}$} & {\color{Green}$Z^-_{51},\ c_{24}$} & {\color{Green}$Z^-_{34},\ c_{25}$} & {\color{Red}$Z^-_{51},\ Z^-_{34}$}\\
$1/({\cal K}_{35}\hs{\cal S}_{51,2})$ & $(5,1,2,4,3)$ & $-$ & -- & {\color{Orange}$O_{35}$} & {\color{Green}$Z^-_{51},\ c_{24}$} & {\color{Green}$Z^-_{34},\ c_{12}$} & {\color{Red}$Z^-_{51},\ Z^-_{34}$}\\
\bottomrule
\end{tabular}
\caption{The ten terms $\varsigma_\sigma A_\sigma$ of the reduced correlator~\eqref{equ:B2-reduced}, up to the helicity factor $(\bar1\bar2\bar3\bar4\bar5)^2$, grouped by planar diagram, and the points at which their residues are taken. An entry $\{ Z^\pm_{ij}, c_{pq} \}$ is the crossing of the line $Z^\pm_{ij}$ and the line $c_{pq}=0$, and $\{Z^\pm_{ij}, Z^\pm_{pq}\}$ is the crossing of the two lines. The lines $Z^+$ (defined by $w_s = \bar E_L$ and $w_{s'} = \bar E_R$) are used if the legs $a_1,a_5$ are uncut and the lines $Z^-$ (defined by $w_s = E_L$ and $w_{s'} = E_R$) if they are cut. $O$ is the total energy point and $O_{a_1a_5}$ is the folded energy point of the term with the ends $a_1$ and $a_5$.}
\label{tab:B2-residues}
\end{table}

\vskip 4pt
For convenience, we repeat the reduced Grassmannian correlator~\eqref{equ:reduced5}:
\be
\begin{aligned}
\hat{\mathcal{A}}_{135} = (\bar1\bar2\bar3\bar4\bar5)^2\,\Bigg[&\frac{1}{{\cal S}_{12,3}}\bigg(\frac{1}{{\cal K}_{15}}+\frac{1}{{\cal K}_{24}}\bigg)+\frac{1}{{\cal S}_{23,4}}\bigg(\frac{1}{{\cal K}_{13}}+\frac{1}{{\cal K}_{35}}\bigg)+\frac{1}{{\cal S}_{34,5}}\bigg(\frac{1}{{\cal K}_{13}}+\frac{1}{{\cal K}_{24}}\bigg)\\[2pt]
&+\frac{1}{{\cal S}_{45,1}}\bigg(\frac{1}{{\cal K}_{24}}+\frac{1}{{\cal K}_{35}}\bigg)+\frac{1}{{\cal S}_{51,2}}\bigg(\frac{1}{{\cal K}_{13}}+\frac{1}{{\cal K}_{35}}\bigg)\Bigg]\,.
\end{aligned}
\label{equ:B2-reduced}
\ee
Each of the ten terms in this expression has the form
$1/({\cal K}_{ij}\,{\cal S}_{ab,c})$. We label each term by the ordering
$\sigma = (a_1,\ldots,a_5)$ of the external legs, in which it takes the form
$1/({\cal K}_{a_1a_5}\hs {\cal S}_{a_1a_2,a_3})$. We can then write
\be
\hat{\mathcal{A}}_{135}=\sum_{\sigma}\varsigma_\sigma\hs A_\sigma\,,\qquad A_\sigma\equiv\frac{(\bar1\bar2\bar3\bar4\bar5)^2}{{\cal K}_{a_1a_5}\hs {\cal S}_{a_1a_2,a_3}}\,,
\ee
where the sum runs over the ten orderings listed in Table~\ref{tab:B2-residues}, and $\varsigma_\sigma=\pm1$ is the sign of the corresponding term in~\eqref{equ:n5}.

\vskip 4pt
We compute residues using the parametrization~\eqref{equ:B1-c}, with the replacement $(1,2,3,4,5)\to(a_1,a_2,a_3,a_4,a_5)$. All the points that are needed for the match to momentum space again lie on the surface $\bar S_{a_1 a_2,a_3} = 0$. As ${\cal E}_{a_i}$ corresponds to the Pfaffian of a matrix, it acquires signs depending on the ordering of the external legs. For this reason, we normalize the energy variables as
\be
\begin{aligned}
{\cal E}_{a_1}&=-\,{\rm sgn}(\sigma)\,\frac{2\hs w_{s'}}{\langle\bar a_4\bar a_5\rangle}\,c_{a_2a_3}\,,&\qquad {\cal E}_{a_4}&=\phantom{-}{\rm sgn}(\sigma)\,\frac{2\hs w_s}{\langle\bar a_1\bar a_2\rangle}\,c_{a_3a_5}\,,\\[2pt]
{\cal E}_{a_2}&=\phantom{-}{\rm sgn}(\sigma)\,\frac{2\hs w_{s'}}{\langle\bar a_4\bar a_5\rangle}\,c_{a_1a_3}\,,&\qquad {\cal E}_{a_5}&=-\,{\rm sgn}(\sigma)\,\frac{2\hs w_s}{\langle\bar a_1\bar a_2\rangle}\,c_{a_3a_4}\,,
\end{aligned}
\label{equ:B2-E-w}
\ee
where ${\rm sgn}(\sigma)$ is the sign of the ordering, as in~\eqref{equ:E5-chart}.

\begin{figure}[t]
\centering
\includegraphics[scale=1.1]{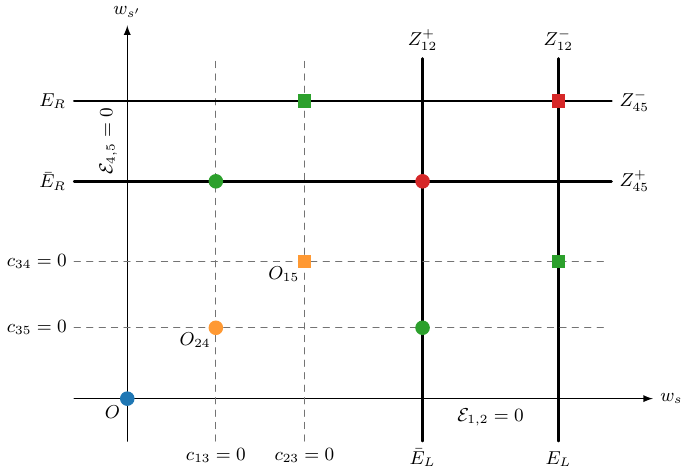}
\caption{The nine residue points of the two terms of the diagram $(12)3(45)$, i.e.~of the first two rows of Table~\ref{tab:B2-residues}, on the surface $\bar S_{12,3}=0$, in the coordinates $w_s$ and $w_{s'}$ of Figure~\ref{fig:Wplane}. Circles are the points of the term $1/({\cal K}_{24}{\cal S}_{12,3})$, with uncut ends, and squares those of the term $1/({\cal K}_{15}{\cal S}_{12,3})$, with cut ends. Thick lines are the cut lines $Z^\pm_{12}$ and $Z^\pm_{45}$. On the dashed lines, one energy variable vanishes: ${\cal E}_1$ on $c_{23}=0$, ${\cal E}_2$ on $c_{13}=0$, ${\cal E}_5$ on $c_{34}=0$ and ${\cal E}_4$ on $c_{35}=0$. On the two axes, which meet at $O$, two of them vanish.}
\label{fig:YM-grid}
\end{figure}

\vskip 4pt
Table~\ref{tab:B2-residues} lists the points of all ten terms whose residues reproduce the momentum-space target, and Figure~\ref{fig:YM-grid} shows them for the two terms of the diagram $(12)3(45)$. A novelty with respect to Appendix~\ref{app:fivepointsws} is the {\color{Orange}folded energy point} $O_{a_1a_5}$, in analogy with $\tau_{ij}$ at four points, which encodes the folded energy singularity at $E-2k_{a_1}-2k_{a_5}=0$. It is defined by $c_{a_2 a_3} = c_{a_2 a_4} = c_{a_3 a_4} = 0$, where $\mathcal{E}_{a_1}$ and $\mathcal{E}_{a_5}$ also vanish. We also find novel {\color{Green}single cuts} of $s$ and $s'$ at the crossings of $Z^\pm_{a_1a_2}$ and the line $c_{a_3 a_4}=0$, and of $Z^\pm_{a_4a_5}$ and the line $c_{a_2a_3} = 0$, which are recursively inherited from the four-point folded energy singularities. Some of the residues are taken from the same point: for instance, $O$ is shared by the three terms with the ends $\{2,4\}$. The sum of the residues from the same point can generally be further simplified: in this example, the residues from $O$ can be combined using the Kleiss--Kuijf relations. Adding the residue at $O$ and subtracting all others, we reproduce numerically the triple discontinuity of the result in~\cite{He:2026bwn}.

\vskip 4pt
For all-plus external helicities, the recursive structure of the necessary residues, along with their physical interpretation, allows us to naturally extend the construction of Figure~\ref{fig:Wplane} (valid when external discontinuities do not appear) to the one of Figure~\ref{fig:YM-grid}, in a similar way to the four-point integration. Furthermore, all the necessary residues lie on the surface $\bar S_{a_1 a_2, a_3} = 0$, which allows us to use its convenient two-variable parametrization. Although we have not discussed it explicitly, we have also found a combination of residues that reproduces the same discontinuity of the MHV wavefunction coefficient using precisely~\eqref{equ:reduced5}. In this case, however, no combination of residues belonging only to $\bar S_{a_1 a_2,a_3} = 0$ provides a match, and the two new classes of residues, i.e.~those on the line $w_s+w_{s'} = E$ of $\bar S_{a_1 a_2,a_3} = 0$, and those outside this surface, are demanded by the (folded) total energy poles. Similar issues arise for the graviton correlator~\eqref{equ:GR-5}. We leave these investigations to future work.

\newpage
\section{Five-Point Cutting Rule}
\label{app:fivecutting}

In this appendix, we prove the five-point factorization condition
\begin{equation}
\underset{S_{12,3}=0}{\text{Res}} \; \underset{\bar S_{12,3}=0}{\text{Res}} \hs A_5 
\big|_{Z_{12}} = S_R \sum_{h=\pm} A_{3,L}^{(+h)} A_{4,R}^{(-h)} \,,
\label{formula:Residue5}
\end{equation}
where $S_R \equiv (3s\bar 3 \bar s)$ denotes the $s$-channel Mandelstam of the legs $(s,3,4,5)$. The argument has two parts. In Section~\ref{sec:glue}, we combine the five-point cutting rule with the gluing of a three-point and four-point Grassmannian, which gives the discontinuity of the momentum-space wavefunction coefficient $\psi_5$ as an integral localized on the two minors $ \bar S_{12,3} \equiv (123\bar1 \bar2)$ and $S_{12,3} \equiv (\bar 1 \bar 2 \bar 3 1 2)$. In Section~\ref{sec:origin}, we compare this result with the Grassmannian form of the discontinuity and read off the result~\eqref{formula:Residue5}.
 
\subsection{Gluing Lower Points}
\label{sec:glue}

Our strategy closely parallels the derivation presented in Appendix B of~\cite{Arundine:2026fbr}. We begin with the five-point cutting rule
\begin{equation}
    \mathop{\rm Disc}_{k_s^2}[\psi_5^\prime]=-\frac{1}{2k_s}\sum_h\mathop{\rm Disc}_{k_s^2}[\psi_{3,L}^{\prime \hs(+h)}]\, \mathop{\rm Disc}_{k_s^2}[\psi_{4,R}^{\prime \hs(-h)}] \,,
\label{formula:cutting_5}
\end{equation}
where $k_s$ denotes the exchanged energy $|\vec k_1 + \vec k_2|$, and the primes indicate that the momentum-conserving deltas have been stripped from each $\psi_n$. We then write the right-hand side as a  Grassmannian integral. To this end, we multiply~\eqref{formula:cutting_5} by the overall momentum-conserving delta function, and obtain 
\begin{equation}
\begin{split}
    & \frac{1}{2k_s}\sum_h\mathop{\rm Disc}_{k_s^2}[\psi_{3,L}^{\prime \hs (+h)}] \hs \mathop{\rm Disc}_{k_s^2}[\psi_{4,R}^{\prime \hs (-h)}] \hs  \delta(\vec{k}_{12345}) \\
    = \;  & \sum_h \int \frac{\dif^3k_s}{2k_s}\, \delta(\vec{k}_{12s}) \, \mathop{\rm Disc}_{k_s^2}[\psi_{3,L}^{\prime \hs (+h)}]\, \mathop{\rm Disc}_{k_s^2}[\psi_{4,R}^{\prime \hs (-h)}]\, \delta(\vec{k}_{345}-\vec{k}_s),
\end{split}
\end{equation}
where $\vec{k}_{ij \ldots m} \equiv \vec{k}_i + \vec{k}_j + \cdots + \vec{k}_m$. In this equality, we have introduced an integration over the exchanged momentum and factorized the overall momentum-conserving delta function. From the perspective of the three- and four-point functions, the momentum $\pm \vec{k}_s$ simply plays the role of an external leg. Consequently, assuming that each discontinuity can be written in terms of a lower-point Grassmannian, we have
\begin{align}
    \delta(\vec{k}_{12s})\,\mathop{\rm Disc}_{k_s^2}[\psi_{3,L}^{\prime \hs (+h)}]
    &=\int \dif C_L\,\delta(C_L\cdot\Lambda_L)\,A_{3,L}^{(+h)}(C_L)\,, \\[4pt]
    \delta(\vec{k}_{345}-\vec{k}_s)\,\mathop{\rm Disc}_{k_s^2}[\psi_{4,R}^{\prime \hs (-h)}]
    &=\int \dif C_R \,\delta(C_R\cdot\Lambda_R)\,A_{4,R}^{(-h)}(C_R)\,,
\end{align}
where $C_L\in \mathrm{OGr}(3,6)$ and $C_R\in \mathrm{OGr}(4,8)$, and the matrices $\Lambda_L$ and $\Lambda_R$ are given by
\begin{equation}
\Lambda_L =
\begin{pmatrix}
\lambda_1^1 & \lambda_1^2 \\
\lambda_2^1 & \lambda_2^2 \\
\lambda_s^1 & \lambda_s^2 \\
\bar{\lambda}_1^1 & \bar{\lambda}_1^2 \\
\bar{\lambda}_2^1 & \bar{\lambda}_2^2 \\
\bar{\lambda}_s^1 & \bar{\lambda}_s^2
\end{pmatrix},
\qquad
\Lambda_R =
\begin{pmatrix}
\lambda_3^1 & \lambda_3^2 \\
\lambda_4^1 & \lambda_4^2 \\
\lambda_5^1 & \lambda_5^2 \\
\lambda_s^1 & \lambda_s^2 \\
\bar{\lambda}_3^1 & \bar{\lambda}_3^2 \\
\bar{\lambda}_4^1 & \bar{\lambda}_4^2 \\
\bar{\lambda}_5^1 & \bar{\lambda}_5^2 \\
-\bar{\lambda}_s^1 & -\bar{\lambda}_s^2
\end{pmatrix}.
\end{equation}
Note that the last entry of $\Lambda_R$ is $-\bar{\lambda}_s$, reflecting the minus sign appearing in the momentum-conserving delta function. Combining the two Grassmannians, we obtain
\begin{align}\label{equ:5DiscMomentum}
    \mathop{\rm Disc}_{k_s^2}[\psi_5]
    &=-\int \dif C_{L\times R}\sum_h\int \frac{\dif^2\lambda_s\,\dif^2\bar{\lambda}_s}{\mathrm{GL}(1)}\, \delta(C_{L\times R}\cdot\Lambda_{L\times R})\, A_{3,L}^{(+h)}A_{4,R}^{(-h)} \nonumber \\[4pt]
    &=-\int \dif C_{L\times R}\sum_hA_{3,L}^{(+h)}A_{4,R}^{(-h)}\int\frac{\dif^2\lambda_s\,
    \dif^2\bar{\lambda}_s}{\mathrm{GL}(1)}\, \delta(C_{L\times R}\cdot\Lambda_{L\times R})\,,
\end{align}
where we have introduced the compact notation
\begin{equation}
C_{L\times R}=
\begin{pmatrix}
C_L&0\\
0&C_R
\end{pmatrix},
\qquad
\Lambda_{L\times R}=
\begin{pmatrix}
\Lambda_L\\
\Lambda_R
\end{pmatrix}.
\end{equation}
For concreteness, we assume that $A_{3,L}^{(+h)}$ and $A_{4,R}^{(-h)}$ both localize on the right branch, and we fix the gauge of $C_L$ and $C_R$ by
\begin{equation}
C_L=
\begin{pmatrix}
1 & 0 & 0 & 0 &-c_{12}&-c_{1s}\\
0 & 1 & 0 & c_{12}&0 & -c_{2s}\\
0 & 0 & 1& c_{1s}&c_{2s}&0
\end{pmatrix},
\qquad
C_R=
\begin{pmatrix}
0 & -c_{34} & -c_{35} & -c_{3\bar{s}}&1&0&0&0 \\
c_{34} & 0 & -c_{45} & -c_{4\bar{s}}&0&1&0&0 \\
c_{35} & c_{45} & 0 & - c_{5 \bar{s}}&0&0&1&0 \\
c_{3\bar{s}} & c_{4\bar{s}}&c_{5\bar{s}}&0&0&0&0&1
\end{pmatrix}.
\end{equation}
The delta function $\delta(C_{L \times R} \cdot \Lambda_{L \times R})$ allows us to fix the values of $\lambda_s$ and $\bar \lambda_s$ as
\begin{equation}
\begin{split}
    & \lambda_s=-c_{1s} \bar{\lambda}_1 -c_{2s} \bar{\lambda}_2\,, \\
    & \bar{\lambda}_s = c_{3\bar{s}} \lambda_3 + c_{4 \bar{s}} \lambda_4 + c_{5 \bar{s}} \lambda_5\,.
\end{split}
\end{equation}
We can then integrate over $\dif^2\lambda_s\,\dif^2\bar{\lambda}_s$ by substituting these expressions back into the remaining constraints. One can readily verify that the resulting equations are equivalent to $C\cdot\Lambda=0$, where
\begin{equation}
\label{eq:leftgluedapp}
C=
\begin{pmatrix}
1 & 0 & -c_{1s}c_{3\bar{s}} & -c_{1s}c_{4\bar{s}} & -c_{1s}c_{5\bar{s}} & 0 & -c_{12} & 0 & 0 & 0 \\
0 & 1 & -c_{2s}c_{3\bar{s}} & -c_{2s}c_{4\bar{s}} & -c_{2s} c_{5\bar{s}} & c_{12} & 0 & 0 & 0 & 0 \\
0 & 0 & 0 & -c_{34} & -c_{35} & c_{1s} c_{3\bar{s}}& c_{2s} c_{3\bar{s}} & 1 & 0 & 0 \\
0 & 0 & c_{34} & 0 & -c_{45} & c_{1s} c_{4\bar{s}}& c_{2s}c_{4\bar{s}} & 0 & 1 & 0 \\
0 & 0 & c_{35} & c_{45} & 0 & c_{1s}c_{5\bar{s}} & c_{2s}c_{5\bar{s}} & 0 & 0 & 1
\end{pmatrix},
\end{equation}
and $\Lambda$ is the standard five-point kinematic matrix built from $\{\lambda_1,\ldots,\lambda_5,\bar{\lambda}_1,\ldots,\bar{\lambda}_5\}$. It is worth emphasizing that, by fixing the gauges for $C_L$ and $C_R$, we automatically select a specific chart for the glued plane $C$, determined by the cutting construction. Since both factors are on the right branch, the glued plane lies on the left branch of $\mathrm{OGr}(5,10)$.

\vskip 4pt
Combining everything, we obtain
\begin{equation}
    \label{eq:DiscasCLRint5pt}
    \mathop{\rm Disc}_{k_s^2}[\psi_5]=-\int\frac{\dif C_{L\times R}}{\mathrm{GL}(1)}\,\delta(C\cdot\Lambda)\sum_h A_{3,L}^{(+h)}A_{4,R}^{(-h)}\,.
\end{equation}
The remaining task is to show that
\begin{equation}
    \label{eq:CLRasZ12}
    \int\frac{\dif C_{L\times R}}{\mathrm{GL}(1)}=\int \dif C \, S_R \hs \delta(\bar S_{12,3}) \hs \delta(S_{12,3}) \big|_{Z_{12}}\,,
\end{equation}
where $Z_{12}$ denotes the solution of the delta functions parametrized on the left branch by~\eqref{eq:leftgluedapp}. To prove this, we first insert the identity
\begin{equation}
    1=\int \dif^6c_{lr} \: \prod_{l,r}\delta(c_{lr}-c_{ls}c_{r\bar s})\,,
\end{equation}
where $l=1,2$ and $r=3,4,5$. This gives
\begin{align}
     \int \frac{\dif C_{L\times R}}{\mathrm{GL}(1)} & = \int \frac{\dif c_{12} \hs \dif c_{1s} \hs \dif c_{2s} \hs \dif c_{34} \hs \dif c_{35} \hs \dif c_{45} \hs \dif c_{3 \bar{s}} \hs \dif c_{4 \bar{s}} \hs \dif c_{5 \bar{s}}}{\mathrm{GL}(1)} \int \dif^6c_{lr} \: \prod_{l,r} \delta(c_{lr} - c_{ls} c_{r \bar{s}}) \nonumber \\[4pt]
     & = \int \frac{\dif^{10} c_{ij} \hs \dif c_{1s} \hs \dif c_{2s} \hs \dif c_{3 \bar{s}} \hs \dif c_{4 \bar{s}} \hs \dif c_{5 \bar{s}}}{\mathrm{GL}(1)} \hs \prod_{l,r} \delta(c_{lr} - c_{ls} c_{r \bar{s}})\,,
\end{align}
where $1\leq i < j \leq 5 $. After fixing the $\mathrm{GL}(1)$ redundancy by setting $c_{1s}=1$, we can integrate four delta functions to fix the values of $c_{3\bar s},c_{4\bar s},c_{5\bar s}$ and $c_{2s}$, so that we are left with
\be\label{equ:deltaSLR}
    \int \frac{\dif C_{L\times R}}{\mathrm{GL}(1)} = \int \dif^{10} c_{ij} \: |c_{14}| \hs \delta(c_{14}c_{25}-c_{15}c_{24}) \hs \delta(c_{13}c_{24}-c_{14}c_{23})\,.
\ee
In the chart~\eqref{eq:leftgluedapp} of the left branch, the two Mandelstam minors $S_{12,3}$ and $\bar S_{12,3}$ exchange their roles with respect to~\eqref{equ:S123}: it is now $\bar S_{12,3} = c_{14} c_{25} - c_{15} c_{24}$ that is a $2 \times 2$ minor of the matrix, so that the first delta function is $\delta(\bar S_{12,3})$. Following our notation in Section~\ref{ssec:higherMandel}, we rewrite $c_{lr}=u_lw_r$, for $l\in\{1,2\}$ and $r\in\{4,5\}$, with $u_l = c_{ls}$ and $w_r = c_{r \bar s}$, so that $u_1 = 1$. Once $\bar S_{12,3}=0$ is imposed, it holds that
\be\label{equ:SL-SR-app}
    S_{12,3} \big|_{\bar S_{12,3} = 0} = (u_2 c_{13}  - u_1 c_{23})(w_4 c_{35} - w_5 c_{34}) = S_L S_R \,,
\ee
where $S_L \equiv (3s'\bar 3 \bar s') = u_2c_{13}-u_1c_{23}$ is the $s$-channel Mandelstam of the legs $(1,2,3,s')$, and $S_R \equiv (3s\bar3\bar s) = w_4 c_{35} - w_5 c_{34}$ is the $s$-channel Mandelstam of the legs $(s,3,4,5)$. We infer that the minor $S_{12,3}$ vanishes on \emph{two} hypersurfaces on the support of $\bar S_{12,3} = 0$: both $S_L = 0$, which is the locus $c_{lr}=c_{ls}c_{r\bar s}$ that we want, and $S_R=0$, which is spurious and is not in the support of the original delta functions. These loci correspond precisely to the regions $Z_{12}$ and $Z_{45}$ described in the main text, respectively, as they implement the (potentially trivial) cut of either internal line in a five-point correlator. Correspondingly, we have
\begin{equation}
    \label{eq:deltabarS123}
    \delta(S_{12,3}) = \frac{1}{|S_R|} \hs \delta(S_L) + \frac{1}{|S_L|} \hs \delta(S_R) \,.
\end{equation}
Rewriting the delta functions in~\eqref{equ:deltaSLR} immediately leads to~\eqref{eq:CLRasZ12}, up to an overall sign depending on the modulus which can be absorbed by the integration contour. We therefore obtain
\begin{equation}
    \text{Disc}_{k_s^2}[\psi_5]=-\int \dif C\, \delta(C\cdot\Lambda)\, \delta(\bar S_{12,3}) \hs \delta(S_{12,3})\big|_{Z_{12}} \hs S_R \sum_h A_{3,L}^{(+h)} A_{4,R}^{(-h)}\,.
\label{formula:glued_5}
\end{equation}
This is the main result of this subsection: the discontinuity of the five-point wavefunction is a Grassmannian integral with two delta functions on the minors $(123\bar1\bar2)$ and $(\bar 1 \bar 2 \bar 3 1 2)$, whose integrand is the product of the lower-point functions times $S_R$. Although we have shown the steps for a specific choice of branch, this relation extends to a branch-independent statement in terms of the amalgamation rules~\eqref{equ:5pt-minors-factorized}.

\subsection{Discontinuity of the Integral}
\label{sec:origin}
We now compare \eqref{formula:glued_5} to the discontinuity of the Grassmannian integral $\psi_5=\int \dif C\,\delta(C\cdot\Lambda)A_5$. We first recall how the corresponding statement is obtained at four points, and then state its five-point analog.
 
\subsubsection*{Four points}
After solving for $\delta(C\cdot\Lambda)$, the four-point wavefunction coefficient can be written as
\begin{equation}
\psi_4=\delta(\vec k_{1234})\int\frac{\dif \tau}{2\pi i}\,\frac{R_4(c_{ij}(\tau))}{S(\tau)}\,,
\end{equation}
where we assumed that $A_4$ has a simple pole at  $S=(\bar1\bar2 12)=0$. The matrix elements $c_{ij}(\tau)$ do not depend on the exchanged momentum $\vec{k}_s$, while the Mandelstam $S(\tau)$ has two roots, $\tau_s$ and $\bar\tau_s$, which are exchanged by $k_s\leftrightarrow -k_s$. Taking the discontinuity therefore only flips the $i\epsilon$ prescription of $S$,
\begin{equation}
\mathop{\rm Disc}_{k_s^2}\int\frac{\dif \tau}{2\pi i}\frac{R_4}{S}=\int\frac{\dif \tau}{2\pi i}\,\left(\frac1{S+i\epsilon}-\frac1{S-i\epsilon}\right) R_4=-\int \dif\tau\: \delta(S) R_4\,,
\end{equation}
which, going back to the gauge-invariant form, gives
\begin{equation}
\mathop{\rm Disc}_{k_s^2}[\psi_4]=-\int \dif C\: \delta(C\cdot\Lambda)\,\delta(S) \hs R_4 \,.
\end{equation}
Equivalently, we recall that, given a contour $\Gamma$ assigned to the positive energy $+k_s$, which encircles $\bar \tau_s$ as in Figure~\ref{fig:tau4-contour}, the map $k_s \mapsto -k_s$ only acts on the poles of $S(\tau)$, so that
\be
    \mathop{\rm Disc}_{k_s^2}\int_{\Gamma}\frac{\dif \tau}{2\pi i}\frac{R_4}{S} = \bigg( \oint_{\bar\tau_s} - \oint_{\tau_s} \bigg) \frac{\dif \tau}{2\pi i}\frac{R_4}{S} = -\frac{1}{2k_s} \big[R_4(\bar\tau_s) + R_4(\tau_s) \big] \,,
\ee
which is again $-\int \dif\tau \: \delta(S) \hs R_4$. Comparing with the four-point analog of~\eqref{formula:glued_5}, obtained from the cutting rule and the gluing of two three-point functions, one reads off $R_4=\sum_hA_{3,L}^{(+h)}A_{3,R}^{(-h)}$, which is the four-point factorization formula.
 
\subsubsection*{Five points}
At five points, the localized space is parametrized by the $\tau_m$ of~\eqref{equ:c5}, three of which are independent, and the same structure is expected, with the Mandelstam $S$ replaced by the two minors $S_{12,3} \equiv (\bar1 \bar 2 \bar 3 12)$ and $\bar S_{12,3} \equiv (123\bar1\bar2)$. Assuming that $A_5$ has simple poles on both, we write
\begin{equation}
\psi_5 = \int \dif C\: \delta(C\cdot\Lambda)\,\frac{R_5}{S_{12,3} \hs  \bar S_{12,3}}\,.
\end{equation}
Again, the individual matrix elements $c_{ij}(\tau_m)$ do not depend on $k_s$, and neither do the two surfaces $S_{12,3}=0$ and $\bar S_{12,3}=0$ separately. Their intersection, however, consists of four lines, as shown in Figure~\ref{fig:Wplane}, whose equations are not rational in the external spinors. In both the standard chart and the chart~\eqref{eq:leftgluedapp}, the entry $c_{12}$ is constant along each of the two lines that make up~$Z_{12}$,
\be
c_{12} = \frac{k_{12}\pm k_s}{\langle\bar 1\bar 2\rangle}\,,
\label{equ:c12-lines}
\ee
where the lower sign is the three-point value $c_{12}=\langle 12\rangle/(k_{12}+k_s)$, so that these two lines are exchanged by $k_s\to-k_s$. Along the two lines of $Z_{45}$, it is $c_{45}=(k_{45}\pm k_{s'})/\langle\bar 4\bar 5\rangle$ that is constant, with $k_{s'}\equiv|\vec k_4+\vec k_5|$. The four lines are the five-point analogs of the roots $\tau_s$ and $\bar\tau_s$. As at four points, the discontinuity with respect to $k_s^2$ is obtained by flipping the sign of $k_s$, which swaps the two lines of $Z_{12}$ and replaces each pole by a delta function:
\begin{equation}
\mathop{\rm Disc}_{k_s^2}[\psi_5]=-\int \dif C \:\delta(C\cdot\Lambda)\hs\delta(\bar S_{12,3})\hs\delta(S_{12,3}) \big|_{Z_{12}} \hs R_5\,.
\label{formula:res_assump}
\end{equation}
The locus $Z_{12}$ appears here, rather than $Z_{45}$, because the two lines of $Z_{45}$ are unaffected by the sign flip of $k_s$: they are fixed by $c_{45}$, which depends on $k_{s'}$ and not on $k_s$. Comparing~\eqref{formula:res_assump} with~\eqref{formula:glued_5}, and using the arbitrariness of the external kinematics, we obtain
\begin{equation}
R_5= S_R \sum_hA_{3,L}^{(+h)}A_{4,R}^{(-h)},
\end{equation}
which is precisely the result~\eqref{formula:Residue5}, as desired. Since $S_{12,3} =S_L \hs S_R$ on $\bar S_{12,3}=0$, this is the factorization condition~\eqref{equ:fact5} of the main text. A similar investigation for $Z_{45}$ would have amounted to keeping the second term, proportional to $\delta(S_R)$ in~\eqref{eq:deltabarS123} instead, thus replacing $S_R$ in the above factorization rule with $S_L$, the $s$-channel Mandelstam of the legs $(1,2,3,s')$.

\newpage
\section{Towards On-Shell Diagrams}
\label{app:Permutations}

In scattering amplitudes, there is a remarkable way to understand BCFW-shifts in the (positive) Grassmannian. In that case, they are directly connected to the linear dependence of the columns of the Grassmannian matrix. This, in turn, can be economically encoded in the on-shell diagram formulation of $\mathcal{N}=4$ SYM amplitudes~\cite{Arkani-Hamed:2012zlh}.  In this appendix, we show that the factorization in cosmological correlators can also be understood in terms of the linear dependence of the columns of the Grassmannian. This hints at the existence of an on-shell diagram formulation of cosmological correlators.  Interestingly, we will also see hints that the half-ladder sum~\eqref{equ:half-ladder} is a sum over canonical forms, which would be a higher-point generalization of~\cite{Arundine:2026qqg}.

\subsection{Flat-Space Example}
We start by illustrating the essential elements in flat space. Let us consider the tree-level four-point amplitude for $\mathcal{N}=4$ SYM, which can be described by the Grassmannian integral~\cite{ArkaniHamed:2009dn, Arkani-Hamed:2012zlh}:
\beq
M_4=\int\frac{\dif^8 C}{\mathrm{GL}(2)}\: \delta({ C}\cdot{\cal\tilde {L}})\,\delta({ C^{\perp}}\cdot{\cal {L}}) \, \delta(C \cdot \eta) \hs \frac{1}{(12)(23)(34)(41)} \,,
\eeq
where $C$ is an element of $\mathrm{Gr}(2,4)$, whose minors we label as $(ij)$, ${C}^{\perp}$ is defined by ${ C^{\perp}}\cdot{ C}^{T}=0$, the fermionic delta function $\delta(C\cdot \eta)$ encodes the contributions from the supermultiplet of the gluons, and the matrices ${\cal L},{\cal \tilde{L}}$ contain the flat-space spinors $\lambda_i^\alpha, \tilde{\lambda}_i^{\dot \alpha}$, respectively.

\vskip 4pt
Factorization channels of the amplitude correspond to setting certain minors to zero. Cutting the $s$-channel, for example, corresponds to setting $(34)=0$. A representative of the Grassmannian with $(34)=0$, obtained by gluing a pair of three-point functions together, has the following form:
\beq
C=\begin{pmatrix}\label{equ:FlatFactorized}
    1 &0& c_{1s}c_{3s} & c_{1s}c_{4s}\\
    0&1&c_{2s}c_{3s}& c_{2s} c_{4s}
\end{pmatrix}.
\eeq
We will encode the linear dependence of the columns in the form of a permutation. For each column $\mathcal{C}_a$, we find the first column $\mathcal{C}_{r(a)}$ such that $\mathcal{C}_a\in \text{span}(\mathcal{C}_{a+1},\dots,\mathcal{C}_{r(a)})$. In words, we count from column $\mathcal{C}_{a+1}$ to the right, looping back to the first column $\mathcal{C}_1$ if we reach $\mathcal{C}_4$, until $\mathcal{C}_a$ lies in their span. For instance, in~\eqref{equ:FlatFactorized}, we have
\beq
\begin{aligned}
    \label{eq:flatperm}
	\begin{array}{c|cccc}
		a&1&2&3&4\\
		\hline 
		r(a)&3&1&4&2
	\end{array}
\end{aligned} \,.
\eeq
Suppose we perform the BCFW shift $\tilde\lambda_2\to \tilde\lambda_2+z\tilde\lambda_3$, $\lambda_3\to\lambda_3-z\lambda_2$. Since the delta function constraints in the Grassmannian are of the form $\delta({ C}\cdot{\cal \tilde{L}})$, this is equivalent to shifting the Grassmannian in the following way:
\beq
\begin{pmatrix}\label{equ:FlatFull}
    1 &0& c_{1s}c_{3s} & c_{1s}c_{4s}\\
    0&1&c_{2s}c_{3s}+z& c_{2s} c_{4s}
\end{pmatrix}.
\eeq
The permutation $r(a)$ now reads
\beq
\begin{aligned}
	\begin{array}{c|cccc}
		a&1&2&3&4\\
		\hline 
		r(a)&3&4&1&2
	\end{array}
\end{aligned} \,.
\eeq
Notice how this is equivalent to acting with a transposition on $r(a)$ in~\eqref{eq:flatperm}. 

\vskip 4pt
It is possible to identify the cells of the positive Grassmannian entirely in terms of $r(a)$: this construction is known as {\it positroid stratification}. Remarkably, all of this can be encoded graphically in terms of on-shell diagrams: every transposition of adjacent legs corresponds to attaching a BCFW bridge onto a pair of adjacent legs in an on-shell diagram~\cite{Postnikov:2006kva,Arkani-Hamed:2012zlh}. 

\subsection{Back to Cosmology}

We would like to understand how to encode the linear dependencies of the orthogonal Grassmannian in a permutation.\footnote{One may be tempted to simply copy the construction from ABJM theory~\cite{Huang:2013owa, Huang:2014xza}, but this seems to fail. Presumably, this is linked to the fact that the Grassmannian in ABJM is orthogonal under a different bilinear form, but the precise reason is unclear to us.} To do so, one must first endow the Grassmannian with an ordering. We will do so for each term in the half-ladder sum~\eqref{equ:half-ladder}. Consider the term labeled by the permutation $\sigma=\{a_1,a_2\dots, a_n\}$. We will order the columns as follows~\cite{boretsky2024}:
\beq\label{equ:order}
\bar{a}_1,\bar{a}_2,\dots,\bar{a}_{n-1},\bar{a}_n,{a}_n,{a}_{n-1}, \dots, {a}_2,{a}_1 \,.
\eeq
Much like the flat-space example, any kind of BCFW-shift amounts to shifting columns in the Grassmannian~\cite{Bala:2026lvw}. The columns must be shifted in a way that respects the orthogonality conditions of the Grassmannian, otherwise this will break momentum conservation. We will shift the columns in the following way:
\beq\label{equ:ColumnShift}
\begin{aligned}
  \mathcal{\overline{C}}_{i+1}&\to \mathcal{\overline{C}}_{i+1}+z\,\mathcal{\overline{C}}_i \,,\\
  \mathcal{C}_i&\to \mathcal{C}_i-z\,\mathcal{C}_{i+1} \,.
\end{aligned}
\eeq
At the level of $r(a)$, this means that transpositions always appear pairwise. For example, the column shift above corresponds to the following pair of transpositions:
\beq
    s_i: \quad r(i)\leftrightarrow r(i+1) \,,  \quad r(\bar{\imath})\leftrightarrow r(\overline{i+1}) \,.
    \label{equ:trans}
\eeq
We illustrate how this works with some concrete examples below.

\subsubsection*{Four points}
For concreteness, we consider the term labeled by $\sigma=\{1,2,3,4\}$ and work on the right branch. On the cut $S=0$, the Grassmannian has the form $C=(1_{4\times 4},-c)$ where $c$ is given by~\eqref{equ:glued4matrix}. Let us study the linear dependencies of the columns ordered as~\eqref{equ:order}. Following the flat-space example, we have\footnote{For a different ordering $\sigma=\{ a_1, a_2,\dots,a_n \}$, we replace the ordering of $a$ below with~\eqref{equ:order}, then we investigate linear dependencies of columns for the same $C = (1_{4\times 4}, -c)$ following that progression.}
\beq
\begin{aligned}
	\begin{array}{c|cccccccc}
		a&\bar1&\bar2&\bar3&\bar4&4&3&2&1\\
		\hline 
		r(a)&4&2&3&1&\bar1&\bar3&\bar2&\bar4
	\end{array}
\end{aligned} \,.
\eeq
Away from $S=0$, on the other hand, we have
\beq
\begin{aligned}
	\begin{array}{c|cccccccc}
		a&\bar1&\bar2&\bar3&\bar4&4&3&2&1\\
		\hline 
		r(a)&4&3&2&1&\bar1&\bar2&\bar3&\bar4
	\end{array}
\end{aligned} \,.
\eeq
These two configurations are linked by one pairwise transposition of $r(a)$, which corresponds to~$s_2$ in (\ref{equ:trans}). One can then carry out the column shift~\eqref{equ:ColumnShift} and row-reduce the Grassmannian to obtain
\be
c = \begin{pmatrix} 0 & c_{12}-z\,c_{1s}c_{s3} & c_{1s}c_{s3} & c_{1s}c_{s4} \\[1pt]  & 0 & c_{2s}c_{s3} & c_{2s}c_{s4}-z\,c_{34}\\[1pt] & & 0 & c_{34}\\[1pt] & & & 0 \end{pmatrix} .
\ee
Despite appearances, there are only six free parameters here: this is because of the $\mathrm{GL}(1)$ freedom in our gluing procedure, which we use to set $c_{1s}=1$. Note also that $r(a)$ itself does \textit{not} depend on the explicit parametrization of the Grassmannian: the only input is the linear dependence of columns, which in turn is determined by which minors vanish.

\vskip 4pt
In the Yang--Mills formula~\eqref{equ:half-ladder}, the denominator of each term in the sum is a product of \emph{consecutive minors}, where the ordering is given by~\eqref{equ:order} for the corresponding $\sigma$. The consecutive minors that do not appear are either zero in one of the branches, or equal to the ones in the formula, up to sign. For example, at four points, the denominator of the term associated with the permutation $\sigma=\{1,2,3,4\}$ can be written as (up to a sign)
\beq
\frac{1}{\color{Purple}{(321\bar1)}\color{Green}{(21\bar1\bar2)}\color{Purple}{(1\bar1\bar2\bar3)}} \,.
\eeq
This fact is reminiscent of the Grassmannian formula found in $\mathcal{N}=4$ SYM, as well as in ABJM theory. Using it, we now show that the denominator of each term can be rewritten manifestly as a canonical form. First, note that the energy minors are unaffected by the transposition $s_2$. Indeed, under the column shift~\eqref{equ:ColumnShift},  they transform in the following way, thanks to the linearity of determinants:
\beq
\begin{aligned}
    &(123\bar1)\big\vert_{S\neq0}=(123\bar1)\big\vert_{S=0}-z\,(133\bar1)\big\vert_{S=0}=(123\bar1)\big\vert_{S=0} \,,\\[4pt]
    &(\bar1\bar2\bar3 1)\big\vert_{S\neq0}=(\bar1\bar2\bar3 1)\big\vert_{S=0}+z(\bar1\bar2\bar2 1)\big\vert_{S=0}=(\bar1\bar2\bar3 1)\big\vert_{S=0} \,.
\end{aligned}
\eeq
The fact that the columns are consecutive in the ordering \eqref{equ:order} protects the energy factors from being shifted. On $S=0$, these energy factors are a product of $A_3$, and the denominator is trivially a canonical form~\cite{Arundine:2026qqg}. Meanwhile, the Mandelstam becomes 
\beq
S \equiv (\bar1\bar2 12) \big|_{S \neq 0} =-z(\bar1\bar213) \big|_{S = 0} \,.
\eeq
Putting these together, as well as taking into account the Jacobian of the transformation, we have
\beq
\frac{\dif^6 c}{\color{Purple}{(321\bar1)}\color{Green}{(21\bar1\bar2)}\color{Purple}{(1\bar1\bar2\bar3)}}=\frac{\dif^5 c \: \dif z}{\color{Purple}{c_{2s} \hs c_{12} \hs c_{s3} \hs c_{s4} \hs c_{34}}\hs \color{Green}{z}} \,,
\eeq
where $\dif^5 c$ is the measure over the five entries in the denominator. The answer is now manifestly a d log form. In the hyperplane model of~\cite{Arundine:2026qqg}, the region associated with each of these forms can be clearly visualized as a positive geometry defined by a Mandelstam boundary and two energy boundaries, but only a subset of them defines a non-overlapping union. This is the case, for instance, for the reduced correlators~\eqref{equ:reduced}.

\subsubsection*{Five points}
We now repeat the exercise at five points. Once again, we pick out the term $\sigma=(1,2,3,4,5)$. On the intersection between the two factorization loci $Z_{12} \cap Z_{45}$, defined in the standard chart by $c_{lr} = c_{ls} c_{ss'} c_{s'r}$, $c_{l3} = c_{ls} c_{s3}$ and $c_{3r} = c_{3s'} c_{s'r}$ for $l \in \{ 1,2 \}$ and $r \in \{ 4,5 \}$, where $c_{ss'}$ is the entry of the middle three-point function, we have
\beq\label{equ:5FullCut}
\begin{aligned}
	\begin{array}{c|cccccccccc}
		a&\bar1&\bar2&\bar3&\bar4&\bar5&5&4&3&2&1\\
		\hline 
		r(a)&5&2&3&4&\bar1&1&\bar4&\bar3&\bar2&\bar 5
	\end{array}
\end{aligned} \,.
\eeq
For a generic element of $\mathrm{OGr}(5,10)$, on the other hand, we have
\beq\label{equ:5Uncut}
\begin{aligned}
	\begin{array}{c|cccccccccc}
		a&\bar1&\bar2&\bar3&\bar4&\bar5&5&4&3&2&1\\
		\hline 
		r(a)&5&4&3&2&\bar1&1&\bar2&\bar3&\bar4&\bar 5
	\end{array}
\end{aligned} \,.
\eeq
The uncut configuration~\eqref{equ:5Uncut} can be obtained from~\eqref{equ:5FullCut} by the consecutive transpositions $s_3 s_2 s_3$ (read from right to left) or, equivalently, $s_2 s_3 s_2$. We can also look at a generic element in $Z_{12}$, where we have
\beq\label{equ:5CutZ12}
\begin{aligned}
	\begin{array}{c|cccccccccc}
		a&\bar1&\bar2&\bar3&\bar4&\bar5&5&4&3&2&1\\
		\hline 
		r(a)&5&2&4&3&\bar1&1&\bar3&\bar4&\bar2&\bar 5
	\end{array}
\end{aligned} \,.
\eeq
The uncut configuration can be obtained from~\eqref{equ:5CutZ12} by two consecutive transpositions $s_3 s_2$, which matches the expectation that two residues are taken to cut one internal line at five points. 

\vskip 4pt
In the case of the Yang--Mills correlator, the denominator of the term associated with the permutation $\sigma=\{1,2,3,4,5\}$ is 
\beq
\frac{1}{\color{Purple}{(4321\bar1)}\color{Green}{(321\bar1\bar2)(21\bar1\bar2\bar3)}\color{Purple}{(1\bar1\bar2\bar3\bar4)}} \,.
\eeq
Let us parametrize the Grassmannian starting from the cell associated to $Z_{12} \cap Z_{45}$, set $c_{1s}=c_{ss'}=1$, then build up the Grassmannian by using the column shifts corresponding to the transposition $s_3 s_2 s_3$. Once again, the energy factors are protected from being shifted, as the columns are consecutive. The Mandelstam factor~\eqref{equ:S5}  becomes 
\beq
{\cal S}_{12,3} \equiv (123\bar1\bar2)(\bar1\bar2\bar3 12)=c_{s3} \hs c_{3s'} \hs c_{45}^2 \hs c_{4s'}^2 \hs z_1 \hs z_2^2 \hs z_3 \,,
\eeq
where $z_i$ are the BCFW-like shift parameters associated to each transposition. Combining all the ingredients, and noting that the Jacobian contributes a factor $c_{s3}\hs c_{3s'}\hs c_{45}^2\hs c_{4s'}^2\hs z_2$, we find
\beq
\frac{\dif^{10} c}{\color{Purple}{(4321\bar1)}\color{Green}{(321\bar1\bar2)(21\bar1\bar2\bar3)}\color{Purple}{(1\bar1\bar2\bar3\bar4)}}=\frac{\dif^7c \: \dif^3 z}{\color{Purple}{c_{2s} \hs c_{s3} \hs c_{3s'} \hs c_{s'4} \hs c_{s'5} \hs c_{12} \hs c_{45}} \hs \color{Green}{z_1 \hs z_2 \hs z_3}} \,,
\eeq
which is once again a d log form. Every term of the color-ordered correlator~\eqref{equ:5pt-co} is of this type, in the chart adapted to its ordering. This suggests that~\eqref{equ:5pt-co} is the canonical form of a positive geometry in the homological sense of~\cite{Arundine:2026qqg}. It would be interesting, however, to study the relative overlap between the regions defined by each canonical form appearing in the sum, and to understand whether the reduced correlator~\eqref{equ:reduced5} is also a positive geometry in the usual recursive sense.

\vskip 4pt
For higher points, the formula~\eqref{equ:half-ladder} does not give the full correlator, so this procedure will not work for the full Yang--Mills correlator. We leave a proper investigation of this problem to the future.

\newpage
\phantomsection
\addcontentsline{toc}{section}{References}
\bibliographystyle{utphys}
{\linespread{1.075}
	\bibliography{ref}
}

\end{document}